\documentclass[a4paper,11pt]{quantumarticle}
\pdfoutput=1

\usepackage{amsmath,amssymb,mathtools,amsthm}
\usepackage{graphicx}
\usepackage{caption}
\usepackage{subcaption}
\usepackage{booktabs}
\usepackage{xcolor}
\usepackage{newfloat}
\DeclareFloatingEnvironment[name=Algorithm,placement=tbp]{algorithm}
\usepackage{algpseudocode}
\usepackage{microtype}
\usepackage{pgfplots}
\pgfplotsset{compat=1.18}
\usetikzlibrary{tikzmark,decorations.pathreplacing}
\usepackage{quantikz}
\usepackage{placeins}
\usepackage[most]{tcolorbox}
\usepackage{xurl}
\usepackage{hyperref}
\usepackage[capitalise]{cleveref}
\definecolor{bitone}{HTML}{0F6F7F}
\definecolor{writecnot}{HTML}{0F6F7F}
\definecolor{treecnot}{HTML}{D55E00}
\newcommand{\legendsquare}[1]{\textcolor{#1}{\rule{0.75em}{0.75em}}}
\definecolor{framecnot}{HTML}{CC79A7}
\newcommand{\cnotlegend}{{\small\legendsquare{writecnot}~write CNOT\qquad\legendsquare{treecnot}~tree CNOT}}
\newcommand{\cnotlegendframes}{{\small\legendsquare{writecnot}~write CNOT\qquad\legendsquare{treecnot}~tree CNOT\qquad\legendsquare{framecnot}~output-frame CNOT}}
\definecolor{ancframecnot}{HTML}{882E72}
\newcommand{\cnotlegendbothframes}{{\small\legendsquare{writecnot}~write CNOT\qquad\legendsquare{treecnot}~tree CNOT\qquad\legendsquare{ancframecnot}~ancilla-frame CNOT\qquad\legendsquare{framecnot}~output-frame CNOT}}
\definecolor{assumptionred}{HTML}{B22222}
\newtcolorbox{assumption}[1]{colback=assumptionred!5,colframe=assumptionred,boxrule=0.6pt,arc=2pt,left=4pt,right=4pt,top=2pt,bottom=2pt,before upper={\textbf{Assumption (#1).}\ }}
\newcommand{\cnotbraceat}[6]{\draw[decorate, decoration={brace, mirror, amplitude=4pt}, gray, thick]
  ([yshift=-5pt, xshift=-1.5pt]\tikzcdmatrixname-#2-#3.west |- \tikzcdmatrixname-#1-1.south) --
  ([yshift=-5pt, xshift=1.5pt]\tikzcdmatrixname-#4-#5.east |- \tikzcdmatrixname-#1-1.south)
  node[midway, below=4pt, text=black] {#6};}
\newcommand{\cnotbrace}[4]{\cnotbraceat{6}{#1}{#2}{#1}{#3}{#4}}
\newcommand{\one}{\texttt{1}}
\newcommand{\zero}{\textcolor{gray}{\texttt{0}}}

\newcommand{\inner}[2]{\langle #1, #2 \rangle}
\newcommand{\abs}[1]{\left\lvert #1 \right\rvert}
\newcommand{\cnot}[2]{\mathrm{CNOT}(#1 \to #2)}

\newcommand{\rhot}{\tilde{\rho}}
\newcommand{\rhox}{\tilde{\rho}_{\oplus}}
\newcommand{\code}[1]{\texttt{#1}}

\theoremstyle{plain}

\theoremstyle{definition}
\newtheorem{definition}{Definition}

\title{Trees and Frames: Cutting the CNOT Cost of Loading Large Data Sets with QROMs}

\author{Athena Caesura}
 \email{acaesura@psiquantum.com}
 \affiliation{PsiQuantum, 700 Hansen Way, Palo Alto, CA 94304, USA}

 \author{Joseph Peetz}
 \email{jpeetz@psiquantum.com}
 \affiliation{PsiQuantum, 700 Hansen Way, Palo Alto, CA 94304, USA}

\begin{document}
\maketitle

\begin{abstract}
A unary-iteration QROM pays one CNOT for every set bit of the table it loads. We give three techniques that reduce this cost and combine to halve it on a large QROM used in chemistry simulations. \emph{Tree sharing} places CNOTs along other selector ancillae so that a single CNOT can serve multiple addresses. An algorithm borrowed from phylogenetics places the CNOTs optimally along a tree graph on which each node represents an ancilla. The other two techniques are one construction applied twice. We call a pair of CNOTs around a set of write CNOTs a \emph{frame}. \emph{Output frames} place the pair on the output register, so that one write CNOT serves several correlated output bits. \emph{Ancilla frames} place the pair on the selector tree's ancillae, so that one set of write CNOTs serves several nodes. This requires keeping ancillae alive longer, which costs CNOTs and qubits but no additional Toffolis. On the inner PREP table of a DFTHC block encoding, tree sharing and output frames reduce the whole-circuit CNOT count from 24,054 to 14,734, a 38.7\% reduction with no additional qubits. Adding ancilla frames halves it to 12,107 for 57 additional qubits, a 49.7\% reduction in CNOTs for an 18.8\% increase in qubit count. We derive an analytic model of the savings on random tables, and with explicitly built circuits we show that substituting this construction for the unary-iteration QROMs inside SelectCopy reduces its cost by up to 41\%.
\end{abstract}

\section{Introduction}
\label{sec:introduction}

Quantum read-only memory (QROM) loads a classical table into a quantum register, indexed by a quantum address. It is the dominant data-loading primitive in fault-tolerant algorithms for chemistry and materials, where block encodings of factorized Hamiltonians read large tables of rotation angles and amplitudes at every step~\cite{babbush2018encoding,berry2019qubitization,lee2021even,low2025spectrum}. Most of the literature on QROM cost counts Toffoli gates, and a sequence of constructions has lowered that count from the unary-iteration QROM~\cite{babbush2018encoding} through SelectSwap~\cite{low2018trading} to SelectCopy~\cite{motlagh2026halving}.

The Toffoli count of a unary-iteration QROM is fixed by the number of addresses. Its CNOT count is determined by the selector tree. It fans one CNOT out for every set bit of the table. For wide tables, the CNOTs can outnumber the Toffolis by a factor of nearly one hundred. On the DFTHC table studied in \cref{sec:df-thc}, the unary-iteration QROM~\cite{babbush2018encoding} spends 249 Toffolis and 24,054 CNOTs. Even if a Toffoli costs as much as ten CNOTs, the CNOTs still make up over 90\% of the cost of this circuit.

We give three techniques that reduce the CNOT count of a unary-iteration QROM and that together halve it on a real data instance:
\begin{enumerate}
\item \textbf{Tree sharing} (\cref{sec:tree-sharing}) moves each write CNOT up the selector tree, so that one CNOT on a node serves every address in its subtree. We place the CNOTs with an algorithm borrowed from phylogenetics~\cite{fitch1971toward}, which is optimal for a fixed tree.
\item \textbf{Output frames} (\cref{sec:target-frames}) conjugate the targets of the CNOTs that load the data by a CNOT network on the output register, so that one write CNOT serves several output bits that move together. On a clean output register, the opening half of the network is the identity and can be deleted.
\item \textbf{Ancilla frames} (\cref{sec:ancillae-frames}) apply the same construction to the controls of the CNOTs that load the data, the selector tree's ancillae, so that one set of write CNOTs serves several nodes. This needs ancillae kept alive longer than usual, which costs CNOTs.
\end{enumerate}

We report CNOT counts for the whole circuit. These include the selector tree's CNOTs, because ancilla frames change how many the selector tree needs. Toffolis are counted separately from CNOTs. When the two are combined into a single cost (in \cref{sec:random-model} and \cref{sec:selectcopy}) we assume a Toffoli costs $r$ CNOTs for an architecture-dependent $r$.

\begin{figure}[!htb]
\centering
\begin{tikzpicture}
\begin{axis}[
  width=0.9\linewidth, height=6.2cm,
  ybar, bar width=0.55cm, bar shift=0pt,
  ymin=0, ymax=27500,
  ylabel={CNOTs},
  ytick={0,5000,10000,15000,20000,25000},
  yticklabel style={/pgf/number format/.cd, fixed, 1000 sep={\mathord{,}}},
  scaled y ticks=false,
  symbolic x coords={unopt,tree,target,ancillae},
  xtick={unopt,tree,target,ancillae},
  xticklabels={Unoptimized, {+ Tree\\sharing}, {+ Output\\frames}, {+ Ancilla\\frames}},
  xticklabel style={align=center, font=\scriptsize, text width=1.7cm},
  tick label style={font=\footnotesize},
  label style={font=\footnotesize},
  enlarge x limits=0.15,
  axis x line*=bottom, axis y line*=left,
  ymajorgrids, grid style={gray!25},
  nodes near coords={\pgfmathprintnumber[fixed, 1000 sep={\mathord{,}}]{\pgfplotspointmeta}},
  nodes near coords style={font=\footnotesize},
]
\addplot[fill=gray!45, draw=none] coordinates {(unopt,24054) (tree,18967) (target,14734)};
\addplot[fill=bitone, draw=none] coordinates {(ancillae,12107)};
\end{axis}
\end{tikzpicture}
\caption{Whole-circuit CNOT count on the inner PREP of a DFTHC block encoding (see \cref{sec:df-thc}) after each optimization was applied, a 49.7\% reduction in total. Tree sharing removes 5,087 CNOTs, and the global output frames on a clean target a further 4,233. The ancilla frames and local output frames remove a further 2,627, for 57 extra qubits, an 18.8\% increase.}
\label{fig:df-thc-waterfall}
\end{figure}
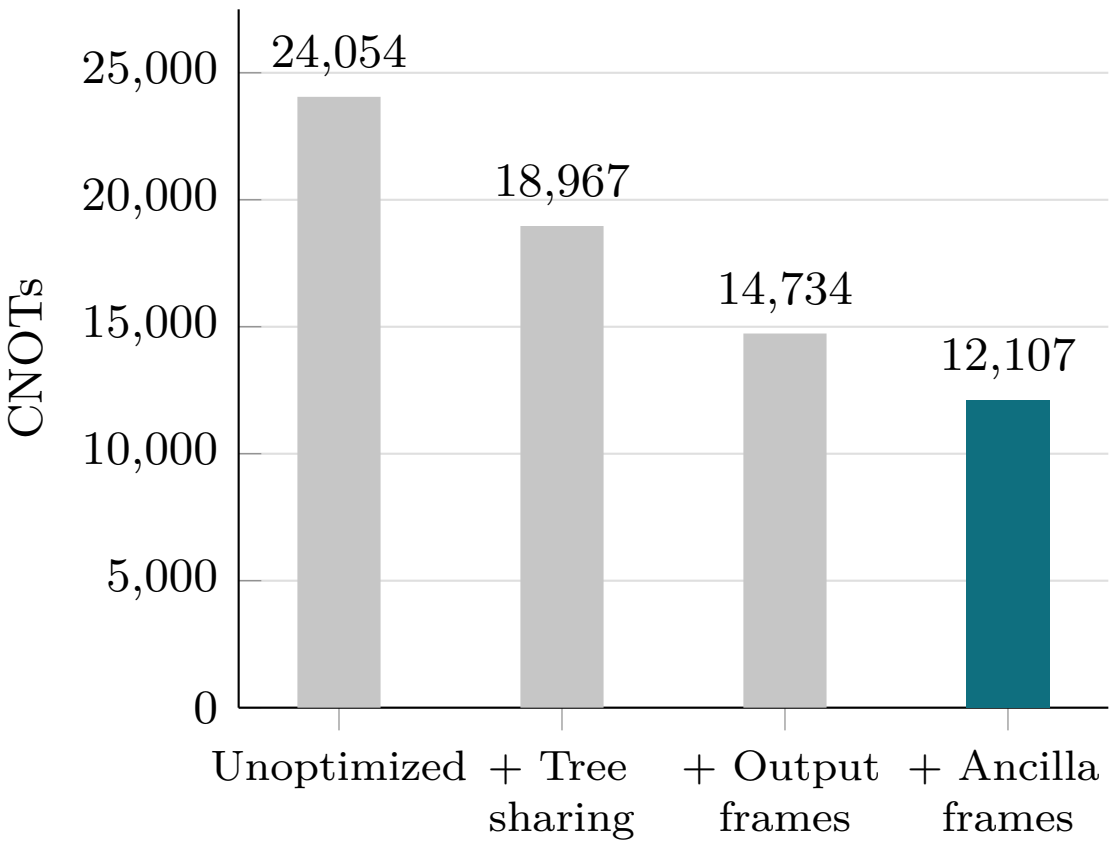

On the inner PREP table of a DFTHC block encoding~\cite{low2025spectrum}, the three techniques reduce the CNOT count from 24,054 to 12,107, a 49.7\% reduction, for 57 additional qubits, an 18.8\% increase from 303 to 360 (\cref{fig:df-thc-waterfall}). Every circuit quoted in this work is explicitly built and verified by simulating the output register at every address.

\Cref{sec:unary-iteration} fixes notation and describes the unoptimized circuit. \Cref{sec:tree-sharing,sec:target-frames,sec:ancillae-frames} introduce the three techniques, each on a small table built to isolate it. \Cref{sec:results} reports the results: it models the savings on random tables, builds SelectCopy with this construction in place of its unary-iteration QROMs, then measures the construction on DFTHC. \Cref{sec:discussion} lists what remains open.

\section{The unary-iteration QROM}
\label{sec:unary-iteration}

A QROM stores a classical table $d_0, \dots, d_{N-1}$ of $b$-bit words. Given an address $j$, it XORs the word $d_j$ into an output register and leaves the address unchanged,
\begin{equation}
\ket{j}\ket{y} \mapsto \ket{j}\ket{y \oplus d_j}.
\label{eq:xor-oracle}
\end{equation}
Every circuit in this work implements \cref{eq:xor-oracle}, or the clean-target special case where $y=0$. We write the table as a $b \times N$ binary matrix whose entry $(i, j)$ is bit $i$ of $d_j$. The \emph{output bit} $i$ is the $i$th row of this matrix, and it gives the $i$th bit at every address.

\subsection{Data tables}

We demonstrate each of the three CNOT reduction techniques on a small table built to isolate it. \Cref{tab:tree-sharing} is the first, with eight addresses and four bits per word. We begin by loading it with the unoptimized unary-iteration QROM~\cite{babbush2018encoding} to introduce tools we'll be using throughout this paper.

\begin{table}[!htb]
\centering
\vspace*{2.4em}
\setlength{\tabcolsep}{4pt}
\begin{tabular}{l*{8}{c}}
\toprule
address & \tikzmarknode{table1-first}{0} & 1 & 2 & 3 & 4 & 5 & 6 & \tikzmarknode{table1-last}{7} \\
\midrule
\tikzmarknode{table1-top}{bit 0} & \one & \one & \one & \one & \one & \one & \one & \one \\
bit 1 & \one & \one & \one & \one & \zero & \zero & \zero & \zero \\
bit 2 & \zero & \zero & \one & \one & \one & \one & \zero & \zero \\
\tikzmarknode{table1-bottom}{bit 3} & \one & \one & \zero & \one & \zero & \zero & \one & \zero \\
\midrule
word & 11 & 11 & 7 & 15 & 5 & 5 & 9 & 1 \\
\bottomrule
\end{tabular}
\begin{tikzpicture}[remember picture, overlay, decoration={brace, amplitude=4pt}]
\draw[decorate] ([yshift=9pt]table1-first.north west) -- ([yshift=9pt]table1-last.north east)
  node[midway, above=4pt, font=\footnotesize] {$N = 8$ addresses};
\draw[decorate] ([xshift=-4pt]table1-bottom.south west) -- ([xshift=-4pt]table1-top.north west)
  node[midway, left=5pt, font=\footnotesize, rotate=90, anchor=south] {$b = 4$ output bits};
\end{tikzpicture}

\caption{The first example table, built to show tree sharing. Bits 0 to 2 are each constant on aligned blocks of addresses (all eight, the first four, and the pairs 2--3 and 4--5), so each can be flipped from a few internal nodes of the tree instead of from every leaf.}
\label{tab:tree-sharing}
\end{table}

\begin{figure*}[!t]
\centering
\includegraphics[width=\linewidth]{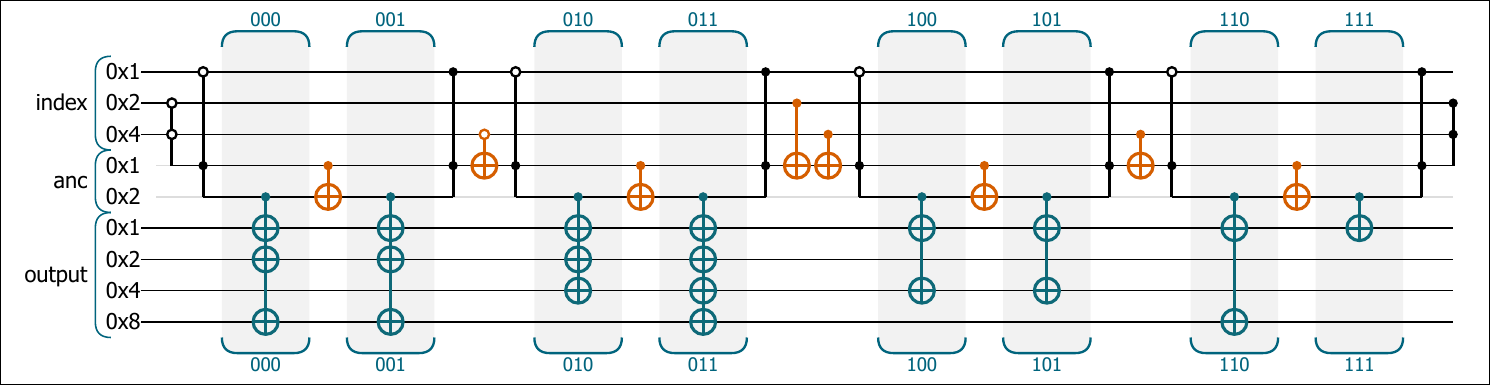}

\vspace{0.3em}
\cnotlegend
\caption{The unary-iteration QROM implementing \cref{tab:tree-sharing}. The \code{index} register holds the address $j = j_2 j_1 j_0$, with \code{0x1} the lowest bit; the two \code{anc} qubits hold ANDs of the address bits, \code{0x1} of the top two and \code{0x2} of all three; and the \code{output} register receives the word, with \code{0x1} as output bit 0. There are eight columns of write CNOTs, one per address, each under a band naming the address it selects, \code{000} to \code{111}. 28 CNOTs: 20 write CNOTs and 8 tree CNOTs (\cref{sec:cnot-kinds}); the black gates are elbows.}
\label{fig:unoptimized}
\end{figure*}

\Cref{fig:unoptimized} shows the table loaded with the unary-iteration QROM~\cite[Fig.~7]{babbush2018encoding}. The circuit has three registers. The \code{index} register holds the address: three qubits for eight addresses. The \code{anc} register holds the ancillae that unary iteration uses to expose the addresses. The \code{output} register holds the loaded words.

\subsection{How unary iteration exposes an address}
\label{sec:exposing-an-address}

The ancillae are created and removed by \emph{elbows}~\cite{gidney2018halving}. A \emph{left elbow} computes the AND of two controls into a fresh ancilla at the cost of one Toffoli. The matching \emph{right elbow} removes it by measuring the ancilla in the X basis and, on the~``$-$'' outcome, applying a CZ to the two controls. Up to \cref{fig:clean-target}, the circuit figures draw it with the usual elbow symbol. From \cref{fig:free-closing} on, where many ancillae are released together, they draw it as exactly this: an X-basis measurement of the ancilla, joined by a double line to the CZ, two dots that are open where a control is negated. An ancilla that holds a copy, or the XOR, of other qubits is released the same way, by one X-basis measurement with a $Z$ on each of those qubits in place of the CZ.

Write the address in binary as $j = j_{n-1} \cdots j_1 j_0$, with $n = \lceil \log_2 N \rceil$. In unary iteration, the last bit of the ancillae register exposes the addresses in order. At each one, this last ancilla holds the AND of all $n$ address bits, each plain or negated. A left elbow extends an AND $p$ by one more bit, computing $p \wedge \lnot j_k$. Moving on to the next address then takes a single CNOT from $p$, because $p \wedge j_k = p \oplus (p \wedge \lnot j_k)$, and a right elbow removes the AND once no later address needs it. The top bit needs no ancilla, so the \code{anc} register has $n-1$ qubits, two in \cref{fig:unoptimized}. While an address's AND is held, unary iteration flips the output bits set in its word, controlled on it: these are the labelled columns of \cref{fig:unoptimized}.

\subsection{Write CNOTs and tree CNOTs}
\label{sec:cnot-kinds}

Because the unary iteration itself introduces CNOTs, there is a need to differentiate between the two:

\begin{definition}[Write CNOT]
A \emph{write CNOT} is a CNOT whose control is one of these ANDs and whose target is an output qubit. It implements ``if the address is one that this AND selects, flip this output bit.''
\end{definition}

\begin{definition}[Tree CNOT]
A \emph{tree CNOT} is a CNOT that updates an ancilla in place as the walk moves to the next address, such as the step from $\lnot j_2 \wedge \lnot j_1$ to $\lnot j_2 \wedge j_1$. Together with the elbows, the tree CNOTs compute and remove the ancillae as the walk proceeds.
\end{definition}

Unary iteration places one write CNOT on the ancilla of each address for each set bit of its word; \cref{fig:unoptimized} has twenty, one for each $1$ in \cref{tab:tree-sharing}. Unary iteration uses $N$ tree CNOTs, 8 in the case of \cref{fig:unoptimized}, independent of the data. Tree sharing and output frames leave the tree CNOTs unchanged; however, ancilla frames require more of them.


\section{Tree sharing}
\label{sec:tree-sharing}

\begin{figure*}[!t]
\centering
\includegraphics[width=\linewidth]{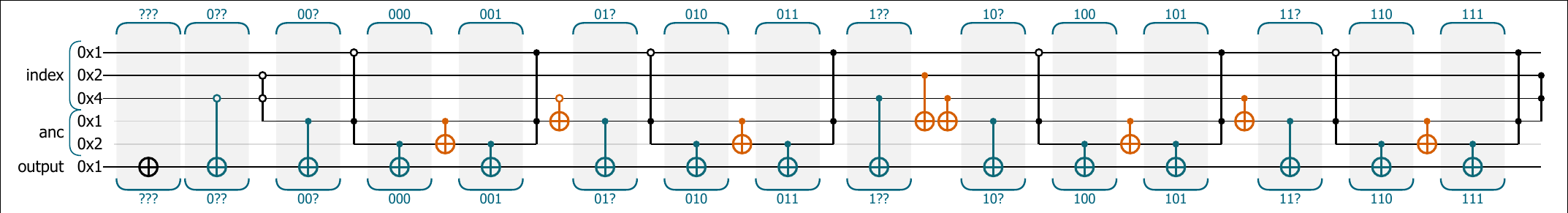}

\vspace{0.3em}
\cnotlegend
\caption{An enumeration of CNOTs exposed by the unary iteration, labeled by their representative string. The root \code{???} is an unconditional $X$, a NOT rather than a CNOT. The halves \code{0??} and \code{1??} are controlled on the top address bit $j_2$ itself, each pair node on \code{anc 0x1} while the walk holds it, and each leaf on \code{anc 0x2}. Each of the 15 gates, alone, flips the output at exactly the addresses under its node. The same CNOT can target any output bit, so every output bit can be flipped on any node. Each node between the root and the leaves is also the control of a tree CNOT (the halves of the steps on \code{anc 0x1}, each pair of the step between its two leaves), so its write CNOTs can share that control with the tree CNOT, as one control with several targets. The subsequent circuit diagrams draw them combined this way; the CNOT count is unchanged.}
\label{fig:branch-access}
\end{figure*}

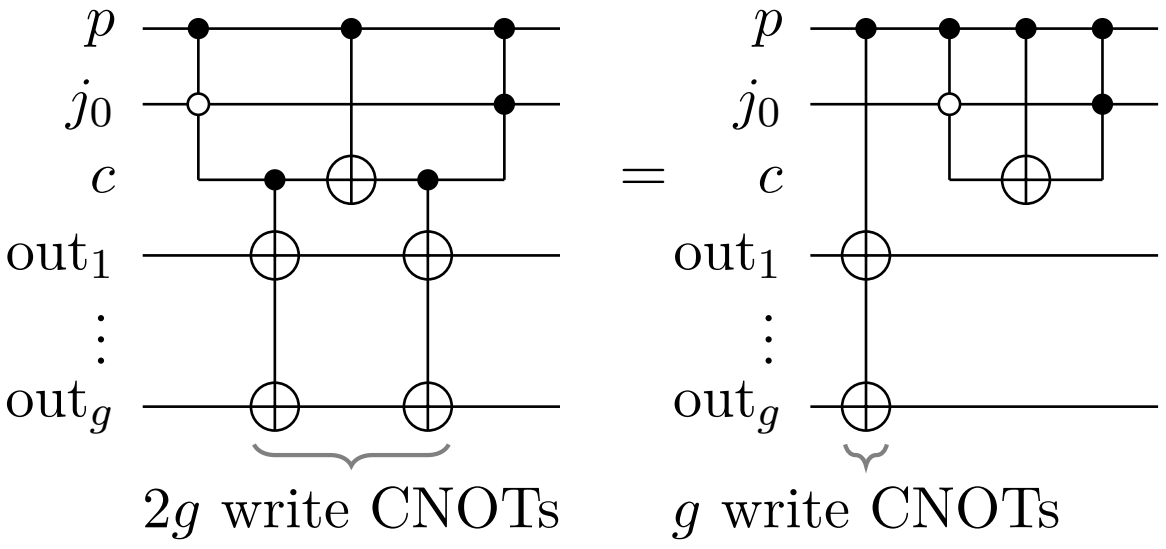
\begin{figure}[!htb]
\centering
\begin{tikzpicture}[x=0.92cm, y=1cm, line width=0.5pt,
  dot/.style={circle, fill=black, inner sep=0pt, minimum size=4pt},
  odot/.style={circle, draw, fill=white, inner sep=0pt, minimum size=4pt},
  targ/.style={circle, draw, fill=white, inner sep=0pt, minimum size=9pt, path picture={
    \draw (path picture bounding box.north) -- (path picture bounding box.south)
          (path picture bounding box.west) -- (path picture bounding box.east);}}]
\def\yp{0}\def\yj{-0.5}\def\yc{-1.0}\def\yo{-1.5}\def\yv{-2.0}\def\yg{-2.5}
\newcommand{\panel}[6]{
  \begin{scope}[xshift=0.92*#1 cm]
  \foreach \y/\name in {\yp/{p},\yj/{j_0},\yo/{\mathrm{out}_1},\yg/{\mathrm{out}_g}} {
    \draw (0,\y) -- (#6,\y);
    \node[anchor=east] at (-0.05,\y) {$\name$};
  }
  \node[anchor=east] at (-0.05,\yc) {$c$};
  \node at (-0.3,\yv+0.05) {$\vdots$};
  \draw (#3,\yc) -- (#5,\yc);
  \draw (#3,\yp) -- (#3,\yc); \node[dot] at (#3,\yp) {}; \node[odot] at (#3,\yj) {};
  \draw (#4,\yp) -- (#4,\yc); \node[dot] at (#4,\yp) {}; \node[targ] at (#4,\yc) {};
  \draw (#5,\yp) -- (#5,\yc); \node[dot] at (#5,\yp) {}; \node[dot] at (#5,\yj) {};
  \foreach \x/\yy in {#2} {
    \draw (\x,\yy) -- (\x,\yg); \node[dot] at (\x,\yy) {};
    \node[targ] at (\x,\yo) {}; \node[targ] at (\x,\yg) {};
  }
  \end{scope}}
\panel{0}{0.95/\yc, 2.05/\yc}{0.4}{1.5}{2.6}{3.0}
\draw[decorate, decoration={brace, mirror, amplitude=4pt}, gray, thick] (0.8,\yg-0.25) -- (2.2,\yg-0.25)
  node[midway, below=4pt, text=black] {$2g$ write CNOTs};
\node at (3.6,\yc) {\large $=$};
\panel{4.8}{0.4/\yp}{1.0}{1.55}{2.1}{2.5}
\draw[decorate, decoration={brace, mirror, amplitude=4pt}, gray, thick] (4.8+0.25,\yg-0.25) -- (4.8+0.55,\yg-0.25)
  node[midway, below=4pt, text=black] {$g$ write CNOTs};
\end{tikzpicture}
\caption{Tree sharing. Left: the two children of a parent node $p$, reached in turn on the ancilla $c$, each flip the same output bits $\mathrm{out}_1$ to $\mathrm{out}_g$. Right: since $c$ is $p \wedge \lnot j_0$ and then $p \wedge j_0$, the two writes together flip the outputs exactly when $p$ is $1$, so one write controlled on $p$ replaces them. Here the children have no writes of their own left, so the elbows that compute $c$ could be removed as well. That rarely happens in practice, as the children usually keep some writes and so the elbows must stay.}
\label{fig:tree-sharing-identity}
\end{figure}

Look again at \cref{fig:unoptimized}. Every write CNOT there is controlled on the same wire, \code{anc 0x2}. The other ancilla, \code{anc 0x1}, is never used to write data. Yet \code{anc 0x1} is $1$ while the walk is on addresses 2 and 3. This means a write CNOT controlled on \code{anc 0x1} could write to addresses 2 and 3 at once, for the price of one CNOT. \Cref{fig:tree-sharing-identity} shows the identity behind this.

Arranged by the addresses they cover, the ancillae and the top address bit expose a complete binary tree of possible values, which we call the \emph{selector tree} (\cref{fig:selector-tree}). We name a node by the address bits it fixes, with the symbol \code{?} denoting a free bit, so node \code{01?} covers addresses \code{010} and \code{011} (2 and 3) simultaneously.

\Cref{fig:branch-access} enumerates how every node in the tree is realized in the circuit for a particular output bit. The root \code{???} covers every address and needs no control, so its flip is a plain $X$. Its children, the halves \code{0??} and \code{1??}, are the top address bit itself, $\lnot j_2$ and $j_2$. The pairs \code{00?} to \code{11?} are the values that \code{anc 0x1} takes during the walk, and the leaves \code{000} to \code{111} are the values of \code{anc 0x2}. Unary iteration walks this tree depth first, holding the current node and its ancestors, one per level. The bands of \cref{fig:branch-access} follow that iteration order, showing that any output bit can be flipped on any node in this way, not only the single one drawn there.

\begin{figure}[tb]
\centering
\begin{subfigure}{\linewidth}
\centering
\begin{tikzpicture}[
  x=0.88cm, y=0.9cm,
  node/.style={font=\scriptsize\ttfamily, inner sep=1.5pt},
  edge/.style={gray!55},
]
\foreach \j in {0,...,7} {
  \coordinate (l\j) at (\j, 0);
  \node[font=\scriptsize, text=gray] at (\j, -0.45) {$\j$};
}
\foreach \i in {0,...,3} \coordinate (p\i) at ({2*\i + 0.5}, 1);
\foreach \i in {0,...,1} \coordinate (h\i) at ({4*\i + 1.5}, 2);
\coordinate (r) at (3.5, 3);

\foreach \i in {0,...,3} {
  \pgfmathtruncatemacro{\left}{2*\i}\pgfmathtruncatemacro{\right}{2*\i+1}
  \draw[edge] (p\i) -- (l\left); \draw[edge] (p\i) -- (l\right);
}
\foreach \i in {0,...,1} {
  \pgfmathtruncatemacro{\left}{2*\i}\pgfmathtruncatemacro{\right}{2*\i+1}
  \draw[edge] (h\i) -- (p\left); \draw[edge] (h\i) -- (p\right);
}
\draw[edge] (r) -- (h0); \draw[edge] (r) -- (h1);

\node[node, fill=white] at (r) {???};
\node[node, fill=white] at (h0) {0??};
\node[node, fill=white] at (h1) {1??};
\node[node, fill=white] at (p0) {00?};
\node[node, fill=white] at (p1) {01?};
\node[node, fill=white] at (p2) {10?};
\node[node, fill=white] at (p3) {11?};
\foreach \j/\name in {0/000,1/001,2/010,3/011,4/100,5/101,6/110,7/111}
  \node[node, fill=white] at (l\j) {\name};

\node[font=\scriptsize, text=gray, anchor=west] at (7.55, 3) {root};
\node[font=\scriptsize, text=gray, anchor=west] at (7.55, 2) {$j_2$};
\node[font=\scriptsize, text=gray, anchor=west] at (7.55, 1) {$j_2 j_1$};
\node[font=\scriptsize, text=gray, anchor=west] at (7.55, 0) {$j_2 j_1 j_0$};
\node[font=\scriptsize, text=gray, anchor=west] at (7.55, -0.45) {$j$};
\end{tikzpicture}
\caption{The selector tree for eight addresses. Each node is named by the address bits it fixes, with \code{?} for a free bit. \Cref{fig:branch-access} shows where each node is reached in the circuit.}
\label{fig:selector-tree}
\end{subfigure}

\vspace{0.8em}
\begin{subfigure}{\linewidth}
\centering
\begin{tikzpicture}
\begin{scope}[shift={(0.0,0.0)}]
\node[anchor=west, font=\footnotesize] at (-0.1,1.8200000000000003) {\textbf{bit 0}: the root only};
\node[anchor=west, font=\footnotesize, text=gray] at (-0.1,1.5000000000000002) {constant};
\draw[gray!55] (0.200,0.400) -- (0.000,0.000);
\draw[gray!55] (0.200,0.400) -- (0.400,0.000);
\draw[gray!55] (1.000,0.400) -- (0.800,0.000);
\draw[gray!55] (1.000,0.400) -- (1.200,0.000);
\draw[gray!55] (1.800,0.400) -- (1.600,0.000);
\draw[gray!55] (1.800,0.400) -- (2.000,0.000);
\draw[gray!55] (2.600,0.400) -- (2.400,0.000);
\draw[gray!55] (2.600,0.400) -- (2.800,0.000);
\draw[gray!55] (0.600,0.800) -- (0.200,0.400);
\draw[gray!55] (0.600,0.800) -- (1.000,0.400);
\draw[gray!55] (2.200,0.800) -- (1.800,0.400);
\draw[gray!55] (2.200,0.800) -- (2.600,0.400);
\draw[gray!55] (1.400,1.200) -- (0.600,0.800);
\draw[gray!55] (1.400,1.200) -- (2.200,0.800);
\fill[gray!55] (0.000,0.000) circle (1.1pt);
\fill[gray!55] (0.400,0.000) circle (1.1pt);
\fill[gray!55] (0.800,0.000) circle (1.1pt);
\fill[gray!55] (1.200,0.000) circle (1.1pt);
\fill[gray!55] (1.600,0.000) circle (1.1pt);
\fill[gray!55] (2.000,0.000) circle (1.1pt);
\fill[gray!55] (2.400,0.000) circle (1.1pt);
\fill[gray!55] (2.800,0.000) circle (1.1pt);
\fill[gray!55] (0.200,0.400) circle (1.1pt);
\fill[gray!55] (1.000,0.400) circle (1.1pt);
\fill[gray!55] (1.800,0.400) circle (1.1pt);
\fill[gray!55] (2.600,0.400) circle (1.1pt);
\fill[gray!55] (0.600,0.800) circle (1.1pt);
\fill[gray!55] (2.200,0.800) circle (1.1pt);
\fill[bitone] (1.400,1.200) circle (2.6pt);
\node[font=\footnotesize] at (0.000,-0.3) {\texttt{1}};
\node[font=\footnotesize] at (0.400,-0.3) {\texttt{1}};
\node[font=\footnotesize] at (0.800,-0.3) {\texttt{1}};
\node[font=\footnotesize] at (1.200,-0.3) {\texttt{1}};
\node[font=\footnotesize] at (1.600,-0.3) {\texttt{1}};
\node[font=\footnotesize] at (2.000,-0.3) {\texttt{1}};
\node[font=\footnotesize] at (2.400,-0.3) {\texttt{1}};
\node[font=\footnotesize] at (2.800,-0.3) {\texttt{1}};
\end{scope}
\begin{scope}[shift={(3.75,0.0)}]
\node[anchor=west, font=\footnotesize] at (-0.1,1.8200000000000003) {\textbf{bit 1}: 1 CNOT};
\node[anchor=west, font=\footnotesize, text=gray] at (-0.1,1.5000000000000002) {one node};
\draw[gray!55] (0.200,0.400) -- (0.000,0.000);
\draw[gray!55] (0.200,0.400) -- (0.400,0.000);
\draw[gray!55] (1.000,0.400) -- (0.800,0.000);
\draw[gray!55] (1.000,0.400) -- (1.200,0.000);
\draw[gray!55] (1.800,0.400) -- (1.600,0.000);
\draw[gray!55] (1.800,0.400) -- (2.000,0.000);
\draw[gray!55] (2.600,0.400) -- (2.400,0.000);
\draw[gray!55] (2.600,0.400) -- (2.800,0.000);
\draw[gray!55] (0.600,0.800) -- (0.200,0.400);
\draw[gray!55] (0.600,0.800) -- (1.000,0.400);
\draw[gray!55] (2.200,0.800) -- (1.800,0.400);
\draw[gray!55] (2.200,0.800) -- (2.600,0.400);
\draw[gray!55] (1.400,1.200) -- (0.600,0.800);
\draw[gray!55] (1.400,1.200) -- (2.200,0.800);
\fill[gray!55] (0.000,0.000) circle (1.1pt);
\fill[gray!55] (0.400,0.000) circle (1.1pt);
\fill[gray!55] (0.800,0.000) circle (1.1pt);
\fill[gray!55] (1.200,0.000) circle (1.1pt);
\fill[gray!55] (1.600,0.000) circle (1.1pt);
\fill[gray!55] (2.000,0.000) circle (1.1pt);
\fill[gray!55] (2.400,0.000) circle (1.1pt);
\fill[gray!55] (2.800,0.000) circle (1.1pt);
\fill[gray!55] (0.200,0.400) circle (1.1pt);
\fill[gray!55] (1.000,0.400) circle (1.1pt);
\fill[gray!55] (1.800,0.400) circle (1.1pt);
\fill[gray!55] (2.600,0.400) circle (1.1pt);
\fill[bitone] (0.600,0.800) circle (2.6pt);
\fill[gray!55] (2.200,0.800) circle (1.1pt);
\fill[gray!55] (1.400,1.200) circle (1.1pt);
\node[font=\footnotesize] at (0.000,-0.3) {\texttt{1}};
\node[font=\footnotesize] at (0.400,-0.3) {\texttt{1}};
\node[font=\footnotesize] at (0.800,-0.3) {\texttt{1}};
\node[font=\footnotesize] at (1.200,-0.3) {\texttt{1}};
\node[font=\footnotesize] at (1.600,-0.3) {\texttt{0}};
\node[font=\footnotesize] at (2.000,-0.3) {\texttt{0}};
\node[font=\footnotesize] at (2.400,-0.3) {\texttt{0}};
\node[font=\footnotesize] at (2.800,-0.3) {\texttt{0}};
\end{scope}
\begin{scope}[shift={(0.0,-2.9)}]
\node[anchor=west, font=\footnotesize] at (-0.1,1.8200000000000003) {\textbf{bit 2}: 2 CNOTs};
\node[anchor=west, font=\footnotesize, text=gray] at (-0.1,1.5000000000000002) {straddles the split};
\draw[gray!55] (0.200,0.400) -- (0.000,0.000);
\draw[gray!55] (0.200,0.400) -- (0.400,0.000);
\draw[gray!55] (1.000,0.400) -- (0.800,0.000);
\draw[gray!55] (1.000,0.400) -- (1.200,0.000);
\draw[gray!55] (1.800,0.400) -- (1.600,0.000);
\draw[gray!55] (1.800,0.400) -- (2.000,0.000);
\draw[gray!55] (2.600,0.400) -- (2.400,0.000);
\draw[gray!55] (2.600,0.400) -- (2.800,0.000);
\draw[gray!55] (0.600,0.800) -- (0.200,0.400);
\draw[gray!55] (0.600,0.800) -- (1.000,0.400);
\draw[gray!55] (2.200,0.800) -- (1.800,0.400);
\draw[gray!55] (2.200,0.800) -- (2.600,0.400);
\draw[gray!55] (1.400,1.200) -- (0.600,0.800);
\draw[gray!55] (1.400,1.200) -- (2.200,0.800);
\fill[gray!55] (0.000,0.000) circle (1.1pt);
\fill[gray!55] (0.400,0.000) circle (1.1pt);
\fill[gray!55] (0.800,0.000) circle (1.1pt);
\fill[gray!55] (1.200,0.000) circle (1.1pt);
\fill[gray!55] (1.600,0.000) circle (1.1pt);
\fill[gray!55] (2.000,0.000) circle (1.1pt);
\fill[gray!55] (2.400,0.000) circle (1.1pt);
\fill[gray!55] (2.800,0.000) circle (1.1pt);
\fill[gray!55] (0.200,0.400) circle (1.1pt);
\fill[bitone] (1.000,0.400) circle (2.6pt);
\fill[bitone] (1.800,0.400) circle (2.6pt);
\fill[gray!55] (2.600,0.400) circle (1.1pt);
\fill[gray!55] (0.600,0.800) circle (1.1pt);
\fill[gray!55] (2.200,0.800) circle (1.1pt);
\fill[gray!55] (1.400,1.200) circle (1.1pt);
\node[font=\footnotesize] at (0.000,-0.3) {\texttt{0}};
\node[font=\footnotesize] at (0.400,-0.3) {\texttt{0}};
\node[font=\footnotesize] at (0.800,-0.3) {\texttt{1}};
\node[font=\footnotesize] at (1.200,-0.3) {\texttt{1}};
\node[font=\footnotesize] at (1.600,-0.3) {\texttt{1}};
\node[font=\footnotesize] at (2.000,-0.3) {\texttt{1}};
\node[font=\footnotesize] at (2.400,-0.3) {\texttt{0}};
\node[font=\footnotesize] at (2.800,-0.3) {\texttt{0}};
\end{scope}
\begin{scope}[shift={(3.75,-2.9)}]
\node[anchor=west, font=\footnotesize] at (-0.1,1.8200000000000003) {\textbf{bit 3}: 3 CNOTs, not 4};
\node[anchor=west, font=\footnotesize, text=gray] at (-0.1,1.5000000000000002) {overshoot, then correct};
\draw[gray!55] (0.200,0.400) -- (0.000,0.000);
\draw[gray!55] (0.200,0.400) -- (0.400,0.000);
\draw[gray!55] (1.000,0.400) -- (0.800,0.000);
\draw[gray!55] (1.000,0.400) -- (1.200,0.000);
\draw[gray!55] (1.800,0.400) -- (1.600,0.000);
\draw[gray!55] (1.800,0.400) -- (2.000,0.000);
\draw[gray!55] (2.600,0.400) -- (2.400,0.000);
\draw[gray!55] (2.600,0.400) -- (2.800,0.000);
\draw[gray!55] (0.600,0.800) -- (0.200,0.400);
\draw[gray!55] (0.600,0.800) -- (1.000,0.400);
\draw[gray!55] (2.200,0.800) -- (1.800,0.400);
\draw[gray!55] (2.200,0.800) -- (2.600,0.400);
\draw[gray!55] (1.400,1.200) -- (0.600,0.800);
\draw[gray!55] (1.400,1.200) -- (2.200,0.800);
\fill[gray!55] (0.000,0.000) circle (1.1pt);
\fill[gray!55] (0.400,0.000) circle (1.1pt);
\fill[bitone] (0.800,0.000) circle (2.6pt);
\fill[gray!55] (1.200,0.000) circle (1.1pt);
\fill[gray!55] (1.600,0.000) circle (1.1pt);
\fill[gray!55] (2.000,0.000) circle (1.1pt);
\fill[bitone] (2.400,0.000) circle (2.6pt);
\fill[gray!55] (2.800,0.000) circle (1.1pt);
\fill[gray!55] (0.200,0.400) circle (1.1pt);
\fill[gray!55] (1.000,0.400) circle (1.1pt);
\fill[gray!55] (1.800,0.400) circle (1.1pt);
\fill[gray!55] (2.600,0.400) circle (1.1pt);
\fill[bitone] (0.600,0.800) circle (2.6pt);
\fill[gray!55] (2.200,0.800) circle (1.1pt);
\fill[gray!55] (1.400,1.200) circle (1.1pt);
\node[font=\footnotesize] at (0.000,-0.3) {\texttt{1}};
\node[font=\footnotesize] at (0.400,-0.3) {\texttt{1}};
\node[font=\footnotesize] at (0.800,-0.3) {\texttt{0}};
\node[font=\footnotesize] at (1.200,-0.3) {\texttt{1}};
\node[font=\footnotesize] at (1.600,-0.3) {\texttt{0}};
\node[font=\footnotesize] at (2.000,-0.3) {\texttt{0}};
\node[font=\footnotesize] at (2.400,-0.3) {\texttt{1}};
\node[font=\footnotesize] at (2.800,-0.3) {\texttt{0}};
\end{scope}
\end{tikzpicture}
\caption{Where each output bit of \cref{tab:tree-sharing} places its write CNOTs on the tree. Filled nodes carry a CNOT, or an unconditional $X$ at the root, and the digits below the leaves are that bit's value at each address. \Cref{fig:tree-shared} shows the resulting circuit.}
\label{fig:fitch-trees}
\end{subfigure}
\caption{The selector tree, and how tree sharing uses it.}
\label{fig:tree}
\end{figure}

\begin{figure*}[!t]
\centering
\includegraphics[width=0.72\linewidth]{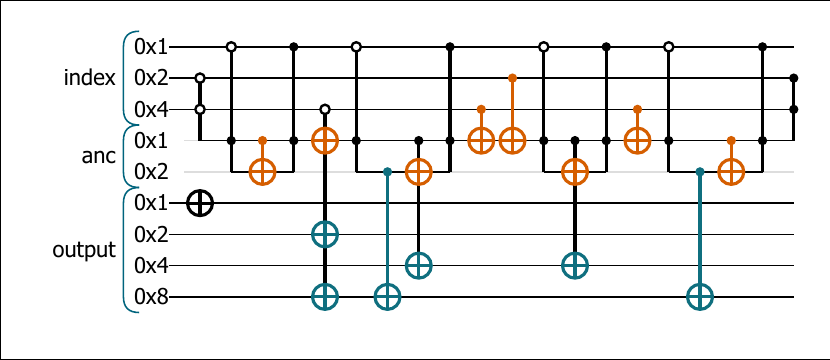}

\vspace{0.3em}
\cnotlegend
\caption{The tree QROM implementing \cref{tab:tree-sharing}, with the write CNOTs placed as in \cref{fig:fitch-trees}. 14 CNOTs: six write CNOTs and eight tree CNOTs. Reading left to right, the lone $X$ on \code{output 0x1} is bit 0's offset. The gate controlled on $\lnot j_2$ moves \code{anc 0x1} to \code{01?} and also carries the write CNOTs for bits 1 and 3 on node \code{0??}, onto \code{output 0x2} and \code{output 0x8}. The two write CNOTs on \code{output 0x4} are bit 2's pair, on nodes \code{01?} and \code{10?}, each sharing its control with a tree CNOT. The two remaining write CNOTs on \code{output 0x8} are bit 3's corrections at addresses 2 and 6.}
\label{fig:tree-shared}
\end{figure*}

The unoptimized circuit places every write CNOT on a leaf. A \emph{tree QROM} also allows write CNOTs on internal nodes. We use this name for the construction with tree sharing alone. Tree sharing chooses, for each output bit, the nodes that cover its pattern of ones with the fewest write CNOTs.

Each output bit is solved independently, against the same tree. For \cref{tab:tree-sharing}, the four bits come out differently (\cref{fig:fitch-trees}):
\begin{itemize}
\item \textbf{Bit 0} is $1$ at every address, so it needs no CNOT at all: a single unconditional $X$ applied before the walk sets it at every address. Eight CNOTs become one unconditional $X$.
\item \textbf{Bit 1} is $1$ exactly on the left half of the addresses: one CNOT on the node covering addresses $0$--$3$. Four CNOTs become one.
\item \textbf{Bit 2} is $1$ on addresses $2$ through $5$. That run straddles the top split of the tree, so no single node covers it, but two nodes do, those covering $2$--$3$ and $4$--$5$. Four CNOTs become two.
\item \textbf{Bit 3} has the pattern $11010010$, which costs four CNOTs placed one per address. Instead, the optimum flips the whole left-half node, which is wrong for address $2$, and corrects it with a second CNOT on the leaf of address $2$ and a third on the leaf of address $6$. Three CNOTs, one fewer than placing the ones directly: overshooting and correcting the overshoot beats being right the first time.
\end{itemize}
Twenty write CNOTs become six, and the circuit drops from 28 CNOTs to 14 (\cref{fig:tree-shared}).

\subsection{Optimized CNOT placement in the tree}

When looking at \cref{fig:fitch-trees}, a natural first guess is to add a write CNOT to a node whenever most of the addresses below it on the selector tree are $1$. This majority rule is optimal up to eight addresses, but a simple counterexample can be found at sixteen addresses. The optimal solution turns out to be Fitch's algorithm~\cite{fitch1971toward,hartigan1973minimum}, which was built to reconstruct phylogenetic trees. It's surprising to find it at work inside a quantum circuit, so we give a walkthrough in \Cref{app:fitch}. However, in practice, the difference hardly matters. On the DFTHC table of \cref{sec:df-thc} it costs 260 extra CNOTs, or 1.4\%. We use the optimal solution anyway because it's still pretty fast and squeezes out a little more performance.

\section{Output frames}
\label{sec:target-frames}

Now we're on the second technique we've used to compress data loading circuits: output frames. An output frame changes which output bits a write CNOT affects by temporarily rewiring the output register.

\begin{definition}[Output frame]
Let $\mathrm{out}_1$ and $\mathrm{out}_2$ be output qubits. An \emph{output frame} is the conjugation of the load by $\cnot{\mathrm{out}_1}{\mathrm{out}_2}$, applied once before the load and once after it. Several output frames can be applied together, and their CNOTs then form a network on the output register.
\end{definition}

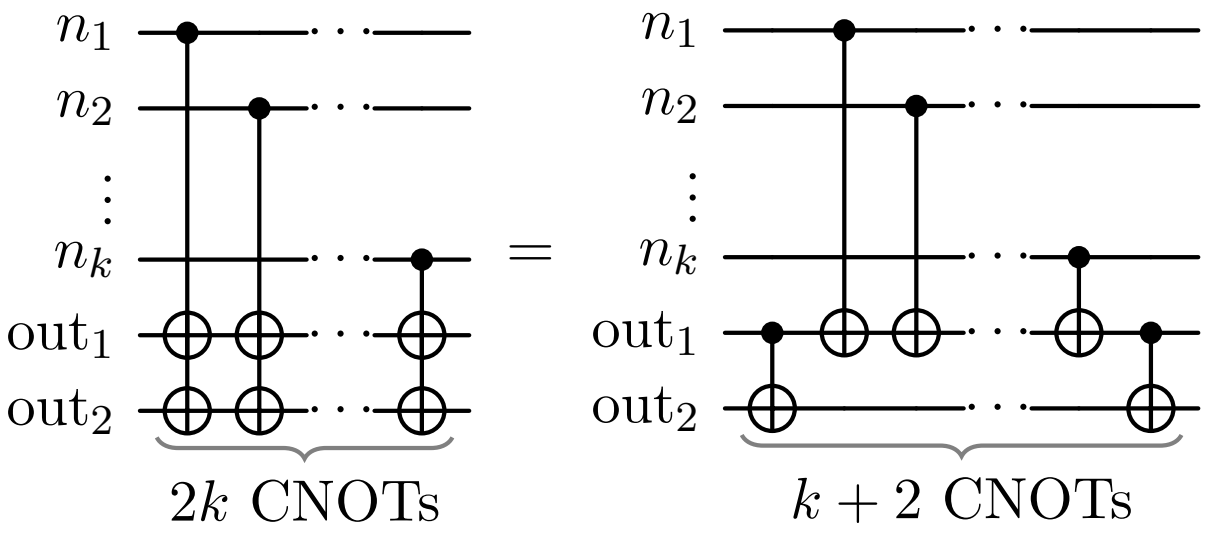
\begin{figure}[!htb]
  \centering
\begin{tabular}{@{}c@{\hspace{0.3em}}c@{\hspace{0.3em}}c@{}}
\begin{quantikz}[row sep={0.5cm,between origins}, column sep=0.15cm, baseline=(current bounding box.center), execute at end picture={\cnotbrace{6}{2}{5}{$2k$ CNOTs}}]
\lstick{$n_1$} & \ctrl{5} & & \push{\cdots} & & \\
\lstick{$n_2$} & & \ctrl{4} & \push{\cdots} & & \\
\lstick{$\vdots$} \setwiretype{n} & & & & & \\
\lstick{$n_k$} & & & \push{\cdots} & \ctrl{2} & \\
\lstick{$\mathrm{out}_1$} & \targ{} & \targ{} & \push{\cdots} & \targ{} & \\
\lstick{$\mathrm{out}_2$} & \targ{} & \targ{} & \push{\cdots} & \targ{} &
\end{quantikz}
& {\large $=$} &
\begin{quantikz}[row sep={0.5cm,between origins}, column sep=0.15cm, baseline=(current bounding box.center), execute at end picture={\cnotbrace{6}{2}{7}{$k+2$ CNOTs}}]
\lstick{$n_1$} & & \ctrl{4} & & \push{\cdots} & & & \\
\lstick{$n_2$} & & & \ctrl{3} & \push{\cdots} & & & \\
\lstick{$\vdots$} \setwiretype{n} & & & & & & & \\
\lstick{$n_k$} & & & & \push{\cdots} & \ctrl{1} & & \\
\lstick{$\mathrm{out}_1$} & \ctrl{1} & \targ{} & \targ{} & \push{\cdots} & \targ{} & \ctrl{1} & \\
\lstick{$\mathrm{out}_2$} & \targ{} & & & \push{\cdots} & & \targ{} &
\end{quantikz}
\end{tabular}

  \caption{An example output frame. Left: $k$ addresses, selected by the controls $n_1$ to $n_k$, each flip both $\mathrm{out}_1$ and $\mathrm{out}_2$. Right: with $\cnot{\mathrm{out}_1}{\mathrm{out}_2}$ on either side of the load, each address flips only $\mathrm{out}_1$, and inside the pair a write CNOT targeting $\mathrm{out}_1$ also lands on $\mathrm{out}_2$. The cost is $k+2$ CNOTs instead of $2k$, and $k+1$ when the opening CNOT can be deleted (\cref{sec:clean-target}).}
  \label{fig:target-frame}
  \end{figure}

Inside an output frame, a write CNOT targeting $\mathrm{out}_1$ also lands on $\mathrm{out}_2$, so an address whose word sets both bits needs to flip only $\mathrm{out}_1$ (\cref{fig:target-frame}). For $k$ such addresses, the frame replaces $2k$ write CNOTs by $k+2$ CNOTs, so it breaks even at two shared addresses and pays from three.

Let $a$ and $b$ be two rows of a data table like \cref{tab:tree-sharing}. Write $\abs{a}$ for the Hamming weight of $a$. Loading each $1$ separately requires $\abs{a}$ write CNOTs. An output frame replaces row $b$ by $a \oplus b$ and adds two CNOTs. It therefore pays when
\begin{equation}
\abs{a \oplus b} + 2 < \abs{b}.
\label{eq:frame-cost}
\end{equation}
The XOR must therefore remove at least three ones from $b$.

With tree sharing, let $C_{\mathrm{tree}}(a)$ be the minimum number of write CNOTs for row $a$ on the fixed selector tree. Unconditional $X$ gates do not contribute to this count. The criterion becomes
\begin{equation}
C_{\mathrm{tree}}(a \oplus b) + 2 < C_{\mathrm{tree}}(b).
\end{equation}

\subsection{An example isolating the output frame}

Tree sharing and output frames compress data in very different ways. Tree sharing needs structure \emph{along the tree}, while an output frame needs structure \emph{across the output bits}. \cref{tab:target-frame} is constructed to show where output frames succeed and tree sharing fails. Every $1$ in the table has a $0$ as its sibling, so CNOTs on inner nodes don't help. XORing bit 0 into each other row gives \cref{tab:xor-rows}.

\begin{table}[!htb]
\centering
\setlength{\tabcolsep}{4pt}
\begin{tabular}{l*{8}{c}}
\toprule
address & 0 & 1 & 2 & 3 & 4 & 5 & 6 & 7 \\
\midrule
bit 0 & \one & \zero & \one & \zero & \one & \zero & \one & \zero \\
bit 1 & \one & \zero & \one & \zero & \one & \zero & \one & \zero \\
bit 2 & \zero & \one & \zero & \one & \zero & \one & \zero & \one \\
bit 3 & \one & \zero & \one & \zero & \zero & \zero & \zero & \zero \\
\midrule
word & 11 & 4 & 11 & 4 & 3 & 4 & 3 & 4 \\
\bottomrule
\end{tabular}

\caption{The second example table, built to show output frames: its bits are correlated with bit 0, but every $1$ has a $0$ at its sibling address, so tree sharing finds nothing.}
\label{tab:target-frame}
\end{table}

\begin{table}[!htb]
\centering
\small
\setlength{\tabcolsep}{1.8pt}
\begin{tabular}{lcrcrl}
\toprule
 & \multicolumn{2}{c}{as given} & \multicolumn{2}{c}{$\oplus$ bit 0} & \\
\cmidrule(lr){2-3}\cmidrule(lr){4-5}
 & row & CNOTs & row & CNOTs & frame \\
\midrule
bit 0 & \texttt{10101010} & 4 & \multicolumn{3}{l}{the control} \\
bit 1 & \texttt{10101010} & 4 & \texttt{00000000} & 0 & accepted \\
bit 2 & \texttt{01010101} & 4 & \texttt{11111111} & 0 & accepted \\
bit 3 & \texttt{10100000} & 2 & \texttt{00001010} & 2 & declined \\
\bottomrule
\end{tabular}
\caption{Each row of \cref{tab:target-frame} before and after bit 0 is XORed into it, with the write CNOTs it then requires and whether the search accepts the frame.}
\label{tab:xor-rows}
\end{table}

\begin{figure*}[!t]
\centering
\begin{subfigure}{0.49\linewidth}
\centering
\includegraphics[width=\linewidth]{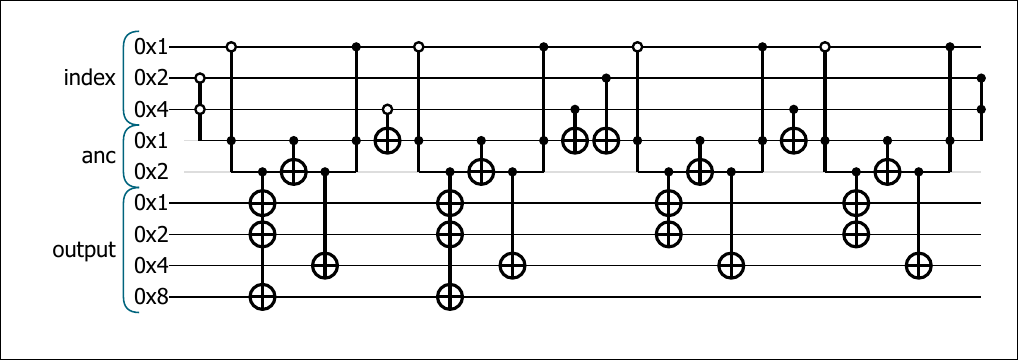}
\caption{Before: 14 write CNOTs, all on leaves. 22 CNOTs.}
\end{subfigure}\hfill
\begin{subfigure}{0.49\linewidth}
\centering
\includegraphics[width=0.916\linewidth]{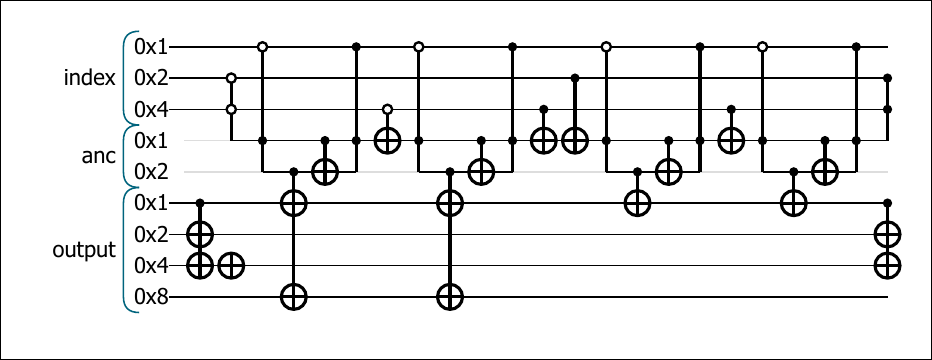}
\caption{After: two output frames and six write CNOTs. 18 CNOTs.}
\end{subfigure}
\caption{The tree QROM for \cref{tab:target-frame} before and after applying output frames.}
\label{fig:target-frame-circuits}
\end{figure*}

\begin{itemize}
\item \textbf{Bit 1} is a copy of bit 0, so the XOR erases it: four CNOTs become none.
\item \textbf{Bit 2} is the complement of bit 0. The XOR turns it into all ones, which needs one unconditional $X$ and no CNOT. Four CNOTs again become none.
\item \textbf{Bit 3} is the first half of bit 0, and the XOR returns the second half: two CNOTs either way. The search declines this frame, because a frame that removes no write CNOTs still costs two CNOTs.
\end{itemize}
Bit 2 demonstrates that copies and complements are equally good: XOR removes both. Fourteen write CNOTs become six, and four CNOTs pay for the two output frames; the circuit drops from 22 to 18 CNOTs (\cref{fig:target-frame-circuits}). Every remaining write CNOT is still on a leaf, so the saving is the output frame's alone.

\subsection{The two techniques compound}
\label{sec:compound}

\begin{figure*}[!t]
\centering
\begin{subfigure}{0.49\linewidth}
\centering
\includegraphics[width=\linewidth]{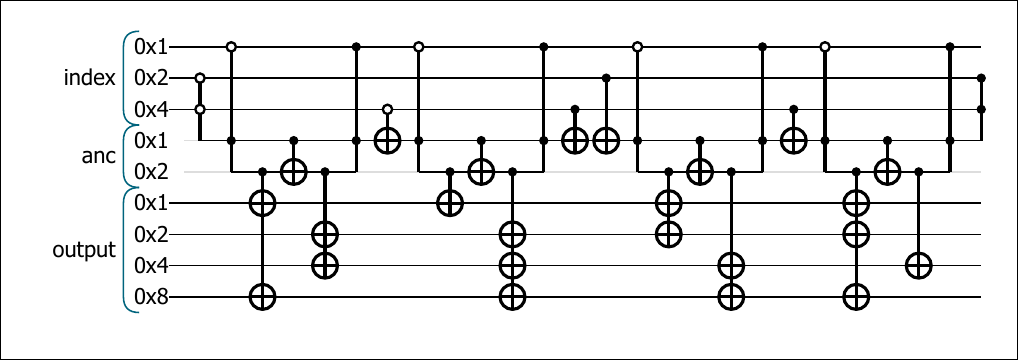}
\caption{Tree sharing alone doesn't help. 24 CNOTs total.}
\end{subfigure}\hfill
\begin{subfigure}{0.49\linewidth}
\centering
\includegraphics[width=0.977\linewidth]{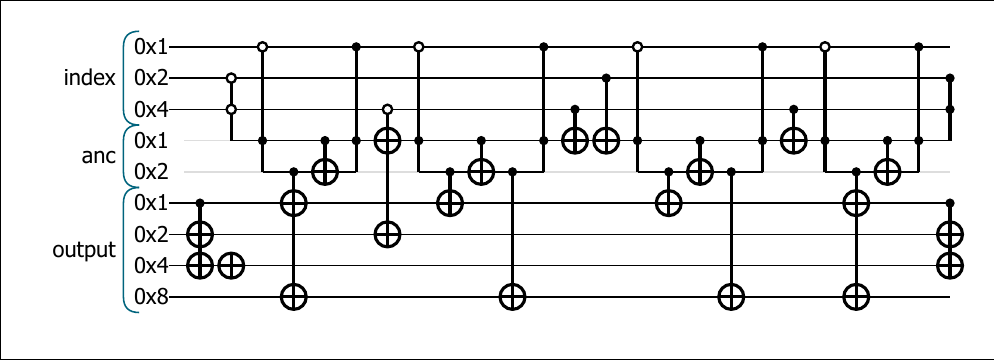}
\caption{Output frames, then tree sharing. 21 CNOTs.}
\label{fig:compound-after}
\end{subfigure}
\caption{The tree QROM for \cref{tab:compound} before and after applying output frames. Neither technique finds the saving on its own.}
\label{fig:compound-circuits}
\end{figure*}

In practice the first two techniques feed each other: an output frame rewrites the rows, and the tree then has a fresh chance to share the rewritten ones. In \cref{tab:compound}, bit 0 alternates, so tree sharing cannot help it, and every other bit is bit 0 XORed with a simple pattern, so tree sharing cannot help them either. Tree sharing alone leaves 16 write CNOTs, all on leaves, for 24 CNOTs. Two output frames bring the circuit to 21 (\cref{fig:compound-circuits}): $\cnot{\mathrm{out}_0}{\mathrm{out}_1}$ and $\cnot{\mathrm{out}_0}{\mathrm{out}_2}$, where $\mathrm{out}_i$ is the output qubit of bit $i$.

\begin{table}[!htb]
\centering
\setlength{\tabcolsep}{4pt}
\begin{tabular}{l*{8}{c}}
\toprule
address & 0 & 1 & 2 & 3 & 4 & 5 & 6 & 7 \\
\midrule
bit 0 & \one & \zero & \one & \zero & \one & \zero & \one & \zero \\
bit 1 & \zero & \one & \zero & \one & \one & \zero & \one & \zero \\
bit 2 & \zero & \one & \zero & \one & \zero & \one & \zero & \one \\
bit 3 & \one & \zero & \zero & \one & \zero & \one & \one & \zero \\
\midrule
word & 9 & 6 & 1 & 14 & 3 & 12 & 11 & 4 \\
\bottomrule
\end{tabular}

\caption{The third example table, built to show the two techniques compounding: each bit other than bit 0 is bit 0 XORed with a pattern tree sharing can use.}
\label{tab:compound}
\end{table}

\begin{itemize}
\item \textbf{Bit 1.} The frame $\cnot{\mathrm{out}_0}{\mathrm{out}_1}$ turns its row into $11110000$, a run over the first four addresses, which is exactly the shape tree sharing needs. It becomes the single CNOT on the node covering addresses $0$--$3$ in \cref{fig:compound-after}. The frame pays only because tree sharing can then use the rewritten bit.
\item \textbf{Bit 2} is the complement of bit 0, as in \cref{tab:target-frame}, so the frame $\cnot{\mathrm{out}_0}{\mathrm{out}_2}$ leaves all ones, covered by a single unconditional $X$.
\item \textbf{Bit 3} is left alone. The frame $\cnot{\mathrm{out}_0}{\mathrm{out}_3}$ turns it into $00111100$, two CNOTs instead of four, which only pays for the frame's two CNOTs, so the search declines it.
\end{itemize}

\subsection{Assuming a clean target register}
\label{sec:clean-target}

Everything so far implements the general XOR oracle of \cref{eq:xor-oracle}, on an output register that may already hold a value. Often, though, the output register is freshly allocated.

\begin{assumption}{clean target}
From here on, every circuit and CNOT count in this paper assumes the output register starts in $\ket{0^b}$, so that the QROM implements $$\ket{j}\ket{0^b} \mapsto \ket{j}\ket{d_j}.$$ The only exception is the dirty register inside SelectCopy (\cref{sec:selectcopy}).
\end{assumption}

\begin{figure*}[!t]
\centering
\includegraphics[width=0.75\linewidth]{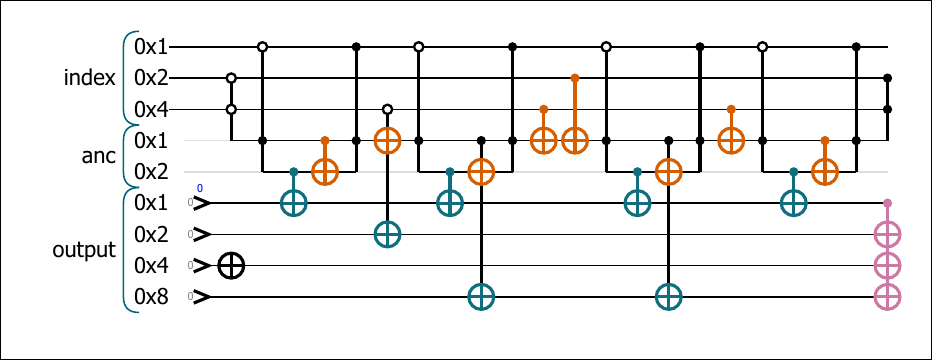}

\vspace{0.3em}
\cnotlegendframes
\caption{Trees and Frames applied to \cref{tab:compound} using tree sharing and output frames. The output register starts in $\ket{0^b}$, as assumed from \cref{sec:clean-target} on. The search now also takes the output frame on bit 3, so three output frames share the control $\mathrm{out}_0$. Their opening CNOTs have been removed. Every control they read is zero on $\ket{0^b}$, so they would do nothing. Only the closing CNOTs, one fan-out on the right, remain. 18 CNOTs.}
\label{fig:clean-target}
\end{figure*}

Each CNOT leaves $\ket{0^b}$ unchanged, so the opening half of any set of output frames does too, and can be deleted. The closing half remains, so the register still ends holding $d_j$ (\cref{fig:clean-target}). This deletes two CNOTs from \cref{fig:target-frame-circuits}, leaving sixteen.

The saving is larger than the gates it deletes. Deleting the opening halves what an output frame costs, from two CNOTs to one. A frame that removes two write CNOTs now pays off, and one that removes a single write CNOT, formerly a loss, is now a tie.

In \cref{tab:compound}, this makes the frame on bit 3 worth establishing after all! $\cnot{\mathrm{out}_0}{\mathrm{out}_3}$, which the search declined in \cref{sec:compound}, removes two write CNOTs for one CNOT. The clean-target search adds it, and with the openings deleted, that circuit drops from 21 CNOTs to 18 (\cref{fig:clean-target}).

\begin{algorithm}[!b]
\caption{Greedy output-frame search on a clean target. $\textsc{TreeFlips}(r)$ returns $C_{\mathrm{tree}}(r)$.}
\label{alg:target-frame}
\small
\begin{algorithmic}[1]
\For{every output bit $j$}
  \State $\text{cost}[j] \gets \Call{TreeFlips}{\text{bit } j}$
\EndFor
\Loop
  \For{ordered pairs $(c, t)$ of output bits, $c \ne t$}
    \State $F(c, t) \gets \Call{TreeFlips}{\text{bit } t \oplus \text{bit } c}$
    \State $\Delta(c,t) \gets F(c, t) - \text{cost}[t] + 1$
  \EndFor
  \State $(c, t) \gets \arg\min \Delta(c,t)$
  \If{$\Delta(c,t) \ge 0$} \textbf{break} \EndIf
  \State bit $t \gets$ bit $t$ $\oplus$ bit $c$
  \State $\text{cost}[t] \gets F(c,t)$
  \State add $\cnot{c}{t}$ to the list of frames 
\EndLoop
\State \Return the frames and the rewritten bits
\end{algorithmic}
\end{algorithm}

\subsection{The output-frame search}
\label{sec:target-frame-search}

The output-frame search we implemented chooses the frames first, scoring each with the tree optimizer (\cref{alg:target-frame}). On the DFTHC circuit, this empirically beat doing tree sharing first and then optimizing the output frames to that.

The search accepts only frames that pay. A tie, an output frame that leaves the total unchanged, still rewrites an output bit, and the rewritten bit can make available an output frame that removes several write CNOTs. Accepting ties does lower the count, by 0.76\% on DFTHC. But the extra frames use up correlation that the ancilla frames of \cref{sec:ancillae-frames} would otherwise exploit, and the finished circuit comes out 1.2\% worse.

\section{Ancilla frames}
\label{sec:ancillae-frames}

Both techniques so far have kept the qubit cost the same. At any point during the unary-iteration QROM, each ancilla corresponds to a node and its ancestors on the selector tree. The third technique deliberately breaks this constraint by spending a few more CNOTs to keep many nodes' ancillae alive at once. The extra qubits make ancilla frames more effective, because an ancilla frame shares one set of write CNOTs between two nodes whose ancillae are alive at the same time.

\Cref{sec:segments} shows how to allocate the extra ancillae by cutting the selector tree into live subtrees, whose nodes stay alive together, and how each ancilla is released without a CNOT. \Cref{sec:ancillae-frame} defines the ancilla frame and shows its saving, alongside a local output frame, on a small example. Then in \cref{sec:frame-search} we show how the frames are chosen, by greedily taking the pair of nodes or output bits whose frame saves the most CNOTs.

\subsection{Live subtrees}
\label{sec:segments}

\begin{definition}[Live subtree]
Fix a \emph{subtree height} $h$. Each subtree of height $h$ at the bottom of the selector tree is a \emph{live subtree}. Above the live subtrees, the tree is walked as usual. Inside a live subtree, every node in the subtree gets its own qubit until the live subtree ends. The next live subtree then reuses the clean ancillae from the previous one.
\end{definition}

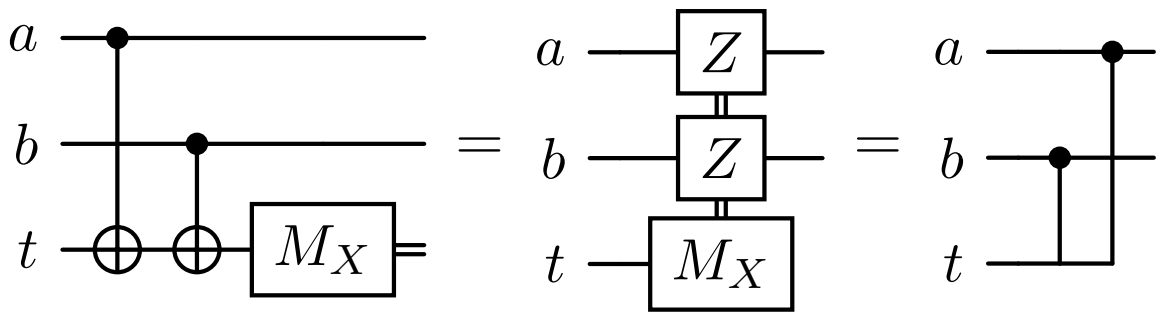
\begin{figure}[!b]
\centering
\begin{tabular}{@{}c@{\hspace{0.2em}}c@{\hspace{0.2em}}c@{\hspace{0.2em}}c@{\hspace{0.2em}}c@{}}
\begin{quantikz}[row sep={0.7cm,between origins}, column sep=0.2cm, baseline=(current bounding box.center)]
\lstick{$a$} & \ctrl{2} & & & \\
\lstick{$b$} & & \ctrl{1} & & \\
\lstick{$t$} & \targ{} & \targ{} & \gate{M_X} & \setwiretype{c}
\end{quantikz}
& {\large $=$} &
\begin{quantikz}[row sep={0.7cm,between origins}, column sep=0.2cm, baseline=(current bounding box.center)]
\lstick{$a$} & & \gate{Z} & \\
\lstick{$b$} & & \gate{Z} & \\
\lstick{$t$} & & \gate{M_X} \wire[u][2]{c} & \setwiretype{n}
\end{quantikz}
& {\large $=$} &
\begin{quantikz}[row sep={0.7cm,between origins}, column sep=0.2cm, baseline=(current bounding box.center)]
\lstick{$a$} & & & \ctrl{2} & \\
\lstick{$b$} & & \ctrl{1} & & \\
\lstick{$t$} & & & & \setwiretype{n}
\end{quantikz}
\end{tabular}

\caption{Releasing an ancilla $t$ that holds the XOR of two qubits $a$ and $b$. The CNOTs that built it, followed by an X-basis measurement (left), equal the measurement followed by a classically controlled $Z$ on each of $a$ and $b$ (middle), which only update the Pauli frame. The same release written as two single-control right elbows (right) can be confusing: the first looks like a control with no target, since $t$ survives it.}
\label{fig:free-closing}
\end{figure}

\begin{figure*}[!t]
\centering
\begin{subfigure}{\linewidth}
\begin{minipage}[c]{0.2\linewidth}\centering
\begin{tikzpicture}
\draw[gray!55] (0.180,0.420) -- (0.000,0.000);
\draw[gray!55] (0.180,0.420) -- (0.360,0.000);
\draw[gray!55] (0.900,0.420) -- (0.720,0.000);
\draw[gray!55] (0.900,0.420) -- (1.080,0.000);
\draw[gray!55] (1.620,0.420) -- (1.440,0.000);
\draw[gray!55] (1.620,0.420) -- (1.800,0.000);
\draw[gray!55] (2.340,0.420) -- (2.160,0.000);
\draw[gray!55] (2.340,0.420) -- (2.520,0.000);
\draw[gray!55] (0.540,0.840) -- (0.180,0.420);
\draw[gray!55] (0.540,0.840) -- (0.900,0.420);
\draw[gray!55] (1.980,0.840) -- (1.620,0.420);
\draw[gray!55] (1.980,0.840) -- (2.340,0.420);
\draw[gray!55] (1.260,1.260) -- (0.540,0.840);
\draw[gray!55] (1.260,1.260) -- (1.980,0.840);
\filldraw[fill=white, draw=black, thin] (0.000,0.000) circle (2.1pt);
\filldraw[fill=white, draw=black, thin] (0.360,0.000) circle (2.1pt);
\filldraw[fill=white, draw=black, thin] (0.720,0.000) circle (2.1pt);
\filldraw[fill=white, draw=black, thin] (1.080,0.000) circle (2.1pt);
\filldraw[fill=white, draw=black, thin] (1.440,0.000) circle (2.1pt);
\filldraw[fill=white, draw=black, thin] (1.800,0.000) circle (2.1pt);
\filldraw[fill=white, draw=black, thin] (2.160,0.000) circle (2.1pt);
\filldraw[fill=white, draw=black, thin] (2.520,0.000) circle (2.1pt);
\filldraw[fill=white, draw=black, thin] (0.180,0.420) circle (2.1pt);
\filldraw[fill=white, draw=black, thin] (0.900,0.420) circle (2.1pt);
\filldraw[fill=white, draw=black, thin] (1.620,0.420) circle (2.1pt);
\filldraw[fill=white, draw=black, thin] (2.340,0.420) circle (2.1pt);
\filldraw[fill=white, draw=black, thin] (0.540,0.840) circle (2.1pt);
\filldraw[fill=white, draw=black, thin] (1.980,0.840) circle (2.1pt);
\fill[gray!55] (1.260,1.260) circle (1.1pt);
\end{tikzpicture}\end{minipage}\hfill
\begin{minipage}[c]{0.78\linewidth}\centering\includegraphics[width=\linewidth]{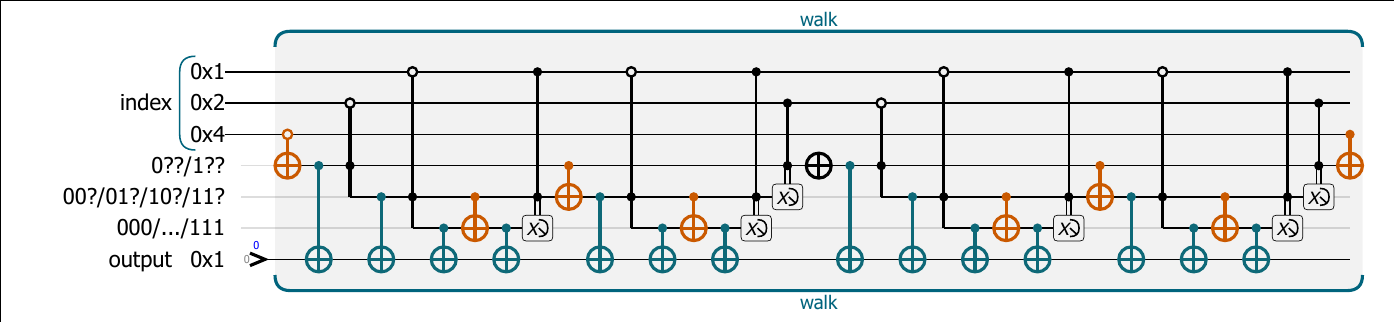}\end{minipage}
\caption{$h = 0$: no live subtrees, only the walk. 3 ancillae, 8 tree CNOTs.}
\label{fig:alloc-h0}
\end{subfigure}

\vspace{0.6em}
\begin{subfigure}{\linewidth}
\begin{minipage}[c]{0.2\linewidth}\centering
\begin{tikzpicture}
\fill[bitone!12, rounded corners=2pt] (-0.160,-0.16) rectangle (0.520,0.160);
\fill[bitone!12, rounded corners=2pt] (0.560,-0.16) rectangle (1.240,0.160);
\fill[bitone!12, rounded corners=2pt] (1.280,-0.16) rectangle (1.960,0.160);
\fill[bitone!12, rounded corners=2pt] (2.000,-0.16) rectangle (2.680,0.160);
\draw[gray!55] (0.180,0.420) -- (0.000,0.000);
\draw[gray!55] (0.180,0.420) -- (0.360,0.000);
\draw[gray!55] (0.900,0.420) -- (0.720,0.000);
\draw[gray!55] (0.900,0.420) -- (1.080,0.000);
\draw[gray!55] (1.620,0.420) -- (1.440,0.000);
\draw[gray!55] (1.620,0.420) -- (1.800,0.000);
\draw[gray!55] (2.340,0.420) -- (2.160,0.000);
\draw[gray!55] (2.340,0.420) -- (2.520,0.000);
\draw[gray!55] (0.540,0.840) -- (0.180,0.420);
\draw[gray!55] (0.540,0.840) -- (0.900,0.420);
\draw[gray!55] (1.980,0.840) -- (1.620,0.420);
\draw[gray!55] (1.980,0.840) -- (2.340,0.420);
\draw[gray!55] (1.260,1.260) -- (0.540,0.840);
\draw[gray!55] (1.260,1.260) -- (1.980,0.840);
\fill[bitone] (0.000,0.000) circle (2.1pt);
\fill[bitone] (0.360,0.000) circle (2.1pt);
\fill[bitone] (0.720,0.000) circle (2.1pt);
\fill[bitone] (1.080,0.000) circle (2.1pt);
\fill[bitone] (1.440,0.000) circle (2.1pt);
\fill[bitone] (1.800,0.000) circle (2.1pt);
\fill[bitone] (2.160,0.000) circle (2.1pt);
\fill[bitone] (2.520,0.000) circle (2.1pt);
\filldraw[fill=white, draw=black, thin] (0.180,0.420) circle (2.1pt);
\filldraw[fill=white, draw=black, thin] (0.900,0.420) circle (2.1pt);
\filldraw[fill=white, draw=black, thin] (1.620,0.420) circle (2.1pt);
\filldraw[fill=white, draw=black, thin] (2.340,0.420) circle (2.1pt);
\filldraw[fill=white, draw=black, thin] (0.540,0.840) circle (2.1pt);
\filldraw[fill=white, draw=black, thin] (1.980,0.840) circle (2.1pt);
\fill[gray!55] (1.260,1.260) circle (1.1pt);
\end{tikzpicture}\end{minipage}\hfill
\begin{minipage}[c]{0.78\linewidth}\centering\includegraphics[width=\linewidth]{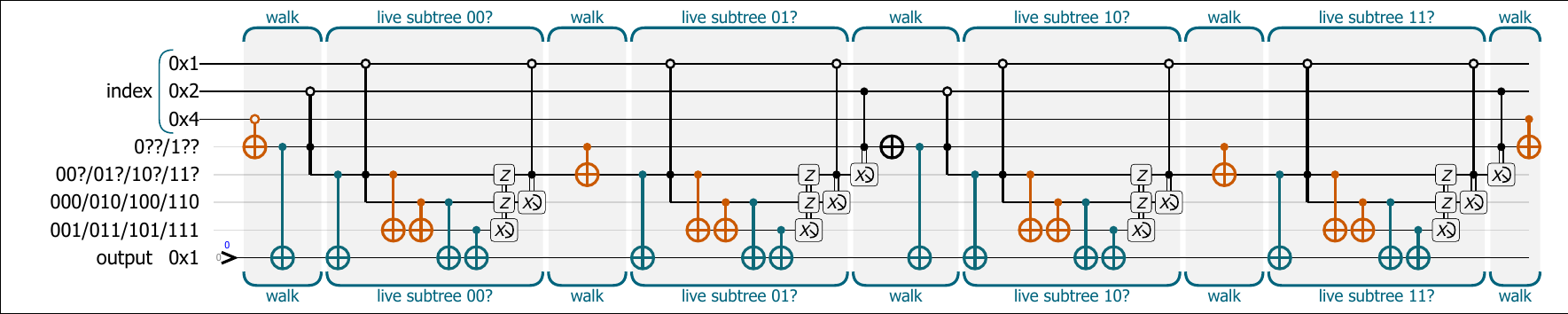}\end{minipage}
\caption{$h = 1$: one live subtree per pair. 4 ancillae, 12 tree CNOTs.}
\label{fig:alloc-h1}
\end{subfigure}

\vspace{0.6em}
\begin{subfigure}{\linewidth}
\begin{minipage}[c]{0.2\linewidth}\centering
\begin{tikzpicture}
\fill[bitone!12, rounded corners=2pt] (-0.160,-0.16) rectangle (1.240,0.580);
\fill[bitone!12, rounded corners=2pt] (1.280,-0.16) rectangle (2.680,0.580);
\draw[gray!55] (0.180,0.420) -- (0.000,0.000);
\draw[gray!55] (0.180,0.420) -- (0.360,0.000);
\draw[gray!55] (0.900,0.420) -- (0.720,0.000);
\draw[gray!55] (0.900,0.420) -- (1.080,0.000);
\draw[gray!55] (1.620,0.420) -- (1.440,0.000);
\draw[gray!55] (1.620,0.420) -- (1.800,0.000);
\draw[gray!55] (2.340,0.420) -- (2.160,0.000);
\draw[gray!55] (2.340,0.420) -- (2.520,0.000);
\draw[gray!55] (0.540,0.840) -- (0.180,0.420);
\draw[gray!55] (0.540,0.840) -- (0.900,0.420);
\draw[gray!55] (1.980,0.840) -- (1.620,0.420);
\draw[gray!55] (1.980,0.840) -- (2.340,0.420);
\draw[gray!55] (1.260,1.260) -- (0.540,0.840);
\draw[gray!55] (1.260,1.260) -- (1.980,0.840);
\fill[bitone] (0.000,0.000) circle (2.1pt);
\fill[bitone] (0.360,0.000) circle (2.1pt);
\fill[bitone] (0.720,0.000) circle (2.1pt);
\fill[bitone] (1.080,0.000) circle (2.1pt);
\fill[bitone] (1.440,0.000) circle (2.1pt);
\fill[bitone] (1.800,0.000) circle (2.1pt);
\fill[bitone] (2.160,0.000) circle (2.1pt);
\fill[bitone] (2.520,0.000) circle (2.1pt);
\fill[bitone] (0.180,0.420) circle (2.1pt);
\fill[bitone] (0.900,0.420) circle (2.1pt);
\fill[bitone] (1.620,0.420) circle (2.1pt);
\fill[bitone] (2.340,0.420) circle (2.1pt);
\filldraw[fill=white, draw=black, thin] (0.540,0.840) circle (2.1pt);
\filldraw[fill=white, draw=black, thin] (1.980,0.840) circle (2.1pt);
\fill[gray!55] (1.260,1.260) circle (1.1pt);
\end{tikzpicture}\end{minipage}\hfill
\begin{minipage}[c]{0.78\linewidth}\centering\includegraphics[width=\linewidth]{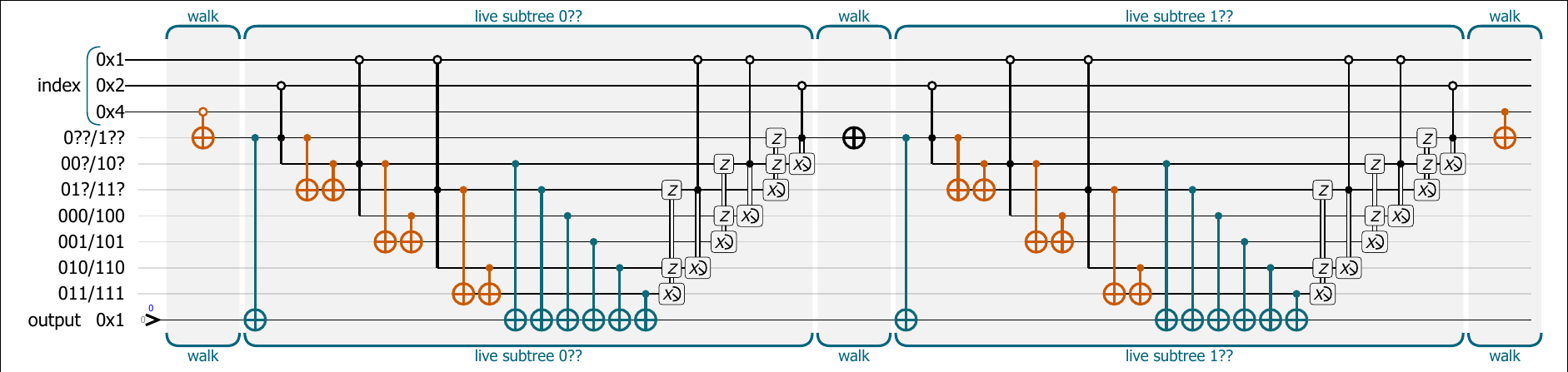}\end{minipage}
\caption{$h = 2$: one live subtree per half. 7 ancillae, 14 tree CNOTs.}
\label{fig:alloc-h2}
\end{subfigure}

\vspace{0.6em}
\begin{subfigure}{\linewidth}
\begin{minipage}[c]{0.2\linewidth}\centering
\begin{tikzpicture}
\fill[bitone!12, rounded corners=2pt] (-0.160,-0.16) rectangle (2.680,1.000);
\draw[gray!55] (0.180,0.420) -- (0.000,0.000);
\draw[gray!55] (0.180,0.420) -- (0.360,0.000);
\draw[gray!55] (0.900,0.420) -- (0.720,0.000);
\draw[gray!55] (0.900,0.420) -- (1.080,0.000);
\draw[gray!55] (1.620,0.420) -- (1.440,0.000);
\draw[gray!55] (1.620,0.420) -- (1.800,0.000);
\draw[gray!55] (2.340,0.420) -- (2.160,0.000);
\draw[gray!55] (2.340,0.420) -- (2.520,0.000);
\draw[gray!55] (0.540,0.840) -- (0.180,0.420);
\draw[gray!55] (0.540,0.840) -- (0.900,0.420);
\draw[gray!55] (1.980,0.840) -- (1.620,0.420);
\draw[gray!55] (1.980,0.840) -- (2.340,0.420);
\draw[gray!55] (1.260,1.260) -- (0.540,0.840);
\draw[gray!55] (1.260,1.260) -- (1.980,0.840);
\fill[bitone] (0.000,0.000) circle (2.1pt);
\fill[bitone] (0.360,0.000) circle (2.1pt);
\fill[bitone] (0.720,0.000) circle (2.1pt);
\fill[bitone] (1.080,0.000) circle (2.1pt);
\fill[bitone] (1.440,0.000) circle (2.1pt);
\fill[bitone] (1.800,0.000) circle (2.1pt);
\fill[bitone] (2.160,0.000) circle (2.1pt);
\fill[bitone] (2.520,0.000) circle (2.1pt);
\fill[bitone] (0.180,0.420) circle (2.1pt);
\fill[bitone] (0.900,0.420) circle (2.1pt);
\fill[bitone] (1.620,0.420) circle (2.1pt);
\fill[bitone] (2.340,0.420) circle (2.1pt);
\fill[bitone] (0.540,0.840) circle (2.1pt);
\fill[bitone] (1.980,0.840) circle (2.1pt);
\fill[gray!55] (1.260,1.260) circle (1.1pt);
\end{tikzpicture}\end{minipage}\hfill
\begin{minipage}[c]{0.78\linewidth}\centering\includegraphics[width=\linewidth]{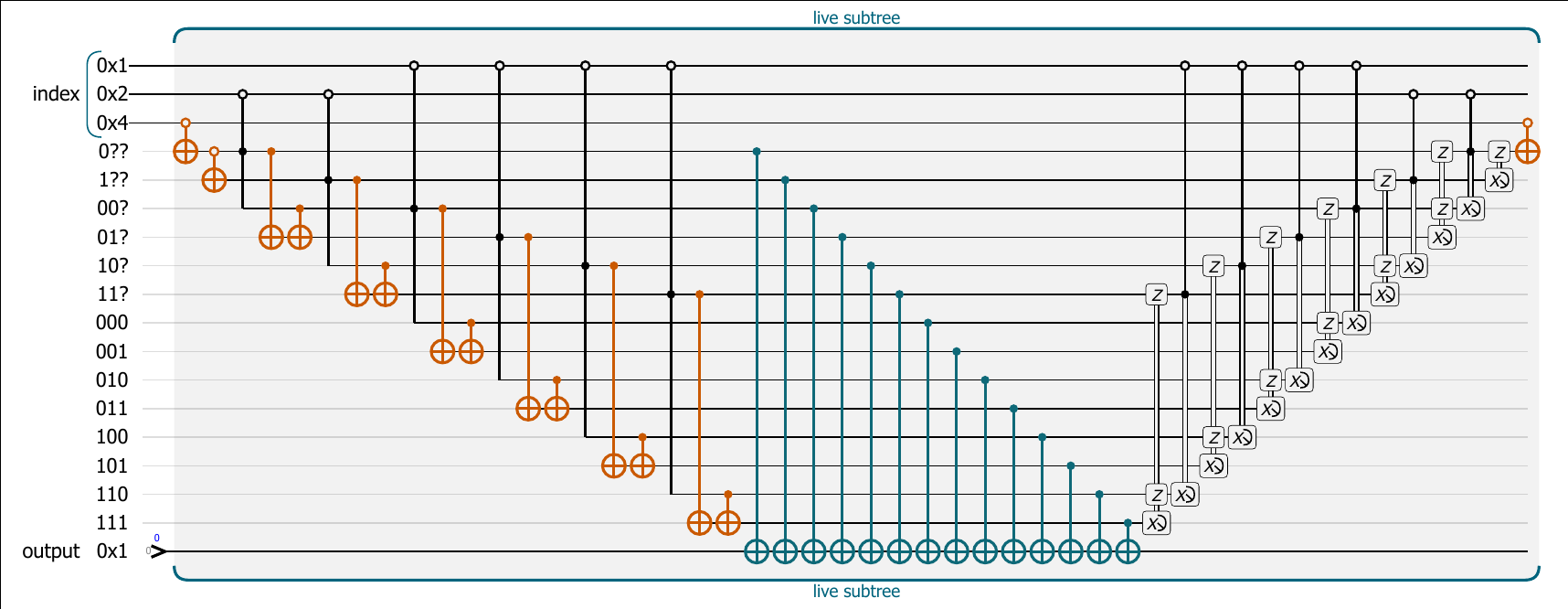}\end{minipage}
\caption{$h = 3$: the whole tree is one live subtree. 14 ancillae, 15 tree CNOTs.}
\label{fig:alloc-h3}
\end{subfigure}

\vspace{0.3em}
\cnotlegend
\caption{Every write CNOT at each subtree height $h$. As in \cref{fig:branch-access}, each circuit places one write CNOT onto a single output qubit on every node below the root of the selector tree, and each of these gates, alone, flips the output at exactly the addresses under its node. Left: the selector tree, each live subtree shaded. Filled nodes get their own ancilla and stay alive until their live subtree ends. Open nodes are exposed by the walk, so they only use one ancilla per level. Note that the qubits 0?? and 1?? are unnecessary because we always have access to that control through index qubit 0x4. We've kept them here mostly to show the pattern in how we build the live subtrees. Right: the circuit, with bands marking the walk and each live subtree. Every circuit has the same 14 write CNOTs.}
\label{fig:segment-trees}
\end{figure*}

\Cref{fig:segment-trees} shows how every tree is compiled for an index register of size 3. At $h = 0$ there are no live subtrees, and the circuit is just the unary-iteration walk. At $h=1$, we keep the bottom 2 nodes, which adds some ancillae cost, but also allows us to move the write CNOTs around at will within that subtree. Moving write CNOTs turns out to be key for taking advantage of ancilla frames. Each step up in height doubles the size of each live subtree, until at $h = 3$ the whole tree is one live subtree.

Building a live subtree needs no additional Toffolis. The walk moves from a left child $p \wedge \lnot j_k$ to its sibling with one tree CNOT in the same way as the unary iteration. However, a live subtree keeps both children, so it copies the current value into a fresh qubit and applies $p \wedge j_k = p \oplus (p \wedge \lnot j_k)$ (\cref{sec:exposing-an-address}) to create the right child. This induces a small extra overhead in tree CNOTs. Releasing these qubits requires no additional CNOTs. Such an ancilla holds the XOR of two qubits, and one X-basis measurement followed by a classically controlled $Z$ on each of them removes it (\cref{fig:free-closing}).

\begin{figure*}[!t]
\centering

\includegraphics[width=0.793\linewidth]{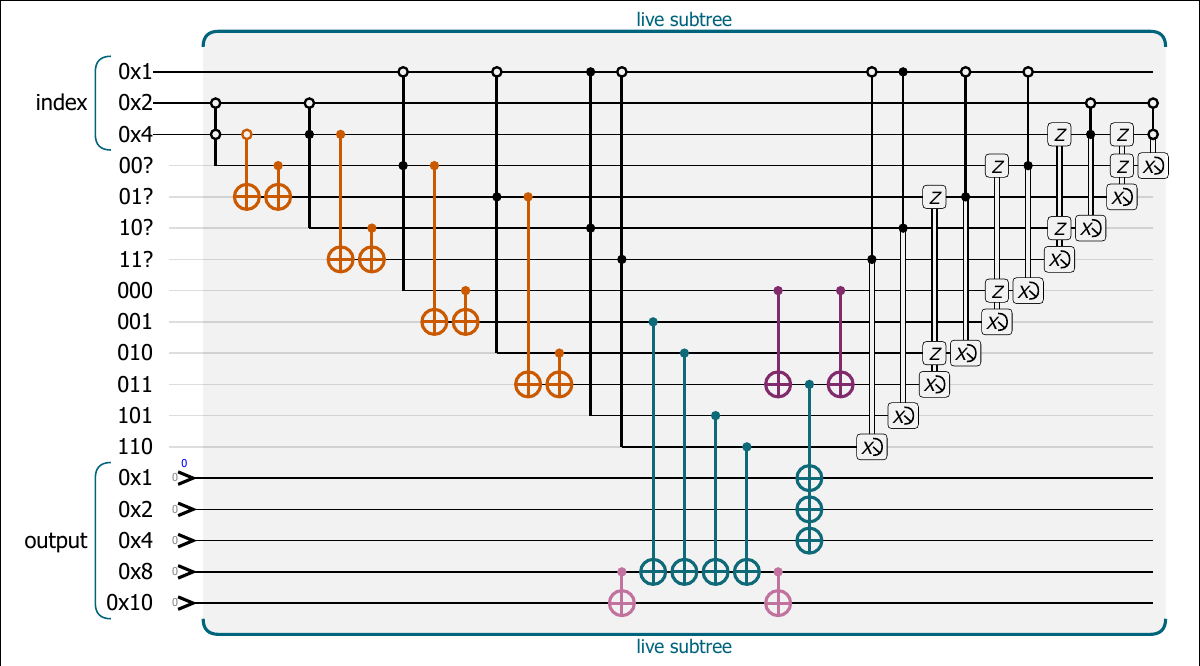}

\vspace{0.3em}
\cnotlegendbothframes
\caption{Trees and Frames applied to \cref{tab:ancillae-frame} as one live subtree. The circuit uses a local output frame and an ancilla frame. Each frame gathers the write CNOTs its pair shares between its opening and closing CNOTs. 19 CNOTs, against 22 for the ordinary walk.}
\label{fig:table4-free}
\end{figure*}

\subsection{Ancilla frames}
\label{sec:ancillae-frame}

\begin{definition}[Ancilla frame]
Let $c$ and $t$ be two live tree nodes and $S$ a set of output bits. An \emph{ancilla frame} $c \to t$ on $S$ is the sequence $\cnot{c}{t}$, one write CNOT from $t$ onto each bit of $S$, and a closing $\cnot{c}{t}$. The two CNOTs surrounding the control form the frame.
\end{definition}

\begin{figure}[!htb]
\centering
\begin{tabular}{@{}c@{\hspace{0.3em}}c@{\hspace{0.3em}}c@{}}
\begin{quantikz}[row sep={0.5cm,between origins}, column sep=0.3cm, baseline=(current bounding box.center), execute at end picture={\cnotbrace{6}{2}{3}{$2g$ CNOTs}}]
\lstick{$\mathrm{anc}_0$} & \ctrl{5} & & \\
\lstick{$\mathrm{anc}_1$} & & \ctrl{4} & \\
\lstick{$\mathrm{out}_1$} & \targ{} & \targ{} & \\
\lstick{$\mathrm{out}_2$} & \targ{} & \targ{} & \\
\lstick{$\vdots$} \setwiretype{n} & & & \\
\lstick{$\mathrm{out}_g$} & \targ{} & \targ{} &
\end{quantikz}
& {\large $=$} &
\begin{quantikz}[row sep={0.5cm,between origins}, column sep=0.3cm, baseline=(current bounding box.center), execute at end picture={\cnotbrace{2}{2}{4}{$g+2$ CNOTs}}]
\lstick{$\mathrm{anc}_0$} & \ctrl{1} & & \ctrl{1} & \\
\lstick{$\mathrm{anc}_1$} & \targ{} & \ctrl{4} & \targ{} & \\
\lstick{$\mathrm{out}_1$} & & \targ{} & & \\
\lstick{$\mathrm{out}_2$} & & \targ{} & & \\
\lstick{$\vdots$} \setwiretype{n} & & & & \\
\lstick{$\mathrm{out}_g$} & & \targ{} & &
\end{quantikz}
\end{tabular}

\caption{An example ancilla frame. Left: the nodes held by $\mathrm{anc}_0$ and $\mathrm{anc}_1$ each flip the same $g$ bits. Right: XOR $\mathrm{anc}_0$ into $\mathrm{anc}_1$, flip the shared bits once from $\mathrm{anc}_1$, and XOR $\mathrm{anc}_0$ back out. The write CNOTs are now controlled on $\mathrm{anc}_0 \oplus \mathrm{anc}_1$, which has the same effect as flipping them once from each node. $g+2$ CNOTs instead of $2g$.}
\label{fig:ancillae-frame}
\end{figure}
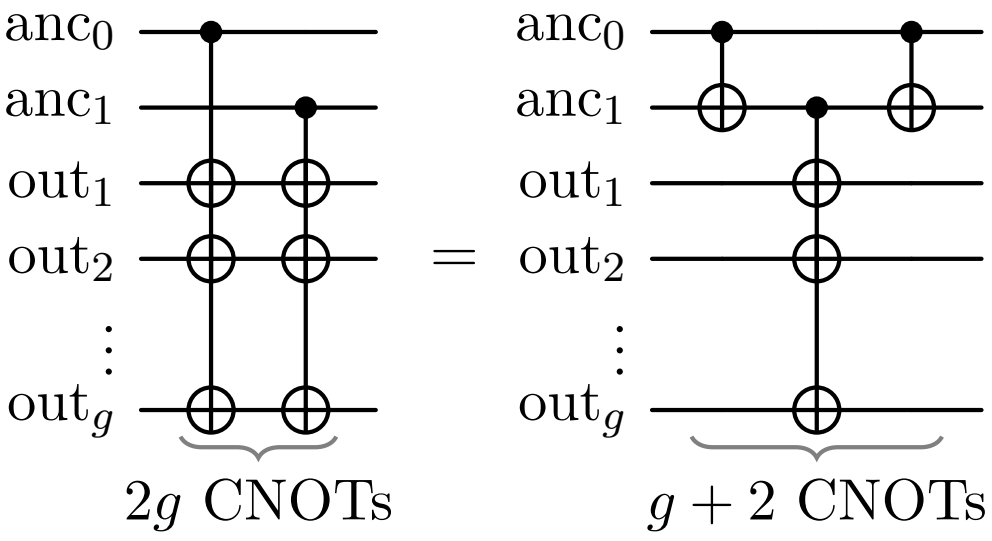

An ancilla frame (\cref{fig:ancillae-frame}) is \cref{fig:target-frame} with the roles of the registers exchanged. Output frames place a CNOT pair on the output register so that one write CNOT serves two output bits; ancilla frames place it on the ancillae so that one set of write CNOTs serves two nodes.

Take another look at \cref{fig:segment-trees}. Inside a live subtree every node stays alive until the subtree ends, so each write CNOT of \cref{fig:segment-trees} can be moved anywhere within its live subtree. On the ordinary walk a node's writes must fire while the walk passes that node, so a frame can only gather writes that happen to sit next to each other or above the current node on the selector tree. Moving the writes lets a frame gather exactly the write CNOTs its two nodes share and leave the rest outside it. Then one can establish an ancilla frame like in \cref{fig:ancillae-frame} to save on CNOTs. This is the source of the spacetime tradeoff.

Let $c$ and $t$ be two columns of a data table like \cref{tab:ancillae-frame}, where column $c$ needs $\abs{c}$ write CNOTs, one per $1$. An ancilla frame $c \to t$ shares the $\inner{c}{t}$ ones that the two columns have in common, and replaces their $2\inner{c}{t}$ write CNOTs by $\inner{c}{t}+2$ CNOTs, so it pays when $\inner{c}{t} \ge 3$. 

\begin{table}[!b]
\centering
\setlength{\tabcolsep}{4pt}
\begin{tabular}{l*{8}{c}}
\toprule
address & 0 & 1 & 2 & 3 & 4 & 5 & 6 & 7 \\
\midrule
bit 0 & \one & \zero & \zero & \one & \zero & \zero & \zero & \zero \\
bit 1 & \one & \zero & \zero & \one & \zero & \zero & \zero & \zero \\
bit 2 & \one & \zero & \zero & \one & \zero & \zero & \zero & \zero \\
bit 3 & \zero & \one & \one & \zero & \zero & \one & \one & \zero \\
bit 4 & \zero & \one & \one & \zero & \zero & \one & \one & \zero \\
\midrule
word & 7 & 24 & 24 & 7 & 0 & 24 & 24 & 0 \\
\bottomrule
\end{tabular}

\caption{The fourth example table, built to show ancilla frames and local output frames working together. The wide word \code{0x07} sits at two leaves that are not siblings, so a live subtree is required to set up an ancilla frame. The narrow word \code{0x18} sits at four nodes in the tree, and its two bits suit a local output frame. No sibling pair has a shared set bit, so tree sharing finds nothing.}
\label{tab:ancillae-frame}
\end{table}

\newpage
Live subtrees can also get \emph{local output frames}, that is, output frames opened and closed within the live subtree. A local output frame between output bits $a$ and $b$ shares only the write CNOTs that both bits place on that live subtree's nodes. It saves $\inner{a}{b} - 2$ CNOTs and pays if $\inner{a}{b} \ge 3$.

\Cref{tab:ancillae-frame} is built to show the two kinds of frame working together. No sibling pair has a shared set bit, so tree sharing finds nothing. The global output frames of \cref{sec:target-frames} would take the correlation between bits 3 and 4 before anything else, so we switch them off throughout this example to show the local ones. One could easily imagine a slightly modified table where the addresses after address 7 negate the savings from a global frame and thus a local frame would be necessary.

The wide words suit an ancilla frame. The narrow words suit a local output frame. Both frames rely on moving writes together in order to group them inside the frame. The two frames save one and two CNOTs, respectively, and the circuit costs $22 - 3 = 19$ CNOTs, 3 fewer than the ordinary walk (\cref{fig:table4-free}).  

\subsection{Choosing the frames}
\label{sec:frame-search}

Frames are chosen one live subtree at a time, after the first two techniques have been applied. After retaining the ancillae, the data table expands to one row per output bit and one column per kept node in the selector tree. A $1$ is placed wherever the node places a write CNOT on that bit. Because frames between both the rows and the columns have the same cost model, the algorithm for choosing frames can proceed greedily over the columns and rows simultaneously.

The greedy algorithm takes the pair of columns or rows whose frame saves the most CNOTs. It accepts that frame and removes the ones it shares with the two nodes in the selector tree. The search stops when no pair saves any CNOTs. The inner product between two rows or columns counts the $1$s they share, and thus how much a frame between them saves. The greedy search keeps every pair in a max-heap keyed by inner product, so it pops the pair whose frame saves the most. Since this algorithm only turns $1$s into $0$s, inner products never grow and a key in the heap can only be decreased. The search then recomputes just the top pair and takes it if it still beats all other keys.

Let's briefly go through the example. The first pair popped is rows 3 and 4, with inner product 4, which gives a local output frame. The next is columns \code{000} and \code{011}, with inner product 3, which gives an ancilla frame. After that no pair shares more than two ones, so the search stops with the 19-CNOT circuit of \cref{fig:table4-free}.

\begin{algorithm}[!t]
\caption{Greedy frame search for one live subtree. Its data table has one row per output bit and one column per kept node, with a $1$ for each write CNOT. A pair is two columns (an ancilla frame) or two rows (a local output frame).}
\label{alg:frame-search}
\small
\begin{algorithmic}[1]
\State $H \gets$ a max-heap of all pairs, by inner product
\Loop
  \State pop $(u, v)$ from $H$; recompute $\inner{u}{v}$
  \If{$\inner{u}{v} <$ the top key of $H$}
    \State push $(u, v)$ back with key $\inner{u}{v}$; \textbf{continue}
  \EndIf
  \If{$\inner{u}{v} \le 2$} \textbf{break} \EndIf
  \State $S \gets$ the entries where $u$ and $v$ are both $1$
  \State add the frame $u \to v$ on $S$
  \State clear $S$ in both $u$ and $v$
\EndLoop
\State \Return the frames and the remaining $1$s
\end{algorithmic}
\end{algorithm}

\subsection{Trading qubits for CNOTs}
\label{sec:heights}

\Cref{tab:segment-heights} makes the space-time trade-off clear. Larger values of $h$ allow more freedom in grouping write CNOTs, creating more opportunities for frames to reduce the CNOT count. The optimization algorithm can therefore consider more candidate pairs within each live subtree.

\begin{figure*}[!t]
\centering
\begin{subfigure}{\linewidth}
\centering
\includegraphics[width=\linewidth]{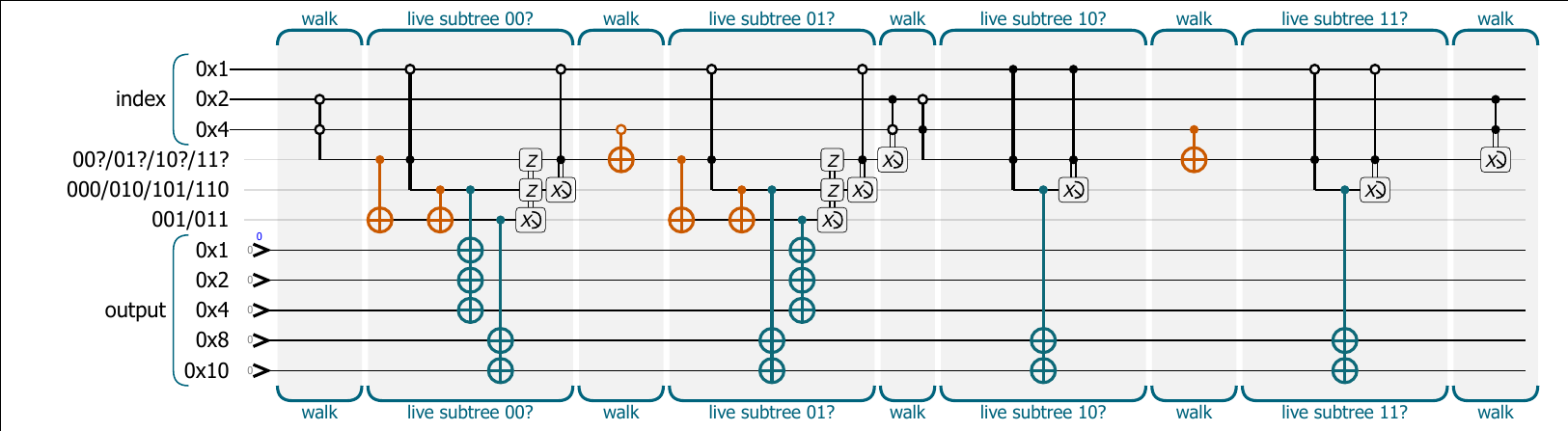}
\caption{Height 1: four live subtrees of two addresses each. Every pair of sibling leaves holds different words, so no frame fits inside a live subtree: 20 CNOTs on 11 qubits. That is still below the ordinary walk, because no live subtree gives the empty leaves an ancilla.}
\end{subfigure}

\vspace{1em}
\begin{subfigure}{\linewidth}
\centering
\includegraphics[width=0.72\linewidth]{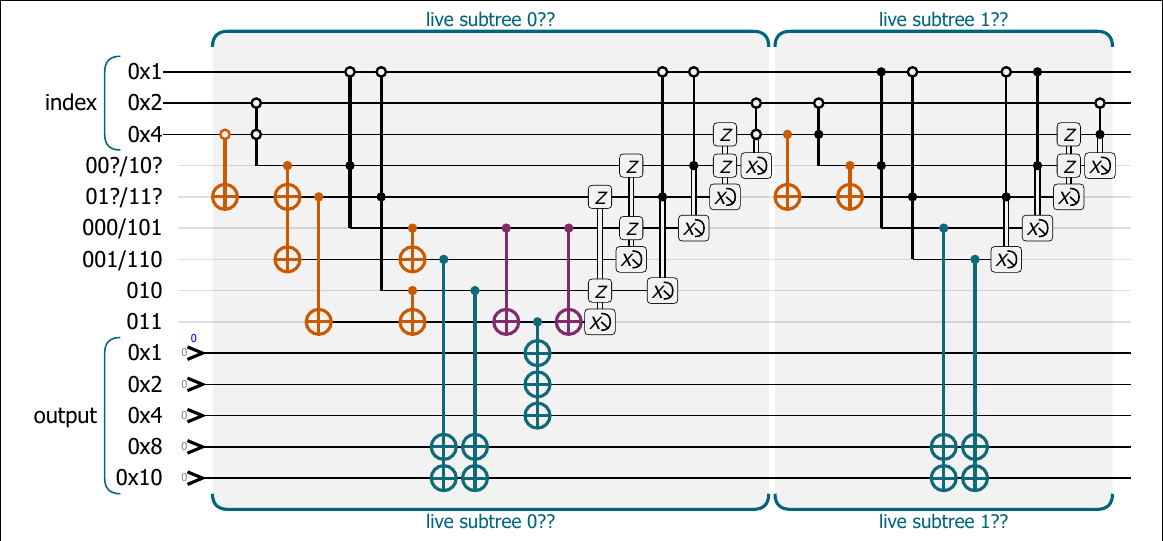}
\caption{Height 2: two live subtrees, one per half. The bands mark the two live subtrees, and each ancilla wire lists the node it holds in each half. The ancilla frame $000 \to 011$ joins two leaves of the same half and survives. The local output frame does not: bits 3 and 4 share only two leaves in each half, where a frame costs as much as it saves. 21 CNOTs on 14 qubits.}
\end{subfigure}

\vspace{0.4em}
\cnotlegendbothframes
\caption{Trees and Frames applied to \cref{tab:ancillae-frame} at subtree heights 1 and 2.}
\label{fig:segment-heights}
\end{figure*}

\begin{table}[!b]
\centering
\small
\setlength{\tabcolsep}{3pt}
\begin{tabular}{lrrrr}
\toprule
height $h$ & qubits & ancilla & output & CNOTs \\
 & & frames & frames & \\
\midrule
0 (ordinary walk) & 10 & --- & --- & 22 \\
1 (pairs) & 11 & 0 & 0 & 20 \\
2 (halves) & 14 & 1 & 0 & 21 \\
3 (whole tree) & 18 & 1 & 1 & \textbf{19} \\
\bottomrule
\end{tabular}
\caption{\Cref{tab:ancillae-frame} at every subtree height, with the global output frames off.}
\label{tab:segment-heights}
\end{table}

In \cref{fig:segment-heights} one can see that taller live subtrees allow more sharing between the write CNOTs. At height 1 each live subtree holds only a pair of sibling leaves, which hold different words, so no frame fits. At height 2 the leaves \code{000} and \code{011} lie in the same live subtree, and the ancilla frame between them fits. At height 3 the whole tree is one live subtree, the case of \cref{fig:table4-free}, and any write CNOT can share with any other, so the local output frame fits as well (\cref{tab:segment-heights}).

\section{Results}
\label{sec:results}

We evaluate Trees and Frames in several different scenarios to demonstrate its performance. We model the contribution of each technique on random data (\cref{sec:random-model}), then build SelectCopy~\cite{motlagh2026halving} with Trees and Frames inside it (\cref{sec:selectcopy}). Finally, we measure the space-time trade-off on a DFTHC QROM from a proposed molecular simulation circuit~\cite{low2025spectrum} (\cref{sec:df-thc}).

\subsection{Performance breakdown on random data}
\label{sec:random-model}

\begin{figure}[tb]
\centering
\includegraphics[width=\linewidth]{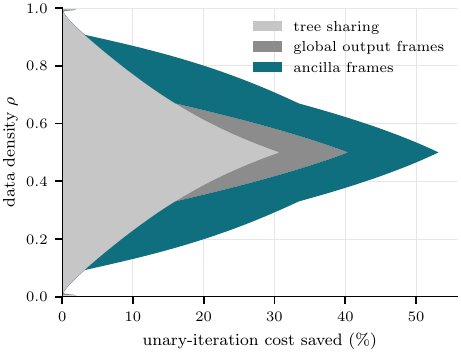}
\caption{The fraction of the unary-iteration QROM's cost that each technique saves on random data. We use the model from \Cref{app:random-model}, for 256 addresses, 256-bit words, a Toffoli cost of $r = 10$ CNOTs, and subtree height 5. Tree sharing does most near the middle, the global output frames act only near $\rho = 1/2$, and the ancilla frames contribute most in between.}
\label{fig:breakdown-model}
\end{figure}

On a random table of binary numbers the saving depends on the density of 1s, given by $\rho$. We give a mathematical model showing what the three techniques of Trees and Frames save on such a table. \Cref{fig:breakdown-model} shows the contribution of each technique across data densities. The contributions compound rather than being measured in isolation: each technique acts on what the previous ones leave, in the order tree sharing, global output frames, ancilla frames, and the bands of \cref{fig:breakdown-model} are stacked in that order. We model the savings that each technique achieves on a random table of $N=256$ addresses and $b=256$ output bits. When all three contributions are added, the model reaches its largest saving at $\rho=1/2$, where the cost is roughly halved. The lion's share of the savings comes from tree sharing and ancilla frames. Global output frames make the smallest contribution, even where they are most effective.

\Cref{app:random-model} derives the model term by term for each of the 3 techniques. We checked it against  the circuits built by our pipeline on random tables of 16 to 256 addresses and 16 to 256 bits (\cref{app:random-validation}). The only place the model is inaccurate is at small $N$. It begins to overestimate the savings at around 32 addresses, where it predicts up to 13\% fewer CNOTs than the built circuits, and on 16 addresses by up to 26\%; from 64 addresses up it stays within 8\% at every density and word width. Tables that small are not probed much in this work, and \cref{fig:breakdown-model}, at 256 addresses, is well inside the range where the model holds.

All the techniques work by finding correlation in the data, and independent random bits have only what arises by chance. Random bits are therefore likely to be less amenable to trees and frames than the table of an average application, and we take these estimates as a benchmark for the saving rather than as a prediction of performance on real data.

\subsection{Integration with SelectCopy}
\label{sec:selectcopy}

Trees and Frames can replace the unary-iteration QROMs inside existing constructions. As an example, we take SelectCopy~\cite{motlagh2026halving}, a recent QROM that trades Toffolis for dirty qubits. It writes the address as $x = \lambda x_{\mathrm h} + x_{\mathrm l}$, where the low part $x_{\mathrm l}$ has $\lambda$ possible values and the high part $x_{\mathrm h}$ has $N/\lambda$. Each of its sub-QROMs therefore walks only the $N/\lambda$ values of $x_{\mathrm h}$, and SelectCopy pays for the Toffolis it saves with extra correction tables.

In addition to $\lambda$, SelectCopy can also optimize over the packet width $\beta$, which sets how many packets $\alpha = b/\beta$ each correction is loaded in. For a given Toffoli cost in terms of $r$ CNOTs, we use the best $\lambda$ and $\beta$ for SelectCopy as published on each table, and build Trees and Frames with the same ones, so both use the same borrowed qubits.

\begin{figure}[!htb]
\centering
\includegraphics[width=\linewidth]{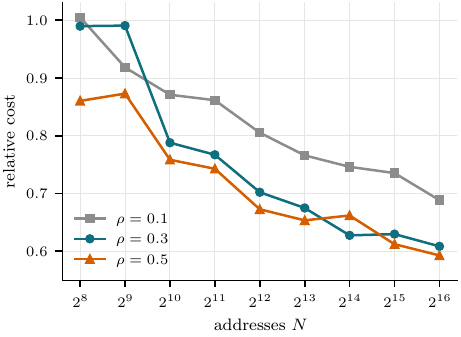}
\caption{The cost of SelectCopy~\cite{motlagh2026halving} with its sub-QROMs built by Trees and Frames, as a fraction of SelectCopy as published, for built circuits on random tables of 16-bit words with $2^8$ to $2^{16}$ addresses. A Toffoli costs $r = 10$ CNOTs. Both circuits at each point use the same block size $\lambda$ and packet width $\beta$, the best for SelectCopy as published, and Trees and Frames uses live subtrees of height 2. Both use the same borrowed qubits, and Trees and Frames never uses more Toffolis. Trees and Frames saves up to 41\%, and the saving grows with $N$, because a larger $N$ lets SelectCopy use larger blocks, so its sub-QROMs load wider tables in which the frames find more to share. At $2^8$ and $2^9$ addresses SelectCopy as published often uses a single sub-QROM, and at $2^8$ addresses and $\rho = 0.1$ Trees and Frames costs 0.5\% more. Every circuit was verified at every address.}
\label{fig:selectcopy-model}
\end{figure}

Every sub-QROM in SelectCopy is typically a unary-iteration QROM. Thus, we can use Trees and Frames in place of each of those unary-iteration QROMs. In fact, for the extreme case of $\lambda=1$ the SelectCopy QROM becomes a unary-iteration QROM. SelectCopy only splits the address when $N$ is well above $b$, so \cref{fig:selectcopy-model} fixes the word width at $b = 16$ bits and varies the number of addresses, from $2^8$ to $2^{16}$, where SelectCopy's best block size grows from $1$ to $128$. It plots the cost decrease achieved by Trees and Frames. For this specific plot, we take a Toffoli to cost $r = 10$ CNOTs, which approximately reflects the ratio of their active-volume costs.

\Cref{app:selectcopy} describes what changes inside SelectCopy and how the circuits were built. Both circuits at each point use the same block size and packet width, and Trees and Frames uses live subtrees of height 2. The same substitution applies to the Select inside SelectSwap~\cite{low2018trading,berry2019qubitization}, also known as QROAM.

\subsection{Example: the inner PREP of a DFTHC block encoding}
\label{sec:df-thc}

Simulating a molecule on a fault-tolerant computer requires a block encoding of its electronic Hamiltonian. DFTHC~\cite{low2025spectrum} builds one from a doubly factorized, tensor-hypercontracted form of the two-electron integrals. Its inner PREP prepares a state from classical coefficients, and the QROM inside it loads those coefficients one address at a time. This DFTHC data makes a great benchmark for Trees and Frames because it is large, dense, and close to random. It has 252 addresses and 288 bits per address. 23,802 of its bits are set, resulting in a density of 0.328.

Loaded by unary iteration it costs 24,054 CNOTs (one per set bit and one tree CNOT per address). Every count in this subsection is a whole-circuit CNOT count and every circuit is simulated at all 252 addresses to ensure the correct value was loaded. At this size the optimal SelectCopy has $\lambda = 1$, so this example compares only with unary iteration.

\subsubsection{Space-time Pareto frontier}
\label{sec:segment-height}

\begin{figure}[!htb]
\centering
\includegraphics[width=\linewidth]{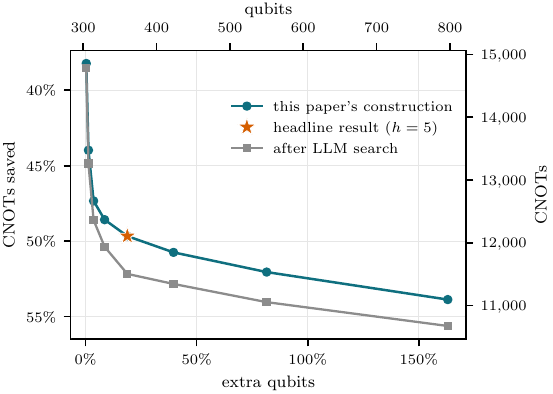}
\caption{CNOT count against qubit count for subtree heights 1 to 8 on DFTHC. Teal circles show the construction explained here; the orange star marks its headline result at height 5, and gray squares show the circuits found by the additional LLM search of \cref{sec:llm-search}. Both curves use the same qubit budgets and 249 Toffolis, and every circuit was verified at all 252 original addresses with Workbench's bit simulator. The left axis gives the saving against unary iteration's 24,054 CNOTs, and the bottom axis the extra qubits over the ordinary walk's 303. The 304-qubit point is dominated by output frames on the ordinary walk, 14,622 CNOTs at 303 qubits. Lines connect the measured points as a guide to the eye.}
\label{fig:cnot-vs-qubits}
\end{figure}

\Cref{fig:cnot-vs-qubits} shows the savings on DFTHC at every subtree height. Each step up in height keeps more nodes alive at once, which allows more frames. The subtree height is therefore a space-time trade-off (\cref{sec:heights}). We used the height-5 point, marked by a star in \cref{fig:cnot-vs-qubits}, as the headline result. Trees and Frames achieves 12,107 CNOTs on 360 qubits, a 49.7\% reduction in CNOTs for an 18.8\% increase in qubits. 

Two steps down, height 3 needs 314 qubits, only 3.6\% more than the ordinary walk's 303, and reaches 12,668 CNOTs, a 47.3\% reduction from unary iteration. It retains nearly all of the headline CNOT saving with only 11 extra qubits. Realistically, this is likely the point one would pick for an application. However, to reach a 50\% reduction, we use 57 more qubits. At height 8, the construction reaches 11,096 CNOTs, 53.9\% below unary iteration. However, a 163\% increase in qubit count renders this extreme unlikely to be useful in practice.

\subsubsection{CNOT usage breakdown}

\Cref{tab:df-thc-breakdown} compares the CNOT types in the unary-iteration and Trees and Frames circuits at subtree height 5. In this case using Trees and Frames roughly doubles the number of tree CNOTs in the circuit while also introducing over 2,000 CNOTs for the frames. This is, however, offset by an even larger decrease in the number of write CNOTs, which make up the majority of the cost before and after applying Trees and Frames. Taller live subtrees reduce the write CNOTs further, at the cost of a smaller increase in tree and frame CNOTs.

\begin{table}[!htb]
\centering
\footnotesize
\setlength{\tabcolsep}{3pt}
\begin{tabular}{lrr}
\toprule
CNOT type & Before & After \\
\midrule
Tree & 252 & 496 \\
Write & 23,802 & 9,556 \\
Global output frames & 0 & 557 \\
Ancilla frames & 0 & 1,466 \\
Local output frames & 0 & 32 \\
\bottomrule
\end{tabular}
\caption{CNOT counts by type for the DFTHC QROM before optimization (unary iteration) and after Trees and Frames at subtree height 5.}
\label{tab:df-thc-breakdown}
\end{table}

\subsubsection{Why DFTHC does better than random data}

At DFTHC's size and density, the random data model used in \cref{sec:random-model} predicts less CNOT saving than the built DFTHC circuit (\cref{tab:df-thc-vs-random-model}). Specifically, DFTHC gains more from global output frames but less from ancilla frames than the random model predicts. This is consistent with more exploitable correlation between output bits than between address-dependent write patterns. 

\begin{table}[!b]
\centering
\small
\setlength{\tabcolsep}{4pt}
\begin{tabular}{@{}lrr@{}}
\toprule
 & Model & DFTHC \\
\midrule
Tree sharing & 17.7\% & 21.1\% \\
Global output frames & 0.0\% & 17.6\% \\
Ancilla frames & 20.4\% & 10.9\% \\
\midrule
\textbf{Total} & \textbf{38.1\%} & \textbf{49.7\%} \\
\bottomrule
\end{tabular}
\caption{Whole-circuit CNOT savings relative to unary iteration at DFTHC's size and density, with subtree height $h=5$ in both columns. The model column uses independent bits (\cref{sec:random-model}); the DFTHC column uses built circuits (\cref{fig:df-thc-waterfall}). Ancilla frame savings are net of live-subtree overhead; the DFTHC value also includes local output frames. Totals are computed before rounding.}
\label{tab:df-thc-vs-random-model}
\end{table}

\subsubsection{Additional LLM search}
\label{sec:llm-search}

We had many smaller ideas while building this construction (e.g. improved search algorithms, pushing ancilla frame closings into measurements, and repricing frames based on placement). Each saved a few CNOTs, but explaining them all is not worth the space in this paper. In a proof-abundant world~\cite{tao2026futuremath}, the trade-off between cognitive load and optimization level has become sharper for human-readable scientific articles. Unfortunately, we don't think these ideas clear this new bar.

Instead, we gave the ideas to an LLM, let it implement them on DFTHC, and had it verify every circuit produced the correct output bits for each address. The result is the gray curve of \cref{fig:cnot-vs-qubits}. Overall, we found the results mildly disappointing. Two LLMs (GPT-6 Astra and Opus 5.5, both set to {\it high}) achieved less than a 5\% decrease at every trade-off point. When we asked them to break down where the savings came from, the vast majority of the additional CNOT savings came from ideas we supplied to the LLM. Their own ideas saved only 10s of CNOTs at best.

\FloatBarrier
\section{Discussion and open questions}
\label{sec:discussion}

In this paper, we've given 3 distinct techniques which work in tandem to decrease the CNOT count on an industrially relevant QROM by half. Even so, there remain a number of open research questions and directions.

\subsection{Optimization order and bicliques}
\label{sec:optimization-order}
\label{sec:bicliques}

The three techniques exploit different but overlapping structure:
\begin{enumerate}
\item Tree sharing moves writes along the address tree within each output bit.
\item Output frames exploit correlations between output bits.
\item Ancilla frames exploit correlations between the write patterns of selector nodes.
\end{enumerate}
Applying any one of them changes the write-CNOT pattern seen by the others. The local output frames and ancilla frames are chosen together by one greedy search per live subtree (\cref{alg:frame-search}), but they act on what tree sharing and the global output frames leave. Changing that order or the prices used by the searches changes the result. We've worked out a small unification for the special case of ancillae and local output frames, but a more global optimization method might see further gains.

\subsubsection{Simultaneous frame search}

Read the subtree's write-CNOT pattern as a bipartite graph, with selector nodes on one side, output bits on the other, and one edge per write CNOT. A complete bipartite subgraph is called  a biclique. An ancilla frame between two nodes that share $s$ output bits covers a $K_{2,s}$ biclique, and an output frame between two output bits that share $r$ nodes covers a $K_{r,2}$. Wider $K_{r,s}$ bicliques describe opportunities involving several nodes and several output bits at once. Choosing overlapping frames is therefore related to covering the write-CNOT incidence graph with bicliques. Deciding whether a bipartite graph admits a biclique edge cover of size at most $k$ is NP-complete~\cite[Theorem~8.1]{orlin1977contentment}, which severely dampens our hope that an efficient, optimal strategy for selecting frames will be found.

Unfortunately, this picture captures only part of the joint problem. Tree sharing changes where the graph's edges sit, and applying a frame rewrites the graph rather than merely deleting the edges of one biclique. Frame costs also depend on whether the target is clean, whether a control is already in use, and which nodes are simultaneously live. Moreover, this strategy on its own was not particularly effective in decreasing the cost of the DFTHC QROM, but perhaps could be expanded upon later.

\subsection{Frames across SelectCopy's tables}
\label{sec:selectcopy-correlated}

A correction is the XOR of two words, so the words and corrections SelectCopy loads are correlated. The global output frames already exploit part of this in the first load, where a frame from each word bit turns a correction back into a word (\cref{sec:sc-tree}). The same frame applies to plain SelectCopy, where it is a single layer of $(\lambda-1)\beta$ CNOTs, and it helps there too, at nearly every density below $1/2$. The later loads, the changes and the final unload, are still built as independent tables, and we leave exploiting the rest of the correlation to future work.

\subsection{SelectCopy for the unload}
\label{sec:selectcopy-unload}

Uncomputing $\ket{j}\ket{d_j}$ by measuring the output in the X basis leaves a phase $(-1)^{s \cdot d_j}$, where $s$ is the measurement record, and removing it is a lookup of a \emph{one-bit} table~\cite{berry2019qubitization}. To the best of our knowledge, the best uncompute for random QROM data remains the SelectCopy QROM at $b = 1$. This is what should be used when uncomputing circuits built with Trees and Frames.

\subsection{Optimizing individual QROMs}
\label{sec:individual-qroms}

We think an \href{https://ecdsa.fail}{ECDSA.fail}-style project~\cite{long2026ecdsafail} could suit Trees and Frames optimizations well. QROMs make the problem well defined, the design space very large, and every candidate easy to check. Unfortunately, the savings are very likely to be table dependent. So an optimization program for particular large QROMs that are known to be useful might be a good next target for an organization like Eigen Labs.

\section*{Acknowledgements}
We would like to thank Will Pol and Cris Cortes for providing examples to work on and for their encouragement.

The quantum circuit diagrams in this work were generated and implemented using Workbench (\url{https://construct.psiquantum.com/qdk}) from PsiQuantum's Construct software suite. Circuit constructions for Trees and Frames will appear in Construct shortly.

\section*{Data and code availability}
The constructions of this paper will be available soon in PsiQuantum's Construct software suite. The DFTHC table of \cref{sec:df-thc}, 252 addresses of 288-bit words, is included as the ancillary file \path{anc/df_thc_inner_prep_table.csv}.

\section*{Author contributions and use of AI}
Joseph Peetz and Athena Caesura found tree sharing independently. Athena Caesura found the use of the frame techniques, wrote the manuscript, and takes responsibility for it. AI assistants, Claude (Anthropic) and ChatGPT (OpenAI), were used in developing the optimization algorithms. In particular, Claude pointed out that Fitch's parsimony algorithm outperforms the simple majority-rule heuristic originally used for tree sharing (\cref{sec:tree-sharing}), and helped build the analytical model of the savings on random data (\cref{sec:random-model}). AI-assisted tools were also used for editorial revision and code checking during preparation of this version.

\bibliographystyle{quantum}
{\footnotesize
\bibliography{references}
}

\appendix
\crefalias{section}{appendix}
\crefalias{subsection}{subappendix}
\section{Fitch's algorithm}
\label{app:fitch}

\begin{algorithm}[!htb]
\caption{Fitch's algorithm, applied to one output bit in the data table. For a leaf $v$, bit$[v]$ is the data loaded at this output bit for the address $v$. For a non-leaf $v$, left$(v)$ and right$(v)$ are the left and right children of $v$ respectively. Fitch's algorithm proceeds in two parts: an upward pass to assess ties and a downward pass which places the CNOTs.}
\label{alg:fitch}
\begin{algorithmic}[1]
\Statex \textbf{Upward pass:} fill the table $A$.
\For{each node $v$, leaves first and the root last}
  \If{$v$ is a leaf} \State $A[v] \gets \{\text{bit}[v]\}$
  \ElsIf{$A[\text{left}(v)] \cap A[\text{right}(v)] = \emptyset$}
  \State $A[v] \gets \{0,1\}$
  \Else
  \State $A[v] \gets A[\text{left}(v)] \cap A[\text{right}(v)]$
  \EndIf
\EndFor
\Statex
\Statex \textbf{Downward pass:} use $A$ to place CNOTs.
\State value$[\text{root}] \gets 0$ if $0 \in A[\text{root}]$, else $1$ \Comment{a $1$ is an offset $X$ with no CNOT cost.}
\State CNOTNodes $\gets$ empty list
\For{each node $v \neq$ root, parents first}
  \State $p \gets$ value$[\text{parent}(v)]$
  \If{$p \in A[v]$} \State value$[v] \gets p$ \Comment{keep inherited values}
  \Else
  \State value$[v] \gets 1-p$
  \State append $v$ to CNOTNodes
  \EndIf
\EndFor
\State \Return CNOTNodes
\end{algorithmic}
\end{algorithm}

Fitch's two-pass algorithm~\cite{fitch1971toward} places the write CNOTs for one output bit on a fixed tree (\cref{alg:fitch}). A 1 placed on a node is a write CNOT controlled on that node, and the root's value is the unconditional offset. Hartigan proved the result optimal in the number of 1s on the tree~\cite{hartigan1973minimum}.

The upward pass visits each node once and stores one set $A[v]$ at the node. $A[v]$ is the set of values $v$ can take while its subtree still uses the fewest write CNOTs. If the two children agree on a value, the parent takes it and neither child needs a CNOT. If they don't share a value, one child has $A = \{0\}$ and the other $A = \{1\}$, so one of them needs a CNOT whichever value the parent takes, and the parent can take either.

The downward pass again visits each node once. A node keeps its parent's value when that value is in $A[v]$, at no cost. Otherwise $A[v]$ holds only the other value, and the node flips to it with one write CNOT. Both passes touch each of the $2N-1$ nodes once, so one output bit costs $O(N)$ time and $O(N)$ memory.

\subsection{Majority vote comparison}

Instead of Fitch's algorithm, one could use a simple majority voting rule which only traverses the tree from the top down. At each node, it looks at the total number of 1s and zeros at the leaves below it, then if the majority are 1s a CNOT is placed at that node. This is alluring since it only requires traversing $N$ nodes, but here we show it can be suboptimal in a very simple setting. 

\begin{figure}[!t]
\centering
\resizebox{\linewidth}{!}{
\begin{tikzpicture}
\begin{scope}[shift={(0,0)}]
\node[font=\footnotesize] at (3.000,-0.75) {\textbf{Majority rule}: 3 CNOTs};
\draw[gray!55] (0.200,0.400) -- (0.000,0.000);
\draw[gray!55] (0.200,0.400) -- (0.400,0.000);
\draw[gray!55] (1.000,0.400) -- (0.800,0.000);
\draw[gray!55] (1.000,0.400) -- (1.200,0.000);
\draw[gray!55] (1.800,0.400) -- (1.600,0.000);
\draw[gray!55] (1.800,0.400) -- (2.000,0.000);
\draw[gray!55] (2.600,0.400) -- (2.400,0.000);
\draw[gray!55] (2.600,0.400) -- (2.800,0.000);
\draw[gray!55] (3.400,0.400) -- (3.200,0.000);
\draw[gray!55] (3.400,0.400) -- (3.600,0.000);
\draw[gray!55] (4.200,0.400) -- (4.000,0.000);
\draw[gray!55] (4.200,0.400) -- (4.400,0.000);
\draw[gray!55] (5.000,0.400) -- (4.800,0.000);
\draw[gray!55] (5.000,0.400) -- (5.200,0.000);
\draw[gray!55] (5.800,0.400) -- (5.600,0.000);
\draw[gray!55] (5.800,0.400) -- (6.000,0.000);
\draw[gray!55] (0.600,0.800) -- (0.200,0.400);
\draw[gray!55] (0.600,0.800) -- (1.000,0.400);
\draw[gray!55] (2.200,0.800) -- (1.800,0.400);
\draw[gray!55] (2.200,0.800) -- (2.600,0.400);
\draw[gray!55] (3.800,0.800) -- (3.400,0.400);
\draw[gray!55] (3.800,0.800) -- (4.200,0.400);
\draw[gray!55] (5.400,0.800) -- (5.000,0.400);
\draw[gray!55] (5.400,0.800) -- (5.800,0.400);
\draw[gray!55] (1.400,1.200) -- (0.600,0.800);
\draw[gray!55] (1.400,1.200) -- (2.200,0.800);
\draw[gray!55] (4.600,1.200) -- (3.800,0.800);
\draw[gray!55] (4.600,1.200) -- (5.400,0.800);
\draw[gray!55] (3.000,1.600) -- (1.400,1.200);
\draw[gray!55] (3.000,1.600) -- (4.600,1.200);
\fill[gray!55] (0.000,0.000) circle (1.1pt);
\fill[gray!55] (0.400,0.000) circle (1.1pt);
\fill[gray!55] (0.800,0.000) circle (1.1pt);
\fill[gray!55] (1.200,0.000) circle (1.1pt);
\fill[gray!55] (1.600,0.000) circle (1.1pt);
\fill[gray!55] (2.000,0.000) circle (1.1pt);
\fill[gray!55] (2.400,0.000) circle (1.1pt);
\fill[gray!55] (2.800,0.000) circle (1.1pt);
\fill[gray!55] (3.200,0.000) circle (1.1pt);
\fill[gray!55] (3.600,0.000) circle (1.1pt);
\fill[gray!55] (4.000,0.000) circle (1.1pt);
\fill[bitone] (4.400,0.000) circle (2.6pt);
\fill[gray!55] (4.800,0.000) circle (1.1pt);
\fill[gray!55] (5.200,0.000) circle (1.1pt);
\fill[gray!55] (5.600,0.000) circle (1.1pt);
\fill[gray!55] (6.000,0.000) circle (1.1pt);
\fill[gray!55] (0.200,0.400) circle (1.1pt);
\fill[gray!55] (1.000,0.400) circle (1.1pt);
\fill[gray!55] (1.800,0.400) circle (1.1pt);
\fill[gray!55] (2.600,0.400) circle (1.1pt);
\fill[gray!55] (3.400,0.400) circle (1.1pt);
\fill[gray!55] (4.200,0.400) circle (1.1pt);
\fill[gray!55] (5.000,0.400) circle (1.1pt);
\fill[gray!55] (5.800,0.400) circle (1.1pt);
\fill[gray!55] (0.600,0.800) circle (1.1pt);
\fill[gray!55] (2.200,0.800) circle (1.1pt);
\fill[bitone] (3.800,0.800) circle (2.6pt);
\fill[gray!55] (5.400,0.800) circle (1.1pt);
\fill[gray!55] (1.400,1.200) circle (1.1pt);
\fill[bitone] (4.600,1.200) circle (2.6pt);
\fill[gray!55] (3.000,1.600) circle (1.1pt);
\node[font=\footnotesize] at (0.000,-0.3) {\texttt{0}};
\node[font=\footnotesize] at (0.400,-0.3) {\texttt{0}};
\node[font=\footnotesize] at (0.800,-0.3) {\texttt{0}};
\node[font=\footnotesize] at (1.200,-0.3) {\texttt{0}};
\node[font=\footnotesize] at (1.600,-0.3) {\texttt{0}};
\node[font=\footnotesize] at (2.000,-0.3) {\texttt{0}};
\node[font=\footnotesize] at (2.400,-0.3) {\texttt{0}};
\node[font=\footnotesize] at (2.800,-0.3) {\texttt{0}};
\node[font=\footnotesize] at (3.200,-0.3) {\texttt{0}};
\node[font=\footnotesize] at (3.600,-0.3) {\texttt{0}};
\node[font=\footnotesize] at (4.000,-0.3) {\texttt{0}};
\node[font=\footnotesize] at (4.400,-0.3) {\texttt{1}};
\node[font=\footnotesize] at (4.800,-0.3) {\texttt{1}};
\node[font=\footnotesize] at (5.200,-0.3) {\texttt{1}};
\node[font=\footnotesize] at (5.600,-0.3) {\texttt{1}};
\node[font=\footnotesize] at (6.000,-0.3) {\texttt{1}};
\end{scope}
\begin{scope}[shift={(0,-3.05)}]
\node[font=\footnotesize] at (3.000,-0.75) {\textbf{Fitch's algorithm}: 2 CNOTs};
\draw[gray!55] (0.200,0.400) -- (0.000,0.000);
\draw[gray!55] (0.200,0.400) -- (0.400,0.000);
\draw[gray!55] (1.000,0.400) -- (0.800,0.000);
\draw[gray!55] (1.000,0.400) -- (1.200,0.000);
\draw[gray!55] (1.800,0.400) -- (1.600,0.000);
\draw[gray!55] (1.800,0.400) -- (2.000,0.000);
\draw[gray!55] (2.600,0.400) -- (2.400,0.000);
\draw[gray!55] (2.600,0.400) -- (2.800,0.000);
\draw[gray!55] (3.400,0.400) -- (3.200,0.000);
\draw[gray!55] (3.400,0.400) -- (3.600,0.000);
\draw[gray!55] (4.200,0.400) -- (4.000,0.000);
\draw[gray!55] (4.200,0.400) -- (4.400,0.000);
\draw[gray!55] (5.000,0.400) -- (4.800,0.000);
\draw[gray!55] (5.000,0.400) -- (5.200,0.000);
\draw[gray!55] (5.800,0.400) -- (5.600,0.000);
\draw[gray!55] (5.800,0.400) -- (6.000,0.000);
\draw[gray!55] (0.600,0.800) -- (0.200,0.400);
\draw[gray!55] (0.600,0.800) -- (1.000,0.400);
\draw[gray!55] (2.200,0.800) -- (1.800,0.400);
\draw[gray!55] (2.200,0.800) -- (2.600,0.400);
\draw[gray!55] (3.800,0.800) -- (3.400,0.400);
\draw[gray!55] (3.800,0.800) -- (4.200,0.400);
\draw[gray!55] (5.400,0.800) -- (5.000,0.400);
\draw[gray!55] (5.400,0.800) -- (5.800,0.400);
\draw[gray!55] (1.400,1.200) -- (0.600,0.800);
\draw[gray!55] (1.400,1.200) -- (2.200,0.800);
\draw[gray!55] (4.600,1.200) -- (3.800,0.800);
\draw[gray!55] (4.600,1.200) -- (5.400,0.800);
\draw[gray!55] (3.000,1.600) -- (1.400,1.200);
\draw[gray!55] (3.000,1.600) -- (4.600,1.200);
\fill[gray!55] (0.000,0.000) circle (1.1pt);
\fill[gray!55] (0.400,0.000) circle (1.1pt);
\fill[gray!55] (0.800,0.000) circle (1.1pt);
\fill[gray!55] (1.200,0.000) circle (1.1pt);
\fill[gray!55] (1.600,0.000) circle (1.1pt);
\fill[gray!55] (2.000,0.000) circle (1.1pt);
\fill[gray!55] (2.400,0.000) circle (1.1pt);
\fill[gray!55] (2.800,0.000) circle (1.1pt);
\fill[gray!55] (3.200,0.000) circle (1.1pt);
\fill[gray!55] (3.600,0.000) circle (1.1pt);
\fill[gray!55] (4.000,0.000) circle (1.1pt);
\fill[bitone] (4.400,0.000) circle (2.6pt);
\fill[gray!55] (4.800,0.000) circle (1.1pt);
\fill[gray!55] (5.200,0.000) circle (1.1pt);
\fill[gray!55] (5.600,0.000) circle (1.1pt);
\fill[gray!55] (6.000,0.000) circle (1.1pt);
\fill[gray!55] (0.200,0.400) circle (1.1pt);
\fill[gray!55] (1.000,0.400) circle (1.1pt);
\fill[gray!55] (1.800,0.400) circle (1.1pt);
\fill[gray!55] (2.600,0.400) circle (1.1pt);
\fill[gray!55] (3.400,0.400) circle (1.1pt);
\fill[gray!55] (4.200,0.400) circle (1.1pt);
\fill[gray!55] (5.000,0.400) circle (1.1pt);
\fill[gray!55] (5.800,0.400) circle (1.1pt);
\fill[gray!55] (0.600,0.800) circle (1.1pt);
\fill[gray!55] (2.200,0.800) circle (1.1pt);
\fill[gray!55] (3.800,0.800) circle (1.1pt);
\fill[bitone] (5.400,0.800) circle (2.6pt);
\fill[gray!55] (1.400,1.200) circle (1.1pt);
\fill[gray!55] (4.600,1.200) circle (1.1pt);
\fill[gray!55] (3.000,1.600) circle (1.1pt);
\node[font=\footnotesize] at (0.000,-0.3) {\texttt{0}};
\node[font=\footnotesize] at (0.400,-0.3) {\texttt{0}};
\node[font=\footnotesize] at (0.800,-0.3) {\texttt{0}};
\node[font=\footnotesize] at (1.200,-0.3) {\texttt{0}};
\node[font=\footnotesize] at (1.600,-0.3) {\texttt{0}};
\node[font=\footnotesize] at (2.000,-0.3) {\texttt{0}};
\node[font=\footnotesize] at (2.400,-0.3) {\texttt{0}};
\node[font=\footnotesize] at (2.800,-0.3) {\texttt{0}};
\node[font=\footnotesize] at (3.200,-0.3) {\texttt{0}};
\node[font=\footnotesize] at (3.600,-0.3) {\texttt{0}};
\node[font=\footnotesize] at (4.000,-0.3) {\texttt{0}};
\node[font=\footnotesize] at (4.400,-0.3) {\texttt{1}};
\node[font=\footnotesize] at (4.800,-0.3) {\texttt{1}};
\node[font=\footnotesize] at (5.200,-0.3) {\texttt{1}};
\node[font=\footnotesize] at (5.600,-0.3) {\texttt{1}};
\node[font=\footnotesize] at (6.000,-0.3) {\texttt{1}};
\end{scope}
\end{tikzpicture}}
\caption{The table $0000\,0000\,0001\,1111$ loaded by the majority rule (top) and by Fitch's algorithm (bottom). Teal dots are write CNOTs. The majority rule flips the right half because most of it is $1$, and then has to undo that on addresses 8--11.}
\label{fig:majority-trees}
\end{figure}
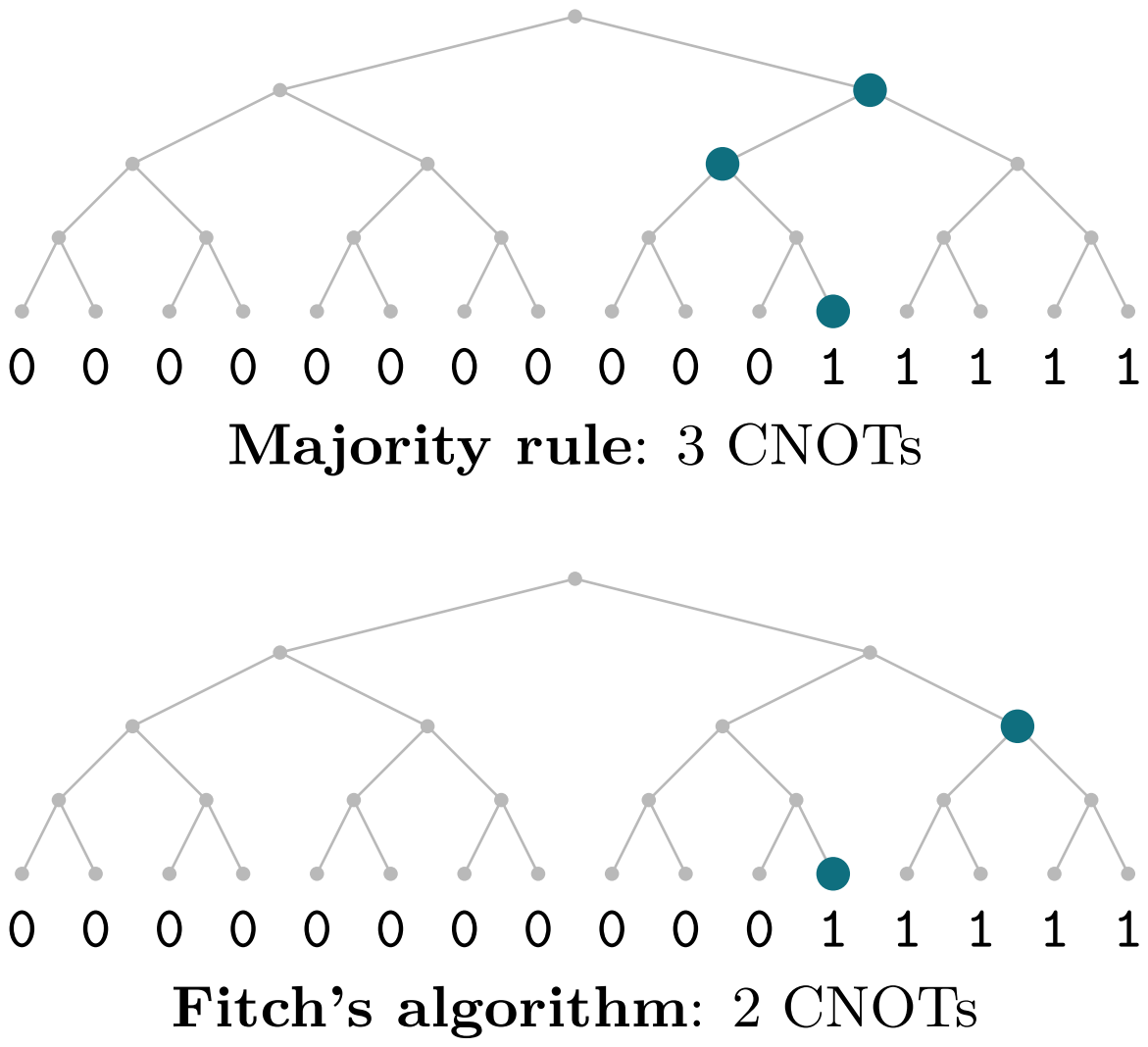

In Fitch's algorithm, a node votes with its children's $A$, not with a count of the ones among the addresses it covers. On sixteen addresses with the pattern $0000\,0000\,0001\,1111$ (\cref{fig:majority-trees}), the right half holds five ones and three zeros, so the majority rule flips it. The block of addresses 8--11 then holds only one $1$, so it is flipped back, and address 11 is flipped again, three CNOTs in all. Fitch's algorithm uses two, one on the node covering addresses 12--15 and one on address 11.

In future iterations of Trees and Frames majority vote may still be used, despite being suboptimal. When trying out many configurations of optimization strategies, one might get more savings from evaluating twice the number of optimization strategies than what Fitch's algorithm provides.
\subsection{How far the majority rule is from optimal}
\label{app:majority-worst}

On DFTHC the gap is small. The majority rule places 260 more write CNOTs than Fitch's algorithm, 1.4\% more, and does worse on 126 of the 288 output bits.

The worst case is larger. The pattern of \cref{fig:majority-trees} misleads the majority rule once: a block that is mostly $1$ hides a quarter that is mostly $0$, so the rule flips the block and then has to flip the quarter back. Nesting the pattern inside its own mostly-$0$ quarter repeats the mistake at every second level. Let $B_1 = 01$ and $B_3 = 0001\,1111$, and build each larger pattern $B_{h+2}$ from a block of $2^h$ zeros, then $B_h$, then a block of $2^{h+1}$ ones. For $N = 2^{2k+1}$ addresses with $k \ge 1$, the two rules place
\begin{equation}
C_{\mathrm{Fitch}} = k + 1, \qquad C_{\mathrm{maj}} = 2k
\end{equation}
write CNOTs. The majority rule therefore pays
\begin{equation}
C_{\mathrm{maj}} - C_{\mathrm{Fitch}} = k - 1 = \frac{\log_2 N - 3}{2}
\end{equation}
extra write CNOTs, a ratio of
\begin{equation}
\frac{C_{\mathrm{maj}}}{C_{\mathrm{Fitch}}} = \frac{2k}{k+1} = 2 - \frac{2}{k+1}.
\end{equation}
The ratio approaches 2 but never reaches it, while the extra cost grows only with the depth of the tree, by one write CNOT for every two levels. This case is extremely contrived. It needs a single output bit whose pattern is built level by level to mislead the vote, and it costs only a handful of CNOTs even then. On real data the gap is the 1.4\% of DFTHC above. Checking every pattern on up to 16 addresses, the majority rule is optimal on 8 addresses or fewer, and the pattern of \cref{fig:majority-trees} is the worst case on 16. We have not proved that no other pattern does worse than a factor of 2.

\FloatBarrier
\section{The random-data model}
\label{app:random-model}

This appendix derives the mathematical model of \cref{sec:random-model}. We consider the case of a data table with $N$ addresses and words of $b$ bits, each bit set independently with probability $\rho$. A dense bit is loaded as its complement, so we write $\rhot = \min(\rho, 1-\rho)$ throughout. \Cref{app:random-tree,app:random-global,app:random-anc} derive the three techniques' terms and put them together to make a mathematical model of the whole Trees and Frames program. \Cref{app:random-validation} checks it against built circuits to show how close we get to the real cost.

\subsection{Tree sharing}
\label{app:random-tree}\label{sec:random-tree}

All three techniques reduce how many write CNOTs one output bit costs. Without tree sharing, a bit of density $\rhot$ costs $\rhot N$ write CNOTs, one for each address that holds a $1$. We write $\mu(\rhot)$ for the number of write CNOTs one output bit needs across all $N$ addresses after tree sharing. The cost savings for the other two techniques are then built on $\mu$.

In Fitch's algorithm (\cref{app:fitch}) a node allows $\{0\}$, $\{1\}$ or $\{0,1\}$. With independent bits, a node at height $j$ (leaves at $j=0$) allows these with probabilities $u_j$, $v_j$ and $w_j = 1 - u_j - v_j$ respectively, starting from $u_0 = 1-\rhot$ and $v_0 = \rhot$ at the leaves. One level up,
\begin{equation}
u_{j+1} = u_j^2 + 2u_j w_j, \qquad v_{j+1} = v_j^2 + 2v_j w_j .
\end{equation}
A node at height $j$ costs a CNOT when its children allow different single values, which happens with probability $p_j = 2u_{j-1}v_{j-1}$, so
\begin{equation}
\mu = \sum_j \frac{N}{2^j}\, p_j .
\end{equation}
This sum has to be computed level by level, but its two ends can be worked out by hand.

\emph{Low density.} When $1$s are rare, the only sharing comes from aligned blocks of addresses that all hold a $1$. Each of the $N/2$ leaf pairs, the two sibling addresses under one node at height 1, does so with probability $\rhot^2$, and then one CNOT on their parent replaces two on the leaves. Each of the $N/4$ aligned blocks of four saves one more CNOT than its two pairs. So
\begin{equation}
\mu = N\left(\rhot - \frac{\rhot^2}{2} - \frac{\rhot^4}{4} + O(\rhot^6)\right).
\end{equation}

\emph{Half density.} At $\rho = 1/2$ the recursion is symmetric, $u_j = v_j$, and reduces to the single variable $s_j = u_j + v_j$:
\begin{equation}
s_{j+1} = 2s_j - \tfrac{3}{2}s_j^2, \qquad s_0 = 1.
\end{equation}
Then $p_j = s_{j-1}^2/2 = (2s_{j-1} - s_j)/3$, and the sum telescopes:
\begin{equation}
\mu = \frac{N}{3}\sum_{j=1}^{n}\left(\frac{s_{j-1}}{2^{j-1}} - \frac{s_j}{2^j}\right) = \frac{N}{3} - \frac{s_n}{3} \approx \frac{N}{3},
\label{eq:tree-half}
\end{equation}
where the final approximation comes from the fact that $s_n$ is a probability, so $s_n \ll N$.

\emph{Joining the two.} A $\rhot^6$ term chosen to give $\mu = N/3$ at $\rhot = 1/2$ gives
\begin{equation}
\mu(\rhot) \approx N\left(\rhot - \frac{\rhot^2}{2} - \frac{\rhot^4}{4} - \frac{5\rhot^6}{3}\right)
\label{eq:tree-approx}
\end{equation}
write CNOTs per output bit. The exact expansion has $2\rhot^6$, but the smaller coefficient stands in for the higher orders. \Cref{eq:tree-approx} is within 0.3\% of the exact sum for $N \ge 256$ and 2.1\% for $N \ge 32$.

\subsection{Global output frames}
\label{app:random-global}\label{sec:random-global}

A global output frame $\cnot{c}{t}$ replaces output bit $t$ by $t \oplus c$ for one CNOT, its closing; on a clean target the opening is free (\cref{sec:clean-target}). The frame pays when tree sharing needs at least two fewer write CNOTs for $t \oplus c$ than for $t$. On random data that is a contest between a penalty, which every partner $c$ pays, and luck, which only the best partner has.

\emph{Penalty.} An address of $t \oplus c$ holds a $1$ when exactly one of $t$ and $c$ does, which for independent bits happens with probability
\begin{equation}
\rhox  = 2\rhot(1-\rhot).
\end{equation}
The cost $\mu$ grows with the density up to $1/2$, so on average the output bit $t \oplus c$ costs
\begin{equation}
\mu(\rhox) - \mu(\rhot)
\end{equation}
more write CNOTs than $t$.

\emph{Luck.} The penalty is only an average. The search tries all $b-1$ partners and keeps the cheapest, so what matters is how far the costs of the $b-1$ rewritten bits scatter, and how far below average the cheapest of them falls.

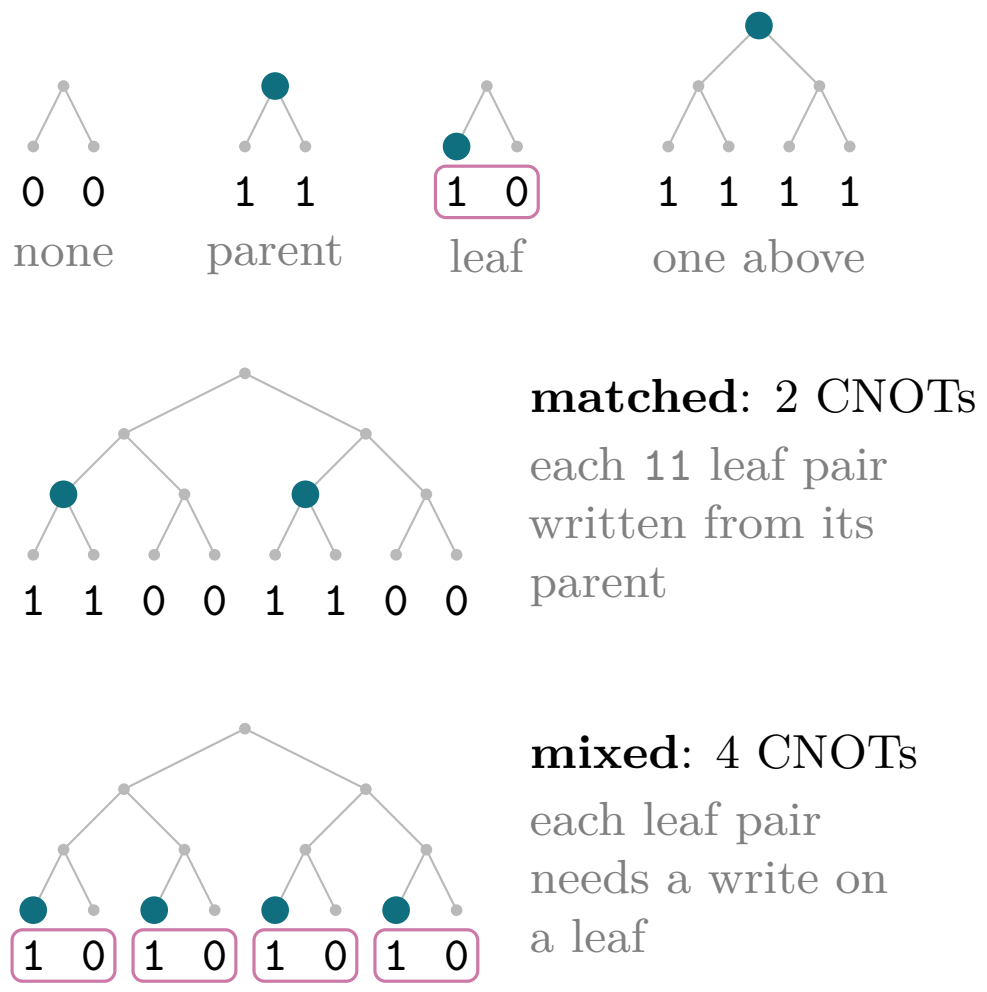
\begin{figure}[!b]
\centering
\begin{tikzpicture}
\begin{scope}[shift={(0.000,2.700)}]
\draw[gray!55] (0.200,0.400) -- (0.000,0.000);
\draw[gray!55] (0.200,0.400) -- (0.400,0.000);
\fill[gray!55] (0.000,0.000) circle (1.1pt);
\fill[gray!55] (0.400,0.000) circle (1.1pt);
\fill[gray!55] (0.200,0.400) circle (1.1pt);
\node[font=\footnotesize] at (0.000,-0.3) {\texttt{0}};
\node[font=\footnotesize] at (0.400,-0.3) {\texttt{0}};
\node[font=\footnotesize, text=gray] at (0.200,-0.72) {none};
\end{scope}
\begin{scope}[shift={(1.400,2.700)}]
\draw[gray!55] (0.200,0.400) -- (0.000,0.000);
\draw[gray!55] (0.200,0.400) -- (0.400,0.000);
\fill[gray!55] (0.000,0.000) circle (1.1pt);
\fill[gray!55] (0.400,0.000) circle (1.1pt);
\fill[bitone] (0.200,0.400) circle (2.6pt);
\node[font=\footnotesize] at (0.000,-0.3) {\texttt{1}};
\node[font=\footnotesize] at (0.400,-0.3) {\texttt{1}};
\node[font=\footnotesize, text=gray] at (0.200,-0.72) {parent};
\end{scope}
\begin{scope}[shift={(2.800,2.700)}]
\draw[framecnot, rounded corners=2pt, line width=0.6pt] (-0.140,-0.47) rectangle (0.540,-0.13);
\draw[gray!55] (0.200,0.400) -- (0.000,0.000);
\draw[gray!55] (0.200,0.400) -- (0.400,0.000);
\fill[bitone] (0.000,0.000) circle (2.6pt);
\fill[gray!55] (0.400,0.000) circle (1.1pt);
\fill[gray!55] (0.200,0.400) circle (1.1pt);
\node[font=\footnotesize] at (0.000,-0.3) {\texttt{1}};
\node[font=\footnotesize] at (0.400,-0.3) {\texttt{0}};
\node[font=\footnotesize, text=gray] at (0.200,-0.72) {leaf};
\end{scope}
\begin{scope}[shift={(4.200,2.700)}]
\draw[gray!55] (0.200,0.400) -- (0.000,0.000);
\draw[gray!55] (0.200,0.400) -- (0.400,0.000);
\draw[gray!55] (1.000,0.400) -- (0.800,0.000);
\draw[gray!55] (1.000,0.400) -- (1.200,0.000);
\draw[gray!55] (0.600,0.800) -- (0.200,0.400);
\draw[gray!55] (0.600,0.800) -- (1.000,0.400);
\fill[gray!55] (0.000,0.000) circle (1.1pt);
\fill[gray!55] (0.400,0.000) circle (1.1pt);
\fill[gray!55] (0.800,0.000) circle (1.1pt);
\fill[gray!55] (1.200,0.000) circle (1.1pt);
\fill[gray!55] (0.200,0.400) circle (1.1pt);
\fill[gray!55] (1.000,0.400) circle (1.1pt);
\fill[bitone] (0.600,0.800) circle (2.6pt);
\node[font=\footnotesize] at (0.000,-0.3) {\texttt{1}};
\node[font=\footnotesize] at (0.400,-0.3) {\texttt{1}};
\node[font=\footnotesize] at (0.800,-0.3) {\texttt{1}};
\node[font=\footnotesize] at (1.200,-0.3) {\texttt{1}};
\node[font=\footnotesize, text=gray] at (0.600,-0.72) {one above};
\end{scope}
\begin{scope}[shift={(0,0.0)}]
\node[anchor=west, font=\footnotesize] at (3.15,1.05) {\textbf{matched}: 2 CNOTs};
\node[anchor=north west, font=\footnotesize, text=gray, text width=2.4cm] at (3.15,0.85) {each \texttt{11} leaf pair written from its parent};
\draw[gray!55] (0.200,0.400) -- (0.000,0.000);
\draw[gray!55] (0.200,0.400) -- (0.400,0.000);
\draw[gray!55] (1.000,0.400) -- (0.800,0.000);
\draw[gray!55] (1.000,0.400) -- (1.200,0.000);
\draw[gray!55] (1.800,0.400) -- (1.600,0.000);
\draw[gray!55] (1.800,0.400) -- (2.000,0.000);
\draw[gray!55] (2.600,0.400) -- (2.400,0.000);
\draw[gray!55] (2.600,0.400) -- (2.800,0.000);
\draw[gray!55] (0.600,0.800) -- (0.200,0.400);
\draw[gray!55] (0.600,0.800) -- (1.000,0.400);
\draw[gray!55] (2.200,0.800) -- (1.800,0.400);
\draw[gray!55] (2.200,0.800) -- (2.600,0.400);
\draw[gray!55] (1.400,1.200) -- (0.600,0.800);
\draw[gray!55] (1.400,1.200) -- (2.200,0.800);
\fill[gray!55] (0.000,0.000) circle (1.1pt);
\fill[gray!55] (0.400,0.000) circle (1.1pt);
\fill[gray!55] (0.800,0.000) circle (1.1pt);
\fill[gray!55] (1.200,0.000) circle (1.1pt);
\fill[gray!55] (1.600,0.000) circle (1.1pt);
\fill[gray!55] (2.000,0.000) circle (1.1pt);
\fill[gray!55] (2.400,0.000) circle (1.1pt);
\fill[gray!55] (2.800,0.000) circle (1.1pt);
\fill[bitone] (0.200,0.400) circle (2.6pt);
\fill[gray!55] (1.000,0.400) circle (1.1pt);
\fill[bitone] (1.800,0.400) circle (2.6pt);
\fill[gray!55] (2.600,0.400) circle (1.1pt);
\fill[gray!55] (0.600,0.800) circle (1.1pt);
\fill[gray!55] (2.200,0.800) circle (1.1pt);
\fill[gray!55] (1.400,1.200) circle (1.1pt);
\node[font=\footnotesize] at (0.000,-0.3) {\texttt{1}};
\node[font=\footnotesize] at (0.400,-0.3) {\texttt{1}};
\node[font=\footnotesize] at (0.800,-0.3) {\texttt{0}};
\node[font=\footnotesize] at (1.200,-0.3) {\texttt{0}};
\node[font=\footnotesize] at (1.600,-0.3) {\texttt{1}};
\node[font=\footnotesize] at (2.000,-0.3) {\texttt{1}};
\node[font=\footnotesize] at (2.400,-0.3) {\texttt{0}};
\node[font=\footnotesize] at (2.800,-0.3) {\texttt{0}};
\end{scope}
\begin{scope}[shift={(0,-2.35)}]
\node[anchor=west, font=\footnotesize] at (3.15,1.05) {\textbf{mixed}: 4 CNOTs};
\node[anchor=north west, font=\footnotesize, text=gray, text width=2.4cm] at (3.15,0.85) {each leaf pair needs a write on a leaf};
\draw[framecnot, rounded corners=2pt, line width=0.6pt] (-0.140,-0.47) rectangle (0.540,-0.13);
\draw[framecnot, rounded corners=2pt, line width=0.6pt] (0.660,-0.47) rectangle (1.340,-0.13);
\draw[framecnot, rounded corners=2pt, line width=0.6pt] (1.460,-0.47) rectangle (2.140,-0.13);
\draw[framecnot, rounded corners=2pt, line width=0.6pt] (2.260,-0.47) rectangle (2.940,-0.13);
\draw[gray!55] (0.200,0.400) -- (0.000,0.000);
\draw[gray!55] (0.200,0.400) -- (0.400,0.000);
\draw[gray!55] (1.000,0.400) -- (0.800,0.000);
\draw[gray!55] (1.000,0.400) -- (1.200,0.000);
\draw[gray!55] (1.800,0.400) -- (1.600,0.000);
\draw[gray!55] (1.800,0.400) -- (2.000,0.000);
\draw[gray!55] (2.600,0.400) -- (2.400,0.000);
\draw[gray!55] (2.600,0.400) -- (2.800,0.000);
\draw[gray!55] (0.600,0.800) -- (0.200,0.400);
\draw[gray!55] (0.600,0.800) -- (1.000,0.400);
\draw[gray!55] (2.200,0.800) -- (1.800,0.400);
\draw[gray!55] (2.200,0.800) -- (2.600,0.400);
\draw[gray!55] (1.400,1.200) -- (0.600,0.800);
\draw[gray!55] (1.400,1.200) -- (2.200,0.800);
\fill[bitone] (0.000,0.000) circle (2.6pt);
\fill[gray!55] (0.400,0.000) circle (1.1pt);
\fill[bitone] (0.800,0.000) circle (2.6pt);
\fill[gray!55] (1.200,0.000) circle (1.1pt);
\fill[bitone] (1.600,0.000) circle (2.6pt);
\fill[gray!55] (2.000,0.000) circle (1.1pt);
\fill[bitone] (2.400,0.000) circle (2.6pt);
\fill[gray!55] (2.800,0.000) circle (1.1pt);
\fill[gray!55] (0.200,0.400) circle (1.1pt);
\fill[gray!55] (1.000,0.400) circle (1.1pt);
\fill[gray!55] (1.800,0.400) circle (1.1pt);
\fill[gray!55] (2.600,0.400) circle (1.1pt);
\fill[gray!55] (0.600,0.800) circle (1.1pt);
\fill[gray!55] (2.200,0.800) circle (1.1pt);
\fill[gray!55] (1.400,1.200) circle (1.1pt);
\node[font=\footnotesize] at (0.000,-0.3) {\texttt{1}};
\node[font=\footnotesize] at (0.400,-0.3) {\texttt{0}};
\node[font=\footnotesize] at (0.800,-0.3) {\texttt{1}};
\node[font=\footnotesize] at (1.200,-0.3) {\texttt{0}};
\node[font=\footnotesize] at (1.600,-0.3) {\texttt{1}};
\node[font=\footnotesize] at (2.000,-0.3) {\texttt{0}};
\node[font=\footnotesize] at (2.400,-0.3) {\texttt{1}};
\node[font=\footnotesize] at (2.800,-0.3) {\texttt{0}};
\end{scope}
\end{tikzpicture}
\caption{Where tree sharing puts the write CNOTs (teal) of a leaf pair, the two sibling leaves under one node. Top row: a \texttt{00} leaf pair needs none, a \texttt{11} leaf pair needs one on its parent, a mixed leaf pair (boxed) needs one on a leaf, and a block of four $1$s needs just one, on the node above. Below: two bits with four $1$s each on eight addresses. With every leaf pair matched they cost 2 write CNOTs; with every leaf pair mixed, 4. Tree sharing charges for the arrangement of the $1$s, not their number.}
\label{fig:mixed-pairs}
\end{figure}

The scatter does not come from the number of $1$s alone. Take a \emph{leaf pair}: two sibling leaves of the selector tree, the two addresses under one node at height 1 (top row of \cref{fig:mixed-pairs}). If both hold $0$, they need no write. If both hold $1$, one write CNOT on their parent serves both, and if the neighbouring leaf pair also holds $11$, one write on the node above serves all four. If they hold different values, call the leaf pair \emph{mixed}: one of the two addresses needs a write CNOT of its own, on its leaf. Two rewritten bits with the same number of $1$s can therefore cost quite different amounts (\cref{fig:mixed-pairs}), and the scatter to estimate is that of the whole cost.

What the luck needs is the standard deviation of $C_0$, the number of write CNOTs one random output bit costs. $C_0$ varies from bit to bit, and its mean is $\mu$; the cheapest partner is counted in standard deviations of $C_0$. We estimate the variance $V$ of $C_0$ at $\rho = 1/2$, where the frames pay the most, in four steps.
\begin{enumerate}
\item \emph{Count the mixed leaf pairs.} The two addresses of a leaf pair are independent, and differ with probability $2 \cdot \tfrac12 \cdot \tfrac12 = \tfrac12$. The number $K$ of mixed leaf pairs among the $N/2$ leaf pairs is therefore binomial, with mean $N/4$ and variance $\tfrac{N}{2} \cdot \tfrac12 \cdot \tfrac12 = N/8$.
\item \emph{Split the cost.} Each mixed leaf pair costs one write, on its leaf, and nothing above it: whichever value reaches it from its parent, that one write fixes the leaf that disagrees, so the leaf pair never makes a node above it disagree. Every other write sits above the leaf pairs. So
\begin{equation}
C_0 = K + A,
\end{equation}
where $A$ counts the writes above the leaf pairs. When $\rho=1/2$, $C_0$ has mean $\mu \approx N/3$ (\cref{eq:tree-half}) and $K$ has mean $N/4$, so $A$ has mean $N/12$. Only the $N/2 - K$ matched leaf pairs feed $A$, on average $N/4$ of them, each accounting for $(N/12)/(N/4) = 1/3$ of a write. Writing $A$ as what $K$ predicts plus a remainder $E$,
\begin{equation}
C_0 = K + \tfrac13\left(\tfrac N2 - K\right) + E = \tfrac N6 + \tfrac23 K + E.
\end{equation}
\item \emph{Add up the variance.} $N/6$ is a constant, and we take $E$ to be independent of $K$, so $V$ is the variance of $\tfrac23 K$ plus the variance of $E$. Multiplying a random count by $2/3$ multiplies its variance by $(2/3)^2$, so
\begin{equation}
V = \left(\tfrac23\right)^2 \tfrac N8 + \mathrm{Var}(E) = \tfrac{N}{18} + \mathrm{Var}(E).
\end{equation}
\item \emph{The writes above the leaf pairs.} $A$ is placed by the same rule as $C_0$, one level up. Write $\eta = V/\mu$ for the ratio of variance to mean of $C_0$. We assume $A$ scatters with the same ratio, so its remainder $E$ has variance $\eta$ times the mean of $A$, $\eta N/12$. Substituting into the last equation,
\begin{equation}
\begin{aligned}
\eta\,\frac N3 &= \frac{N}{18} + \eta\,\frac N{12}, \\
\eta\,\frac N4 &= \frac N{18}, \qquad \eta = \frac{2}{9}.
\end{aligned}
\end{equation}
\end{enumerate}
The variance of an output bit's cost is therefore $2/9$ of its mean. The ratio applies at the partner's density $\rhox$ rather than at $1/2$, but $\rhox$ is much closer to $1/2$ than $\rhot$ is: writing $\rhot = 1/2 - \epsilon$ gives $\rhox  = 1/2 - 2\epsilon^2$. We therefore use $\eta = 2/9$ at every density, and a rewritten bit's cost has standard deviation $\sqrt{2\mu(\rhox)/9}$.

The cheapest of the $b-1$ costs, taken as roughly normal, falls $z$ standard deviations below their mean where only about one of them is expected to lie further down. A normal value lies more than $z$ standard deviations below its mean with probability roughly $e^{-z^2/2}$, so $(b-1)e^{-z^2/2} \approx 1$, and $z \approx \sqrt{2 \ln(b-1)}$. The cheapest partner therefore beats the average by about
\begin{equation}
\sqrt{2 \ln(b-1)}\,\sqrt{\tfrac{2}{9}\, \mu(\rhox)}
\end{equation}
CNOTs.

\emph{The saving.} A frame on bit $t$ saves the luck, less the penalty and its own CNOT, when that is positive. For example, at $\rho = 1/2$ with $N = b = 256$: here $\rhox  = \rhot = 1/2$, so the penalty vanishes. A rewritten output bit costs $\mu = 256/3 \approx 85$ write CNOTs, with standard deviation $\sqrt{2 \cdot 85/9} \approx 4.4$, and $\sqrt{2 \ln 255} \approx 3.3$. The cheapest partner is about $3.3 \times 4.4 \approx 14$ CNOTs below average, and the frame saves about $14 - 1 = 13$ CNOTs on bit $t$. Away from $\rho = 1/2$ the penalty grows and soon exceeds the luck.

Each output bit keeps its original encoding unless the best frame lowers its cost. Its modeled CNOT count after tree sharing and global output frames is therefore
\begin{equation}
\begin{aligned}
C = \min\bigl\{&\mu(\rhot), \mu(\rhox)+1-\sqrt{\tfrac49\mu(\rhox)\ln(b-1)}\bigr\},
\end{aligned}
\label{eq:global-cost}
\end{equation}
with $\mu$ from \cref{eq:tree-approx}. The second term is the cheapest rewritten bit's cost plus the frame's closing CNOT.

\subsection{Ancilla frames}
\label{app:random-anc}

Ancilla frames act inside one live subtree at a time on an expanded data table that uses all nodes in the subtree rather than just the leaves (\cref{sec:frame-search}). We estimate how many write CNOTs the frame search removes from that table, and then subtract what keeping the live subtree costs, in five steps.

\begin{enumerate}
\item \emph{The table.} A live subtree of height $h$ has $2^{h+1} - 1$ nodes. Its root is held by the walk above it, so it keeps
\begin{equation}
m = 2^{h+1} - 2
\end{equation}
nodes of its own, and its table has $b$ rows and $m$ columns. For one output bit, $C$ from \cref{eq:global-cost} is the remaining CNOT count across all $N$ addresses. There are $N/2^h$ live subtrees, each with $m$ possible node positions, giving $(N/2^h)m$ positions per output bit. Assuming the CNOTs are spread uniformly over these positions, the initial density is the fraction occupied:
\begin{equation}
\rho_{\mathrm{L}0} = \frac{C}{(N/2^h)m}
= \frac{2^h C}{Nm}.
\end{equation}
We write $\rho_{\mathrm L}$ for the density as it falls from this initial value during the frame search.
\item \emph{The best pair of columns.} Treat the table's $1$s as independent with density $\rho_{\mathrm{L}}$. Two columns then share a particular bit with probability $\rho_{\mathrm{L}}^2$. So the number of bits they share is binomial with mean $b\rho_{\mathrm{L}}^2$ and, for small $\rho_{\mathrm{L}}$, standard deviation about $\rho_{\mathrm{L}}\sqrt b$. The search compares all $M = m(m-1)/2$ pairs of columns and takes the best, which lies about $\sqrt{2 \ln M}$ standard deviations above the mean, for the reason given for the cheapest partner in \cref{sec:random-global}. The best pair therefore shares about 
\begin{equation}
S(\rho_{\mathrm{L}}) = b\rho_{\mathrm{L}}^2 + \kappa \rho_{\mathrm{L}}, \qquad \kappa = \sqrt{2b \ln M}
\end{equation}
bits.
\item \emph{One frame.} An ancilla frame on a pair sharing $S$ 1s saves $S - 2$ CNOTs. It also removes the $2S$ shared $1$s from the table, as \cref{alg:frame-search} does. The search keeps taking frames while they save, that is while $S(\rho_{\mathrm{L}}) > 2$, and stops at the density $\rho_{\mathrm{L}f}$ where $b\rho_{\mathrm{L}f}^2 + \kappa \rho_{\mathrm{L}f} = 2$:
\begin{equation}
\rho_{\mathrm{L}f} = \frac{\sqrt{\kappa^2 + 8b} - \kappa}{2b}.
\end{equation}
\item \emph{All the frames.} As the table empties, the best pair shares fewer ones and each frame saves less. At density $\rho_{\mathrm L}$, one frame removes $2S$ table entries and saves $S-2$ CNOTs, a saving of $(S-2)/(2S)=\tfrac12(1-2/S)$ per removed entry.

The table has $mb$ entries, so a small density decrease $\Delta\rho_{\mathrm L}$ removes $mb\,\Delta\rho_{\mathrm L}$ ones. Multiplying by the saving per entry gives the savings over that interval. We treat the remaining ones as independent at each new density. Taking infinitesimal intervals, written $d\rho_{\mathrm L}$, and adding their savings between the initial density and the stopping density gives
\begin{equation}
\begin{aligned}
W_{\mathrm{L}} &= \frac{mb}{2}\int_{\rho_{\mathrm{L}f}}^{\rho_{\mathrm{L}0}}\left(1 - \frac{2}{S(\rho_{\mathrm{L}})}\right)d\rho_{\mathrm{L}} \\
&= \frac{mb}{2}\biggl[(\rho_{\mathrm{L}0} - \rho_{\mathrm{L}f}) - \frac{2}{\kappa} \ln \frac{\rho_{\mathrm{L}0} (b \rho_{\mathrm{L}f} + \kappa)}{\rho_{\mathrm{L}f} (b \rho_{\mathrm{L}0} + \kappa)}\biggr]
\end{aligned}
\label{eq:anc-subtree}
\end{equation}
CNOTs saved per live subtree. The logarithmic expression evaluates the integral using $S(\rho_{\mathrm L})=b\rho_{\mathrm L}^2+\kappa\rho_{\mathrm L}$.
\item \emph{The cost of keeping the live subtree.} The walk reaches a right child from its left sibling with one tree CNOT. A live subtree keeps both, so it builds the right child with two (\cref{sec:segments}), one more. Half of its $m$ nodes are right children, so it pays $m/2 = 2^h - 1$ extra tree CNOTs over its $2^h$ addresses. Per address, the ancilla frames therefore save
\begin{equation}
\Delta_{\mathrm{anc}} = \max\left(0,\ \frac{W_{\mathrm{L}}}{2^h} - \left(1 - 2^{-h}\right)\right).
\label{eq:anc-saving}
\end{equation}
\end{enumerate}
The same search also compares pairs of output bits for local output frames, which is the estimate above with $b$ and $m$ exchanged. That matters only when $b$ is small compared with $m$, so we leave it out.

\subsection{The whole model}
\label{app:random-whole}

The modeled CNOT count per address is
\begin{equation}
Q(\rho,b,N)=\frac{bC}{N}+1-\Delta_{\mathrm{anc}}.
\label{eq:random-model}
\end{equation}
Here $C$ is the cost per output bit after tree sharing and global output frames (\cref{eq:global-cost}), so $bC/N$ is their cost per address. The $1$ accounts for approximately one selector CNOT per address, and $\Delta_{\mathrm{anc}}$ is the net saving from ancilla frames, including the extra selector cost (\cref{eq:anc-saving}). \Cref{fig:breakdown-model} uses this model.

\subsection{Validation}
\label{app:random-validation}\label{sec:random-validation}

\begin{figure*}[!t]
\centering
\includegraphics[width=\textwidth]{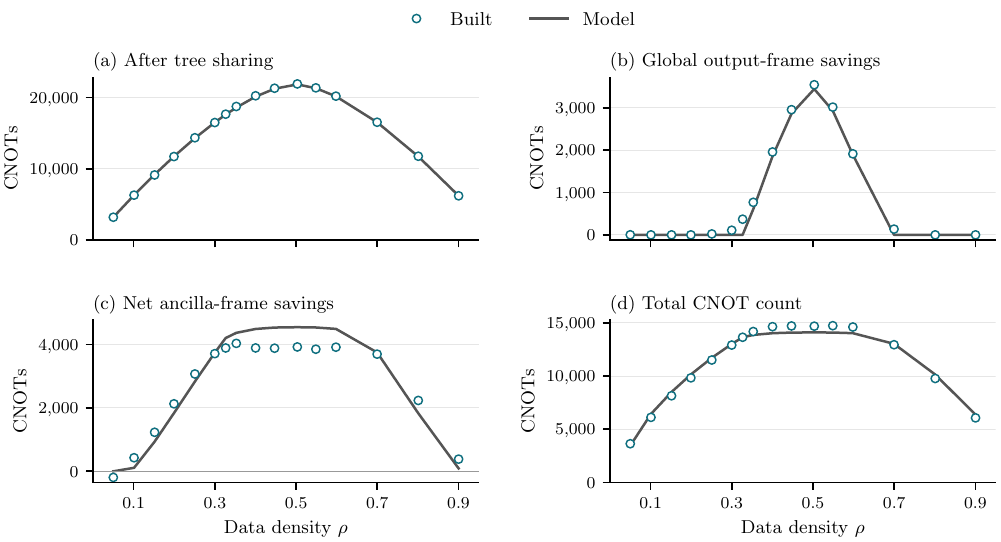}
\caption{Model predictions (lines) and built-circuit counts (points) for random tables of 256 addresses and 256 bits at subtree height 5. Each circuit was bit-simulated at every address. Net ancilla-frame savings include local output frames and subtract the extra selector cost; the baseline is reconstructed from saved write and global-frame counts plus 254 selector CNOTs, matching all four separately built baselines.}
\label{fig:random-validation}
\end{figure*}

For the 256-address, 256-bit tables in \cref{fig:random-validation}, the model predicts total CNOT counts within 5.2\% of actual (built) circuits. The model overestimates savings on smaller tables (\cref{tab:random-grid}). The normal approximations used to estimate the best frame become less reliable when each output bit needs only a few CNOTs. Across the tested densities and word widths, total-count errors stay within 8\% at 64 and 256 addresses. At 32 addresses, the model underestimates the count by up to 13\%; at 16 addresses, by up to 26\%.

\begin{table}[!htb]
\centering
\small
\begin{tabular}{@{}ccrrrr@{}}
\toprule
$\rho$ & $b$ & $N = 16$ & $N = 32$ & $N = 64$ & $N = 256$ \\
\midrule
0.2 & 16 & $+9$\% & $+4$\% & $0$\% & $0$\% \\
 & 64 & $-11$\% & $+2$\% & $+4$\% & $+2$\% \\
 & 256 & $-20$\% & $-4$\% & $+4$\% & $+3$\% \\
\addlinespace
0.35 & 16 & $0$\% & $-2$\% & $+2$\% & $+3$\% \\
 & 64 & $-14$\% & $-5$\% & $-2$\% & $+4$\% \\
 & 256 & $-22$\% & $-10$\% & $-6$\% & $-1$\% \\
\addlinespace
0.5 & 16 & $-9$\% & $-8$\% & $-1$\% & $-1$\% \\
 & 64 & $-14$\% & $-6$\% & $-4$\% & $-1$\% \\
 & 256 & $-26$\% & $-13$\% & $-8$\% & $-4$\% \\
\bottomrule
\end{tabular}

\caption{Error of the model's total CNOT count, in percent, on random tables of $N$ addresses and $b$ bits, against the cheaper of each table's built circuits with and without live subtrees (subtree height $\min(5, \log_2 N)$). A negative error means the model predicts fewer CNOTs than the builds achieve.}
\label{tab:random-grid}
\end{table}

\FloatBarrier
\section{The cost of SelectCopy}
\label{app:selectcopy}

Here we describe SelectCopy, what changes when its sub-QROMs are built with Trees and Frames, and how the circuits of \cref{fig:selectcopy-model} were built. \Cref{fig:selectcopy-packets} gives a circuit diagram for SelectCopy, and \cref{fig:selectcopy-example} details each of the data values it loads. \Cref{sec:sc-tables,sec:sc-cost} describe SelectCopy as published, \cref{sec:sc-tree} what Trees and Frames changes, and \cref{app:selectcopy-validation} how the figure was built.

\begin{figure*}[!t]
\centering
\resizebox{0.94\textwidth}{!}{
\begin{tikzpicture}[x=1.2cm,y=1cm,font=\small,
 gate/.style={draw,fill=white,line width=0.55pt,minimum width=0.85cm,minimum height=0.42cm,inner sep=3pt},
 selector/.style={rectangle,rotate=45,draw,fill=white,minimum size=0.15cm,inner sep=0pt,line width=0.55pt},
 control/.style={circle,fill,inner sep=1.65pt}]
\draw[bitone!65,dashed,rounded corners=2pt] (10.4,0.3) rectangle (13.15,-3.9);
\node at (11.775,0.58) {Restore};
\foreach \y/\left/\right in {
 0/{x_{\mathrm h}}/{x_{\mathrm h}},-0.55/{x_{\mathrm l}}/{x_{\mathrm l}},
 -1.85/{0}/{d^{(1)}_x},-2.45/{0}/{d^{(2)}_x},
 -3.55/{0}/{d^{(\alpha)}_x},-1.15/{z}/{z}} {
 \draw (-0.7,\y) -- (6.05,\y);
 \draw (7.05,\y) -- (13.4,\y);
 \node[font=\scriptsize] at (6.55,\y) {$\cdots$};
 \node[anchor=east] at (-0.78,\y) {$\lvert\left\rangle$};
 \node[anchor=west] at (13.45,\y) {$\lvert\right\rangle$};
}
\foreach \y/\name in {-1.85/O_1,-2.45/O_2,-3.55/O_\alpha,-1.15/D} {
 \node[anchor=east] at (-1.3,\y) {$\name:$};
}
\node at (-1.0,-3.0) {$\vdots$};
\node at (13.7,-3.0) {$\vdots$};
\foreach \x/\y/\out/\correction in {
 0.85/-1.85/{a^{(1)}}/{c^{(1)}},
 3.85/-2.45/{a^{(2)}}/{c^{(1)}\oplus c^{(2)}},
 7.95/-3.55/{a^{(\alpha)}}/{c^{(\alpha-1)}\oplus c^{(\alpha)}}} {
 \draw (\x,0) -- (\x,\y);
 \node[selector] at (\x,0) {};
 \node[gate] at (\x,\y) {$\out$};
 \node[gate] at (\x,-1.15) {$\correction$};
}
\draw (10.95,0) -- (10.95,-1.15);
\node[selector] at (10.95,0) {};
\node[gate] at (10.95,-1.15) {$c^{(\alpha)}$};
\foreach \x/\y in {2.35/-1.85,5.35/-2.45,9.45/-3.55,12.45/-3.55} {
 \draw (\x,-0.55) -- (\x,\y);
 \node[selector] at (\x,-0.55) {};
 \node[control] at (\x,-1.15) {};
}
\foreach \x/\y in {2.35/-1.85,5.35/-2.45,9.45/-3.55,12.45/-1.85,12.45/-2.45,12.45/-3.55} {
 \node[gate] at (\x,\y) {Copy};
}
\foreach \y/\width in {0/{\log_2(N/\lambda)},-0.55/{\log_2\lambda},-1.15/{(\lambda-1)\beta},-1.85/{\beta},-2.45/{\beta},-3.55/{\beta}} {
 \draw (-0.31,\y-0.09) -- (-0.19,\y+0.09);
 \node[anchor=south,font=\tiny,inner sep=1pt] at (-0.25,\y+0.07) {$\width$};
}
\node[fill=white,inner sep=1pt] at (12.45,-3.0) {$\vdots$};
\node[anchor=east,font=\scriptsize] at (-0.1,-4.25) {dirty $D$:};
\foreach \x/\value in {0.85/{z\oplus c^{(1)}},2.35/{z\oplus c^{(1)}},3.85/{z\oplus c^{(2)}},5.35/{z\oplus c^{(2)}},7.95/{z\oplus c^{(\alpha)}},9.45/{z\oplus c^{(\alpha)}},10.95/{z},12.45/{z}} {
 \node[font=\scriptsize] at (\x,-4.25) {$\value$};
}
\node[anchor=east,font=\scriptsize] at (-0.1,-4.85) {output $O_1$:};
\foreach \x/\value in {0.85/{a^{(1)}},2.35/{d^{(1)}_x\oplus e},3.85/{d^{(1)}_x\oplus e},5.35/{d^{(1)}_x\oplus e},7.95/{d^{(1)}_x\oplus e},9.45/{d^{(1)}_x\oplus e},10.95/{d^{(1)}_x\oplus e},12.45/{d^{(1)}_x}} {
 \node[font=\scriptsize] at (\x,-4.85) {$\value$};
}
\node[anchor=east,font=\scriptsize] at (-0.1,-5.45) {output $O_2$:};
\foreach \x/\value in {0.85/{0},2.35/{0},3.85/{a^{(2)}},5.35/{d^{(2)}_x\oplus e},7.95/{d^{(2)}_x\oplus e},9.45/{d^{(2)}_x\oplus e},10.95/{d^{(2)}_x\oplus e},12.45/{d^{(2)}_x}} {
 \node[font=\scriptsize] at (\x,-5.45) {$\value$};
}
\node[font=\scriptsize] at (-0.35,-5.95) {$\vdots$};
\node[anchor=east,font=\scriptsize] at (-0.1,-6.45) {output $O_\alpha$:};
\foreach \x/\value in {0.85/{0},2.35/{0},3.85/{0},5.35/{0},7.95/{a^{(\alpha)}},9.45/{d^{(\alpha)}_x\oplus e},10.95/{d^{(\alpha)}_x\oplus e},12.45/{d^{(\alpha)}_x}} {
 \node[font=\scriptsize] at (\x,-6.45) {$\value$};
}
\foreach \y in {-4.25,-4.85,-5.45,-6.45} {\node[font=\scriptsize] at (6.55,\y) {$\cdots$};}
\end{tikzpicture}}
\caption{SelectCopy with $\alpha$ packets of $\beta = b/\alpha$ bits, adapted from Fig.~3 of Ref.~\cite{motlagh2026halving}. The address is $x=\lambda x_{\mathrm h}+x_{\mathrm l}$. Diamonds denote QROMs implemented with unary iteration or Trees and Frames, following the notation of Ref.~\cite{caesura2025faster}. Copy, defined in \cref{fig:selectcopy-copy}, XORs the dirty block $D_{x_{\mathrm l}}$ into one output packet. The words $a^{(k)}$ and corrections $c^{(k)}$ are defined on an example table in \cref{fig:selectcopy-example}. The rows below track the dirty register $D$, initially in a computational basis state $\lvert z\rangle$ with $z=(z_1,\ldots,z_{\lambda-1})$, and the output packets $O_1,\ldots,O_\alpha$. For packet $k>1$, the sub-QROM XORs $c^{(k-1)}\oplus c^{(k)}$ into $D$ and $a^{(k)}$ into $O_k$. Every Copy adds the same dirty contribution $e=z_{x_{\mathrm l}}$ to its packet, with $z_0=0$. Restore removes $c^{(\alpha)}$ from $D$, then cancels $e$ from every output packet. For $\alpha=1,2$, keep only the first $\alpha$ output wires and their sub-QROMs and Copy operations, followed by Restore. Every basis state $\lvert z\rangle$ is restored without a $z$-dependent phase, so by linearity any initial state of $D$ is restored, including one entangled with other registers.}
\label{fig:selectcopy-packets}
\end{figure*}

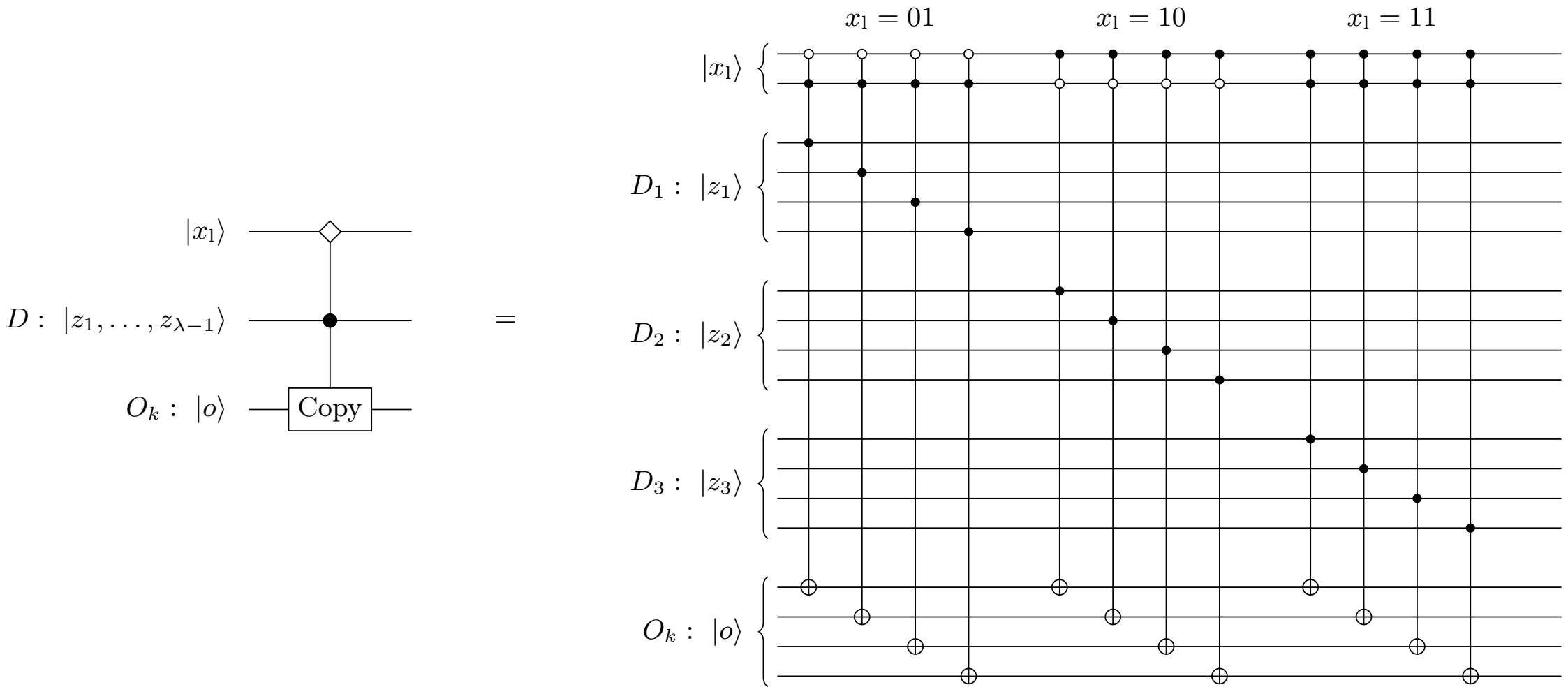
\begin{figure*}[t]
\centering
{\setlength{\fboxsep}{1pt}%
\begin{tabular}{ccc@{\hspace{0.5em}}|@{\hspace{0.5em}}cc@{\hspace{0.5em}}|@{\hspace{0.5em}}cc@{\hspace{0.5em}}|@{\hspace{0.5em}}cc@{\hspace{0.5em}}|@{\hspace{0.5em}}c@{\hspace{0.5em}}|@{\hspace{0.5em}}cc}
\hline
\multicolumn{3}{c@{\hspace{0.5em}}|@{\hspace{0.5em}}}{address} & \multicolumn{2}{c@{\hspace{0.5em}}|@{\hspace{0.5em}}}{\textbf{data table}} & \multicolumn{2}{c@{\hspace{0.5em}}|@{\hspace{0.5em}}}{word} & \multicolumn{2}{c@{\hspace{0.5em}}|@{\hspace{0.5em}}}{correction} & dirty & \multicolumn{2}{c}{after Copy} \\
& & & & & \multicolumn{2}{c@{\hspace{0.5em}}|@{\hspace{0.5em}}}{\footnotesize $a^{(k)}=d^{(k)}_{\lambda x_{\mathrm h}}$} & \multicolumn{2}{c@{\hspace{0.5em}}|@{\hspace{0.5em}}}{\footnotesize $c^{(k)}_{x_{\mathrm l}}=d^{(k)}_x\oplus a^{(k)}$} & {\footnotesize random} & \multicolumn{2}{c}{\footnotesize $a^{(k)}\oplus c^{(k)}_{x_{\mathrm l}}\oplus e$} \\
\hline
\multicolumn{3}{r@{\hspace{0.5em}}|@{\hspace{0.5em}}}{\footnotesize $k \in \{1, \ldots, \alpha\}$} & 1 & 2 & 1 & 2 & 1 & 2 &  & 1 & 2 \\
\hline
\rule{0pt}{2.9ex}$x$ & $x_{\mathrm h}$ & $x_{\mathrm l}$ & \makebox[0.85cm]{$d^{(1)}_x$} & \makebox[0.85cm]{$d^{(2)}_x$} & \makebox[0.85cm]{$a^{(1)}$} & \makebox[0.85cm]{$a^{(2)}$} & \makebox[1.2cm]{$c^{(1)}$} & \makebox[1.2cm]{$c^{(2)}$} & $e=z_{x_{\mathrm l}}$ & $d^{(1)}_x\oplus e$ & $d^{(2)}_x\oplus e$ \\
\hline
\tikzmarknode{sc-top}{0} & 0 & 0 & \texttt{00} & \texttt{10} & \texttt{00} & \texttt{10} & \texttt{00} & \texttt{00} & \texttt{00} & \texttt{00} & \texttt{10} \\
1 & 0 & 1 & \texttt{11} & \texttt{10} &  &  & \texttt{11} & \texttt{00} & \texttt{01} & \texttt{10} & \texttt{11} \\
2 & 0 & 2 & \texttt{00} & \texttt{00} &  &  & \texttt{00} & \texttt{10} & \texttt{11} & \texttt{11} & \texttt{11} \\
\tikzmarknode{sc-bottom}{3} & 0 & 3 & \texttt{01} & \texttt{11} &  &  & \texttt{01} & \texttt{01} & \texttt{10} & \texttt{11} & \texttt{01} \\
\hline
4 & 1 & 0 & \texttt{10} & \texttt{10} & \texttt{10} & \texttt{10} & \texttt{00} & \texttt{00} & \texttt{00} & \texttt{10} & \texttt{10} \\
5 & 1 & 1 & \texttt{11} & \texttt{00} &  &  & \texttt{01} & \texttt{10} & \texttt{01} & \texttt{10} & \texttt{01} \\
6 & 1 & 2 & \texttt{11} & \texttt{01} &  &  & \texttt{01} & \texttt{11} & \texttt{11} & \texttt{00} & \texttt{10} \\
7 & 1 & 3 & \tikzmarknode{sc-k1}{\texttt{01}} & \tikzmarknode{sc-k2}{\texttt{00}} &  &  & \texttt{11} & \texttt{10} & \texttt{10} & \texttt{11} & \texttt{10} \\
\hline
\end{tabular}}
\begin{tikzpicture}[remember picture, overlay, decoration={brace, amplitude=4pt}]
\draw[decorate] ([xshift=-6pt]sc-bottom.south west) -- ([xshift=-6pt]sc-top.north west)
  node[midway, left=5pt, font=\footnotesize, rotate=90, anchor=south] {$\lambda = 4$};
\draw[decorate] ([yshift=-8pt]sc-k2.south east) -- ([yshift=-8pt]sc-k1.south west)
  node[midway, below=5pt, font=\footnotesize] {$\alpha = 2$};
\end{tikzpicture}
\par\vspace{1.4em}

\caption{An example table of eight 4-bit words, loaded with SelectCopy. The tables SelectCopy loads for it, with blocks of $\lambda=4$ addresses and $\alpha=2$ packets of $\beta=2$ bits, written lowest bit first. The data table is what the QROM loads; the other columns are derived from it. The word $a^{(k)}$ is the first entry of its block, shown once per block. Each row of the correction column $c^{(k)}$ holds $c^{(k)}_{x_{\mathrm l}}=d^{(k)}_x\oplus a^{(k)}$, which is $0$ at $x_{\mathrm l}=0$. The first sub-QROM loads the column $c^{(1)}$ into $D$: at each $x_{\mathrm h}$ it loads the block's $\lambda-1$ corrections $c^{(1)}_1,\ldots,c^{(1)}_{\lambda-1}$ into $D_1,\ldots,D_{\lambda-1}$ at once. For $k>1$, the sub-QROM for packet $k$ loads the change $c^{(k-1)}\oplus c^{(k)}$ instead. Each of these sub-QROMs also writes its $a^{(k)}$ to the output packet $O_k$, so nothing it loads depends on $x_{\mathrm l}$. The row for $x_{\mathrm l}$ shows the correction in $D_{x_{\mathrm l}}$, the one Copy then picks. The dirty register starts with random bits, one $\beta$-bit value per block: here $z=(\texttt{01},\texttt{11},\texttt{10})$. When Copy XORs block $D_{x_{\mathrm l}}$ into $O_k$, it also adds that block's starting value $e=z_{x_{\mathrm l}}$ ($e=0$ when $x_{\mathrm l}=0$), so $O_k$ holds $d^{(k)}_x\oplus e$ until Restore removes $e$.}
\label{fig:selectcopy-example}
\end{figure*}

\begin{figure*}[!t]
\centering
\resizebox{0.88\textwidth}{!}{
\begin{tikzpicture}[x=0.72cm,y=0.34cm,font=\footnotesize,
 dot/.style={circle,fill=black,inner sep=0pt,minimum size=3pt},
 open/.style={circle,draw,fill=white,inner sep=0pt,minimum size=3pt},
 target/.style={circle,draw,fill=white,inner sep=0pt,minimum size=5pt}]
\foreach \y/\name/\size in {-6/{\lvert x_{\mathrm l}\rangle}/2,-9/{D:\ \lvert z_1,\ldots,z_{\lambda-1}\rangle}/12,-12/{O_k:\ \lvert o\rangle}/4} {
 \draw (0,\y) -- (2.6,\y);
 \node[anchor=east] at (-0.15,\y) {$\name$};
}
\draw (1.3,-6) -- (1.3,-12);
\node[rectangle,rotate=45,draw,fill=white,minimum size=5pt,inner sep=0pt] at (1.3,-6) {};
\node[dot,minimum size=4.7pt] at (1.3,-9) {};
\node[draw,fill=white,inner sep=3pt] at (1.3,-12) {Copy};
\node at (4.1,-9) {$=$};
\begin{scope}[xshift=1.75cm]
\foreach \row in {0,1} {
 \draw (6,-\row) -- (18.5,-\row);
}
\foreach \j in {1,2,3} {
 \foreach \t in {1,2,3,4} {
  \pgfmathsetmacro{\yy}{-(2+5*(\j-1)+\t)}
  \draw (6,\yy) -- (18.5,\yy);
 }
}
\foreach \t in {1,2,3,4} {
 \pgfmathsetmacro{\yy}{-(17+\t)}
 \draw (6,\yy) -- (18.5,\yy);
}
\foreach \j in {1,2,3} {
 \foreach \t in {1,2,3,4} {
  \pgfmathsetmacro{\xx}{6.5+4*(\j-1)+0.85*(\t-1)}
  \pgfmathsetmacro{\source}{-(2+5*(\j-1)+\t)}
  \pgfmathsetmacro{\dest}{-(17+\t)}
  \draw (\xx,0) -- (\xx,\dest);
  \ifnum\j=1 \node[open] at (\xx,0) {}; \else \node[dot] at (\xx,0) {}; \fi
  \ifnum\j=2 \node[open] at (\xx,-1) {}; \else \node[dot] at (\xx,-1) {}; \fi
  \node[dot] at (\xx,\source) {};
  \node[target] at (\xx,\dest) {};
  \draw (\xx,\dest) +(-2.5pt,0) -- +(2.5pt,0);
  \draw (\xx,\dest) +(0,-2.5pt) -- +(0,2.5pt);
 }
}
\foreach \top/\bottom/\label in {0/-1/{\lvert x_{\mathrm l}\rangle}, -3/-6/{D_1:\ \lvert z_1\rangle}, -8/-11/{D_2:\ \lvert z_2\rangle},
  -13/-16/{D_3:\ \lvert z_3\rangle}, -18/-21/{O_k:\ \lvert o\rangle}} {
 \draw[decorate, decoration={brace, amplitude=3pt}] (5.85,\bottom-0.35) -- (5.85,\top+0.35)
   node[midway, left=4pt] {$\label$};
}
\node at (7.8,1.2) {$x_{\mathrm l}=01$};
\node at (11.8,1.2) {$x_{\mathrm l}=10$};
\node at (15.8,1.2) {$x_{\mathrm l}=11$};
\node[font=\small] at (8.6,-23.2) {$\mathrm{Copy}\,\lvert x_{\mathrm l}\rangle\lvert z_1,\ldots,z_{\lambda-1}\rangle\lvert o\rangle
 = \lvert x_{\mathrm l}\rangle\lvert z_1,\ldots,z_{\lambda-1}\rangle\lvert o\oplus z_{x_{\mathrm l}}\rangle,\qquad z_0=0$};
\end{scope}
\end{tikzpicture}}
\caption{Copy, the multiplexed transversal CNOT of \cref{fig:selectcopy-packets}, for a two-qubit address $x_{\mathrm l}$, three dirty blocks $D_1,D_2,D_3$ ($\lambda=4$), each a register of $\beta=4$ qubits holding $z_j$, and a four-qubit output packet $O_k$ holding $o$. The equation gives the action for any $\lambda$. The dot marks the control register $D$ and the Copy box the target. Addresses $01$, $10$, and $11$ XOR $D_1$, $D_2$, and $D_3$ into $O_k$, and $00$ does nothing; the equation states this for each computational basis state. Open and filled controls test for $0$ and $1$, respectively, and the top address wire is the high bit of $x_{\mathrm l}$. The expansion shows the operation, not its unary-iteration implementation.}
\label{fig:selectcopy-copy}
\end{figure*}

\subsection{How SelectCopy loads data}
\label{sec:sc-tables}

SelectCopy loads the table $d_0, \ldots, d_{N-1}$ of $b$-bit words of \cref{sec:unary-iteration}. We write the address as $x$ instead of $j$, as Ref.~\cite{motlagh2026halving} does, because $j$ indexes the words within a block below. SelectCopy splits the address into
\begin{equation}
    x = \lambda x_{\mathrm h} + x_{\mathrm l},
\end{equation}
where the high part is $x_{\mathrm h} \in \{0, \ldots, N/\lambda - 1\}$ and the low part is $x_{\mathrm l} \in \{0, \ldots, \lambda - 1\}$, so the words fall into $N/\lambda$ blocks of $\lambda$. It loads each word in $\alpha$ packets of $\beta = b/\alpha$ bits. We write $d^{(k)}_x$ for packet $k$ of word $d_x$, and $O_k$ for the $\beta$ output qubits that end up holding it. SelectCopy also borrows $\lambda - 1$ dirty blocks $D_1, \ldots, D_{\lambda-1}$ of $\beta$ qubits each, which start in an arbitrary state $\ket{z}$, $z = (z_1, \ldots, z_{\lambda-1})$, and must be returned unchanged.

SelectCopy loads the table with several sub-QROMs, the diamonds of \cref{fig:selectcopy-packets}. Each walks the values of $x_{\mathrm h}$, and at each one it loads two kinds of table, the columns of \cref{fig:selectcopy-example}. The first is the words $a^{(k)} = d^{(k)}_{\lambda x_{\mathrm h}}$ which go into the output packet $O_k$. The second is the corrections $c^{(k)}_j = d^{(k)}_{\lambda x_{\mathrm h}+j} \oplus a^{(k)}$, for $j = 1, \ldots, \lambda-1$, which go into the dirty blocks $D_j$. Copy (\cref{fig:selectcopy-copy}) then XORs the dirty block that $x_{\mathrm l}$ selects into $O_k$. That block holds the correction on top of its random starting value $e = z_{x_{\mathrm l}}$, so $O_k$ holds $a^{(k)} \oplus c^{(k)}_{x_{\mathrm l}} \oplus e = d^{(k)}_x \oplus e$ (with $c^{(k)}_0 = 0$ and $z_0 = 0$), as each row of \cref{fig:selectcopy-example} shows, until Restore, the last Copy, removes $e$.

A correction $c^{(k)}_j$ is the XOR of two words of one block, $d_{\lambda x_{\mathrm h}+j}$ and $d_{\lambda x_{\mathrm h}}$. On a random table whose bits are $1$ with probability $\rho$, the two are independent, so a bit of the correction is $1$ when exactly one of them is, with probability $\rhox = 2\rhot(1-\rhot)$, where $\rhot = \min(\rho, 1-\rho)$ as in \cref{app:random-model}. The corrections are denser than the words, and they are loaded more often. Each is loaded whole twice, as $c^{(1)}$ at the start and $c^{(\alpha)}$ at the end, and in between come $\alpha-1$ changes $c^{(k-1)} \oplus c^{(k)}$. In all there are $\alpha+1$ sub-QROMs and $\alpha+1$ Copies (\cref{fig:selectcopy-packets}).

\subsection{Toffolis}
\label{sec:sc-cost}

We take the packet width $\beta$ to divide $b$, so there are exactly $\alpha = b/\beta$ packets, all the same width.

A sub-QROM walks the $N/\lambda$ values of $x_{\mathrm h}$, and each Copy (\cref{fig:selectcopy-copy}) walks the $\lambda$ values of $x_{\mathrm l}$ and reads $(\lambda-1)\beta$ bits of $D$, one Toffoli each. The Toffolis in \cref{fig:selectcopy-packets} come from three places.
\begin{enumerate}
\item \emph{Walks.} There are $\alpha+1$ sub-QROMs and $\alpha+1$ Copies. Ref.~\cite{motlagh2026halving} counts $N/\lambda + \lambda - 3$ Toffolis for the walks of each pair.
\item \emph{Copies.} The $\alpha$ Copies that fill the packets read $(\lambda-1)\beta$ bits each, $(\lambda-1)b$ together.
\item \emph{Restore Copy.} Every packet carries the same error $e$, so Restore reads each bit of $D$ once. As in Ref.~\cite{motlagh2026halving}, it computes the AND of that bit with the unary iteration into a temporary ancilla and fans it out to the $\alpha$ packets with CNOTs. That costs $(\lambda-1)\beta$ Toffolis and one extra qubit, reused for every bit.
\end{enumerate}
In all, the Toffolis are
\begin{equation}
T = (\alpha+1)(N/\lambda + \lambda - 3) + (\lambda-1)(b+\beta),
\label{eq:sc-toffolis}
\end{equation}
which is Eq.~(9) of Ref.~\cite{motlagh2026halving}. This count is for $\lambda \ge 2$. At $\lambda = 1$ there are no corrections to load and no Copies, and SelectCopy is a single unary-iteration QROM. The CNOTs are the write CNOTs of the tables the sub-QROMs load, the tree CNOTs of all the walks, and Restore's fan-out.

\subsection{With Trees and Frames}
\label{sec:sc-tree}

Building the sub-QROMs with Trees and Frames changes two things.

\emph{The sub-QROMs.} Each sub-QROM loads one table of $N/\lambda$ addresses, a packet of the word together with its $\lambda-1$ corrections, and Trees and Frames builds it with live subtrees of height $h$. Only the $\beta$ output bits start in $\ket{0}$, so only they can be the controls of global output frames. That includes a useful one. In the first sub-QROM, a frame from output bit $m$ of the word $a^{(1)}$ onto bit $m$ of each correction turns $c^{(1)}_j = d^{(1)}_{\lambda x_{\mathrm h}+j} \oplus a^{(1)}$ back into $d^{(1)}_{\lambda x_{\mathrm h}+j}$, which is sparser, and since the output is still $\ket{0}$ the frame costs one CNOT.

\emph{The Restore.} We keep the published Restore, so the fan-out is the same for both. It could be framed instead, since every packet carries the same error. CNOTs would XOR packet $O_1$ into the others, Restore would write $O_1$ only, and the same CNOTs would close the frame. But that would save at most 1.7\% of the cost in \cref{fig:selectcopy-model}, so we leave it out.

\subsection{How the figure was built}
\label{app:selectcopy-validation}\label{sec:sc-packets}

Every point of \cref{fig:selectcopy-model} is a pair of circuits built in Workbench on the same random table of 16-bit words, with $2^8$ to $2^{16}$ addresses at densities 0.1, 0.3 and 0.5. Both circuits use the same block size $\lambda$ and packet width $\beta$, the best for SelectCopy as published on that table. We find it by building its three most promising candidates and keeping the cheapest, at a Toffoli cost of $r = 10$ CNOTs. Trees and Frames then uses live subtrees of height $2$, and its walks release their ancillae between sub-QROMs and Copies as published. Every circuit is simulated at every address with random borrowed qubits, and the borrowed qubits come back unchanged. At $2^8$ and $2^9$ addresses SelectCopy's best plan is often a single sub-QROM, $\lambda = 1$, and there the comparison is just Trees and Frames against unary iteration.

\FloatBarrier
\section{Reproducibility}
\label{app:reproducibility}

CNOT counts are Workbench's count of two-qubit Clifford gates, excluding single-control right elbows. Workbench charges each of these as a two-qubit Clifford, but it needs only a measurement and a classically controlled $Z$.

The constructions of this paper, Trees and Frames and SelectCopy with its sub-QROMs built by Trees and Frames, will be available soon in PsiQuantum's Construct software suite.

\FloatBarrier

\end{document}